\documentclass[letterpaper,11pt]{article}
\pdfoutput=1

\usepackage{jheppub}
\usepackage{multirow}
\usepackage{subfig}
\usepackage{xspace}
\usepackage{xcolor}
\usepackage[countmax]{subfloat}
\usepackage{amsmath}
\usepackage{mathtools}
\usepackage{graphicx}
\usepackage{float}
\usepackage{slashed}
\usepackage{tikz-feynman,contour}
\usepackage{tikz,pgf}
\usetikzlibrary{external} 
\usepackage{braket}
\usepackage{amsfonts}
\usepackage{amsthm,scrextend,bbold}
\usepackage{comment}
\usepackage{appendix}
\usepackage{subfiles}
\usepackage{mathrsfs}
\usepackage{placeins}
\usepackage[normalem]{ulem}

\newcommand{\OpenLoops}{{\rmfamily\scshape OpenLoops}\xspace}

\newcommand{\Matrix}{{\rmfamily \scshape Matrix}\xspace}
\newcommand{\MatrixOpenLoops}{{\rmfamily \scshape Matrix+OpenLoops}\xspace}
\newcommand{\VVamp}{{\rmfamily \scshape VVamp}\xspace}

\newcommand{\twore}{2\,\mathrm{Re}}

\newcommand{\rF}{\mathrm{F}}
\newcommand{\rR}{\mathrm{R}}

\newcommand{\rT}{\mathrm{T}}

\newcommand{\rs}{\mathrm{s}}

\newcommand{\mur}{\mu_{\rR}}
\newcommand{\muf}{\mu_{\rF}}

\newcommand{\xir}{\xi_{\rR}}
\newcommand{\xif}{\xi_{\rF}}

\newcommand{\alphaS}{\alpha_{\rs}}

\newcommand{\as}{\alphaS}
\newcommand{\gS}{g_{\rs}}
\newcommand{\gs}{\gS}

\newcommand{\ord}{\mathcal{O}}

\newcommand{\beqar}{\begin{eqnarray}}
\newcommand{\eeqar}{\end{eqnarray}}
\newcommand{\beq}{\begin{equation}}
\newcommand{\eeq}{\end{equation}}
\newcommand{\bit}{\begin{itemize}}
\newcommand{\eit}{\end{itemize}}

\def\reffi#1{\mbox{Fig.~\ref{#1}}}

\def\refse#1{\mbox{Section~\ref{#1}}}

\def\max{\mathrm{max}}

\usepackage{color}
\definecolor{darkblue}{rgb}{0,0,0.5}
\definecolor{darkgreen}{rgb}{0,0.5,0}
\definecolor{darkorange}{rgb}{0.8,0.3,0}

\newcommand{\prLO}{\ensuremath{\mathrm{LO}}}
\newcommand{\prNLOQCD}{\ensuremath{\mathrm{NLO\,QCD}}}
\newcommand{\prNNLOQCD}{\ensuremath{\mathrm{NNLO\,QCD}}}                                     % eq:comb:qcd
\newcommand{\prNLOEW}{\ensuremath{\mathrm{NLO\,EW}}}                                         % eq:comb:ew
\newcommand{\prnNLOEW}{\ensuremath{\mathrm{NNLO\,EW}}}                                       % eq:comb:ew
\newcommand{\prNNLOQCDpNLOEW}{\ensuremath{\mathrm{NNLO\,QCD+NLO\,EW}}}                     % eq:comb:add
\newcommand{\prNNLOQCDtNLOEWqq}{\ensuremath{\mathrm{NNLO\,QCD}\times\mathrm{NLO\,EW}_{qq}}}  % eq:comb:mult
\newcommand{\prNNLOQCDpNLOEWpMIX}{\ensuremath{\mathrm{NNLO\,MIX}}}           % eq:comb:addmix
\newcommand{\prNNLOQCDpNLOEWpMIXfac}{\ensuremath{\mathrm{NNLO\,MIX_{fact}}}}  % eq:comb:addfac
\newcommand{\prNNLOQCDpNLOEWpMIXpMIXfac}{\ensuremath{\mathrm{NNLO\,MIX+MIX_{fact}^{21}}}}   % eq:comb:multmix
\newcommand{\prNNLOQCDpnNLOEWpMIX}{\ensuremath{\mathrm{NNLO}}}                          % eq:comb:addmixnnlo
\newcommand{\prNNLOQCDpnNLOEWpMIXpMIXfac}{\ensuremath{\mathrm{NNLO+MIX_{fact}^{21}}}} % eq:comb:multmixnnlo
\newcommand{\prNNLOQCDonNLOEW}{\ensuremath{\mathrm{NNLO+MIX_{fact}^{21+12}}}}                    % eq:comb:best
\newcommand{\prNNLOQCDonNLOEWpMIXfac}{\ensuremath{\mathrm{NNLO+MIX_{fact}^{21+12+22}}}}                    % eq:comb:best

\newcommand{\qbarq}{\ensuremath{\overset{\text{\fontsize{3}{0}\selectfont{\textsl{({\textbf{--}})}\!\!}}}{q}}}

\newcommand{\plotpath}{plots/}

\preprint{\begin{tabular}[t]{@{}r@{}}ZU-TH 69/26\\CERN-TH-2026-377
\end{tabular}}

\title{
Hadronic ZZ production: \\ a next-to-next-to-leading-order story
}

\author[1,2]{Luca Buonocore,}
\author[3]{Paolo Garbarino,}
\author[3]{Stefan Kallweit,}
\author[4]{Jonas M. Lindert,}
\author[5]{Lorenzo Mai}

\affiliation[1]{CERN, Theoretical Physics Department, 1211 Geneva 23, Switzerland}
\affiliation[2]{Albert Einstein Center for Fundamental Physics, Institut f\"ur Theoretische Physik, Universit\"at
Bern, Sidlerstrasse 5, 3012 Bern, Switzerland}
\affiliation[3]{Physik-Institut, Universit\"at Z\"urich, Winterthurerstrasse 190, 8057 Z\"urich, Switzerland}
\affiliation[4]{Department of Physics and Astronomy, University of Sussex, Brighton BN1 9QH, UK}
\affiliation[5]{Departamento de Física Teórica y del Cosmos, Universidad de Granada, Campus de Fuentenueva, 18071 Granada, Spain}

\abstract{
We present precise predictions for on-shell \mbox{$pp \to ZZ$} production at high energies
that include the full tower of next-to-next-to-leading-order (NNLO)
corrections of QCD, electroweak (EW), and mixed QCD--EW origin. 
In the TeV regime, both QCD and EW corrections may become very large: EW corrections are strongly
enhanced by Sudakov logarithms, while QCD corrections feature so-called giant 
$K$-factors. The mixed QCD--EW corrections, which are indispensable to reduce uncertainties as
large as $\mathcal{O}(100\%)$, which cannot be avoided in general by factorised approximations,
are explicitly calculated here for the first time.
This calculation is exact, except for the double-virtual contributions which are evaluated
in the logarithmic Sudakov approximation.
The NNLO EW corrections are constructed in a
virtual Sudakov approximation, which effectively integrates out QED radiation,
while the NNLO QCD corrections are exact.
This prescription is able to capture the dominant EW effects at high energies, and we apply it
to provide the full tower of NNLO predictions for key $ZZ$ observables relevant for probing
the Standard Model at the energy frontier.
Our calculation is carried out in the \Matrix{}+\OpenLoops framework and can be extended to
other on- and off-shell diboson processes.
}

\begin{document}

\maketitle

%%%%%%%%%%%%%%%%%%%%%%%%%%%%%%%%%%%%%%%%%%%%%%%%%%%%%%%%
\section{Introduction}\label{sec:_intro} 
%%%%%%%%%%%%%%%%%%%%%%%%%%%%%%%%%%%%%%%%%%%%%%%%%%%%%%%%

The production of $Z$-boson pairs is one of the key diboson processes at the
LHC. It tests the gauge structure of the Standard Model (SM) from the
electroweak (EW) scale up to the TeV regime. Owing to its sensitivity to
anomalous neutral triple gauge couplings,  absent in the SM at tree level, the
tails of the differential distributions provide a powerful indirect probe of
physics  beyond the SM
(BSM)~\cite{CMS:2017dzg,ATLAS:2017bcd,ATLAS:2019xhj,ATLAS:2019qet,CMS:2020gtj}.
$ZZ$ production is also an irreducible background to Higgs boson studies, in
particular to off-shell Higgs measurements, and to direct BSM
searches~\cite{ATLAS:2018jym,CMS:2019ekd,CMS:2022ley,ATLAS:2023dnm}. With the
data of Run~3 and of the High-Luminosity LHC, the precision of these measurements
will improve significantly, also at high transverse momenta~\cite{Azzi:2019yne},
and theoretical predictions at the percent level are required.

On the QCD side, the next-to-leading-order (NLO) corrections to $ZZ$ production
have been known for a long
time~\cite{Ohnemus:1990za,Mele:1990bq,Ohnemus:1994ff,Campbell:1999ah,Campbell:2011bn,Melia:2011tj,Baglio:2013toa},
and also the next-to-next-to-leading-order (NNLO) corrections to on-shell $ZZ$
production have been calculated~\cite{Cascioli:2014yka,Heinrich:2017bvg}, as well as those
for the leptonic final states $4\ell$ and
$2\ell2\nu$~\cite{Grazzini:2015hta,Kallweit:2018nyv}. These calculations are publicly
available in \Matrix~\cite{Grazzini:2017mhc} and MCFM~\cite{Campbell:2022gdq}.
NNLO predictions matched to
parton showers are also available~\cite{Alioli:2021egp,Buonocore:2021fnj}. The
loop-induced gluon-fusion channel, which enters at $\ord(\as ^2)$ and is thus
formally part of the NNLO QCD corrections, has been studied up to its NLO~\cite{Caola:2015psa},
also with leptonic decays~\cite{Caola:2016trd,Grazzini:2018owa} and matched to parton
showers~\cite{Alioli:2016xab,Alioli:2021wpn,Buonocore:2021fnj}.

On the EW side, the NLO corrections to on-shell $ZZ$ production are
known~\cite{Bierweiler:2013dja,Baglio:2013toa} and have been implemented in a 
parton-shower event generator~\cite{Gieseke:2014gka}. For off-shell $ZZ$
production with leptonic decays the NLO EW corrections have been calculated as
well~\cite{Biedermann:2016yvs,Biedermann:2016lvg}, also for polarised $Z$
bosons~\cite{Denner:2021csi}. They have been combined with NLO
QCD~\cite{Kallweit:2017khh},
matched to parton showers~\cite{Chiesa:2020ttl}, and multi-jet
merged~\cite{Bothmann:2021led}.
At large partonic centre-of-mass  energy, the EW corrections are
dominated by Sudakov logarithms~\cite{Fadin:1999bq,Kuhn:1999nn,Ciafaloni:2000df,Denner:2000jv,Denner:2001gw,Accomando:2004de},
which reach several tens of percent at NLO in the TeV region, so that also
two-loop EW effects are not negligible.
At next-to-leading-logarithmic (NLL) accuracy, the two-loop
Sudakov logarithms are predicted by infrared evolution
equations~\cite{Fadin:1999bq,Melles:2000gw,Melles:2001dh}, by soft-collinear
effective theory (SCET)~\cite{Chiu:2007dg,Chiu:2009mg}, and via diagrammatic 
computations in the eikonal approximation~\cite{Denner:2003wi,Denner:2006jr}. 
Their computation has recently
been automated in \OpenLoops~\cite{Lindert:2026ief}. An automated NLL resummation of 
EW Sudakov logarithms based on SCET was presented for off-shell diboson 
production in Ref.~\cite{Denner:2024yut}.

The combination of NNLO QCD and NLO EW corrections for vector-boson pair
production was presented in Ref.~\cite{Grazzini:2019jkl}. 
It was shown there that, in the tails of kinematic distributions, which are subject to
so-called giant QCD $K$-factors~\cite{Rubin:2010xp} and large EW Sudakov corrections,
any approximate combination of the QCD and EW expansions gives rise to sizeable uncertainties.
These uncertainties from estimating corrections of $\ord(\as\alpha)$ and beyond
can eventually only be reduced by computing the mixed QCD--EW corrections,
which is the main subject of this paper.

The size of the mixed QCD--EW effects depends strongly on the observable
under consideration.
Following the discussion and notation of Ref.~\cite{Grazzini:2019jkl}, at large transverse
momenta of the harder $Z$ boson, the NLO QCD cross section is dominated by hard-$Zj$
topologies, where this harder $Z$ boson recoils against a jet and the second $Z$
boson can be rather soft. These configurations, entering mostly through the quark--gluon partonic
channel, give rise to giant QCD $K$-factors.
The EW corrections that appropriately describe such configurations are, however,
not those of the production of a hard-$ZZ$ system, but of a hard-$Zj$ system.
Correspondingly, a factorised approach, which applies the calculated NLO EW corrections for
$ZZ$ production on top of the NLO QCD corrections in a multiplicative way, 
overestimates the EW effects. A purely additive approach, neglecting any mixed corrections,
obviously does the opposite, so none of these two approaches provides a reliable prediction,
and Ref.~\cite{Grazzini:2019jkl} suggests their average as a best prediction,
with half their spread as an uncertainty estimate.
In contrast, for large transverse momenta of the softer $Z$ boson,
at NLO QCD both $Z$ bosons are typically hard and QCD radiation is soft, so
a multiplicative combination that applies EW Sudakov logarithms referring to hard-$ZZ$
configurations on top is expected to be a good approximation.
The explicit computation of the mixed NNLO QCD--EW corrections allows us to test
these expectations quantitatively.
So far, complete NNLO mixed QCD--EW corrections of $\ord(\as\alpha)$ in hadronic collisions
have been computed only for the charged- and neutral-current Drell--Yan
processes~\cite{Buonocore:2021rxx,Bonciani:2021zzf,Buccioni:2022kgy,Armadillo:2022bgm,Armadillo:2024ncf}.

In this paper, we extend the work of Ref.~\cite{Grazzini:2019jkl} by presenting
the first combination of NNLO~QCD, NNLO EW and mixed NNLO QCD--EW corrections
for on-shell \mbox{$pp\to ZZ$} production.
The mixed QCD--EW corrections are calculated here for the first time, and they are exact
except for the double-virtual contributions.
The two-loop mixed QCD--EW virtual corrections, as well as the one-loop EW amplitude in the
interference with the one-loop QCD amplitude, are computed in the Sudakov approximation
with \OpenLoops~\cite{Lindert:2023fcu,OLmixednnlo}.
We exploit the factorisation of the QCD and EW virtual corrections in the high-energy limit:
the amplitude is obtained from the one-loop EW Sudakov correction and the exact one-loop QCD amplitude,
supplemented by the genuinely mixed, non-factorisable terms.
Instead, the double-real and real--virtual contributions of $\ord(\as\alpha)$ are
computed exactly, without relying on any factorisation assumption.
The infrared~(IR) singularities are cancelled by means of the 
$q_T$-subtraction formalism~\cite{Catani:2007vq} implemented in \Matrix~\cite{Grazzini:2017mhc},
extended to mixed QCD--EW corrections through an appropriate abelianisation
procedure~\cite{deFlorian:2018wcj,Buonocore:2019puv,Cieri:2020ikq,Buonocore:2021rxx}.
The NNLO EW corrections are obtained in the virtual EW Sudakov approximation,
as provided by \OpenLoops~\cite{Lindert:2026ief}.
In this approximation, the two-loop and squared one-loop EW corrections to the LO process are evaluated
in logarithmic approximation, and IR singularities of QED origin are subtracted at the hard scale,
effectively integrating out QED effects.

We present phenomenological results for the LHC at $\sqrt s=13$\,TeV in the differential distributions
of the transverse momenta of the harder and softer $Z$ boson and the invariant mass of the $Z$-boson pair,
both inclusively and with a dynamic veto against hard jets, which is designed to suppress hard QCD
radiation without introducing large logarithmic corrections. We compare the exact mixed 
corrections with their factorised approximation. Moreover, we combine them with the NNLO EW corrections,
and eventually consider factorised approaches to approximate contributions beyond NNLO,
which can at least serve as a means of estimating the associated uncertainty, and,
for observables dominated by hard-$ZZ$ configurations, improve the prediction.
Our calculation is carried out in the \MatrixOpenLoops framework 
and can be extended to other on-shell and off-shell diboson processes.

The paper is organised as follows. In Sec.~\ref{sec:nnlo_tower} we discuss the 
tower of NNLO contributions to $ZZ$ production: the perturbative expansion, the 
NNLO QCD, mixed QCD--EW and EW corrections as well as their combination. In 
Sec.~\ref{sec:mixed} we describe the Sudakov approximation 
for the two-loop mixed QCD--EW amplitude. 
In Sec.~\ref{sec:pheno} we present phenomenological results. Finally, our conclusions are 
summarised in Sec.~\ref{sec:conclusions}.

%%%%%%%%%%%%%%%%%%%%%%%%%%%%%%%%%%%%%%%%%%%%%%%%%%%%%%%%
\section{Tower of NNLO contributions to ZZ production}\label{sec:nnlo_tower}
%%%%%%%%%%%%%%%%%%%%%%%%%%%%%%%%%%%%%%%%%%%%%%%%%%%%%%%%

In this section, we describe the ingredients of our predictions for hadronic on-shell $ZZ$ production.
After introducing the combined perturbative expansion in the strong and EW couplings,
we discuss the three classes of NNLO corrections: NNLO QCD corrections in Sec.~\ref{sec:nnlo_qcd},
mixed QCD--EW corrections in Sec.~\ref{sec:nnlo_mix}, and NNLO EW corrections in Sec.~\ref{sec:nnlo_ew}.
Finally, in Sec.~\ref{sec:nnlo_comb} we discuss how QCD and EW corrections are combined.

%%%%%%%%%%%%%%%%%%%%%%%%%%%%%%%%%%%%%%%%%%%%%%%%%%%%%%%%
\subsection{Perturbative expansion}\label{sec:pt_exp}
%%%%%%%%%%%%%%%%%%%%%%%%%%%%%%%%%%%%%%%%%%%%%%%%%%%%%%%%

The differential cross section for on-shell \mbox{$pp\to ZZ$} production can be written as
a mixed coupling expansion,%
\begin{align}
d\sigma=\sum_{m,n\ge0}d\sigma^{(m,n)}\,,\qquad d\sigma^{(m,n)}=\ord\left(\as^m\alpha^{2+n}\right),
\label{eq:pt:exp}
\end{align}
in the strong coupling, \mbox{$\alphaS=\gs^2/4\pi$}, and the EW coupling, \mbox{$\alpha=e^2/4\pi$},
with the LO cross section of $\ord(\alpha^2)$ given by \mbox{$d\sigma_{\rm LO}=d\sigma^{(0,0)}$}.
Hence, $d\sigma^{(m,n)}$ is the contribution of $\ord(\as^m\alpha^{2+n})$ to the cross section and,
for \mbox{$(m,n)\neq(0,0)$}, we refer to it as the  $\ord(\as^m\alpha^n)$ correction relative to the LO. 
Up to NNLO, the contributing corrections are $d\sigma^{(1,0)}$ (NLO QCD) and $d\sigma^{(0,1)}$ (NLO EW),
as well as $d\sigma^{(2,0)}$ (NNLO QCD), $d\sigma^{(1,1)}$ (NNLO mixed QCD--EW), and $d\sigma^{(0,2)}$ (NNLO EW).
We write the individual perturbative contributions as correction factors with respect to the LO,
\begin{align}
d\sigma^{(m,n)}=d\sigma_{\rm LO}\,\delta^{(m,n)}\quad\left((m,n)\neq(2,0)\right),\qquad
d\sigma^{(2,0)}=d\sigma_{\rm LO}\,\delta^{(2,0)}+d\sigma^{gg}_{\rm LO}\,,
\label{eq:pt:delta}
\end{align}
where $d\sigma^{gg}_{\rm LO}$, the loop-induced gluon-fusion contribution,
which enters for the first time at $\ord(\as^2)$, interferes with the corrections
to the $q\bar{q}$ channel only beyond NNLO and is thus treated separately.
Similarly, the amplitude for \mbox{$q\bar q\to ZZ$} scattering is expanded as
\begin{align}
\label{eq:M:exp}
\mathcal M=\sum_{m,n}\mathcal M^{(m,n)}\,, \qquad \mathcal M^{(0,0)}=\mathcal M_0\,, \qquad \mathcal M^{(m,n)}= \ord\left(\gs^{2m}e^{2+2n}\right)\,.
\end{align}

The virtual amplitudes are computed in dimensional regularisation (DR) with all their poles
and depend on the choice of the DR scale $\mu_{\rm IR}$.
The IR poles are subtracted following Ref.~\cite{Catani:1998bh}, with the abelianisation of the
photon part for the mixed case~\cite{deFlorian:2018wcj}. 
We denote by $H^{(m,n)}$ the finite virtual corrections at a given order,
normalised to the squared Born amplitude.
At the one-loop level, we define
\begin{align}
H^{(m,n)}=\frac{1}{|\mathcal M_0|^2}\,\left.\twore\left\langle\mathcal M_0\middle|\,\mathcal M^{(m,n)}+\mathbf J^{(m,n)}\,\mathcal M_0\right\rangle\right|_{\varepsilon^0}, \quad \rm{with} \quad (m,n)=(1,0)~\rm{or}~(0,1)\,,
\label{eq:pt:h1}
\end{align}
where the operators $\mathbf J^{(m,n)}$ contain only the poles of the Catani operator
at \mbox{$\mu_{\rm IR}^2=Q^2$},  with $Q^2=\hat s$ the squared partonic centre-of-mass energy, and we need to consider only the coefficient of the finite term of the $\varepsilon$ expansion.
We refer to this scheme as ``CP''. 
For a generic $\mu_{\rm IR}$, the operators $\mathbf J^{(m,n)}$ contain factors of
$(\mu_{\rm IR}^2/Q^2)^{(m+n)\varepsilon}$, i.e.\ they scale like the poles of the corresponding
\mbox{$(m+n)$}-loop amplitudes, so that $H^{(m,n)}$ is free of IR poles and does not depend on $\mu_{\rm IR}$.
The term $\mathbf J^{(2,0)}$ explicitly corresponds to Ref.~\cite{Catani:1998bh}.
Thus, at the two-loop level the operators act on the complete $d$-dimensional one-loop amplitudes,
and we define
\begin{align}
H^{(2,0)}&=\frac{1}{|\mathcal M_0|^2}\,\twore\big\langle\mathcal M_0\big|\,\mathcal M^{(2,0)}+\mathbf J^{(1,0)}\,\mathcal M^{(1,0)}
+\mathbf J^{(2,0)}\,\mathcal M_0\big\rangle\Big|_{\varepsilon^0}\,,
\label{eq:pt:h20}\\
H^{(0,2)}&=\frac{1}{|\mathcal M_0|^2}\,\twore\big\langle\mathcal M_0\big|\,\mathcal M^{(0,2)}+\mathbf J^{(0,1)}\,\mathcal M^{(0,1)}
+\mathbf J^{(0,2)}\,\mathcal M_0\big\rangle\Big|_{\varepsilon^0}\,,
\label{eq:pt:h02}\\
H^{(1,1)}&=\frac{1}{|\mathcal M_0|^2}\,\twore\big\langle\mathcal M_0\big|\,\mathcal M^{(1,1)}+\mathbf J^{(0,1)}\,\mathcal M^{(1,0)}
+\mathbf J^{(1,0)}\,\mathcal M^{(0,1)}\nonumber\\
&\hspace*{11.65em}+\mathbf J^{(0,1)}\mathbf J^{(1,0)}\,\mathcal M_0
+\mathbf J^{(1,1)}\,\mathcal M_0\big\rangle\Big|_{\varepsilon^0}\,,
\label{eq:pt:h11}
\end{align}
where $\mathbf J^{(2,0)}$ and $\mathbf J^{(0,2)}$ are the pure-pole two-loop operators
at \mbox{$\mu_{\rm IR}^2=Q^2$} that render $H^{(2,0)}$ and $H^{(0,2)}$ finite, 
and $\mathbf J^{(1,1)}$ contains the genuinely mixed pole of the abelianised
two-loop operator~\cite{deFlorian:2018wcj}, which is not included in the
product $\mathbf J^{(0,1)}\mathbf J^{(1,0)}$. Being a pure pole, it removes the
residual single pole of $\mathcal M^{(1,1)}$ without adding finite terms.
In \mbox{Eqs.~\eqref{eq:pt:h20}--\eqref{eq:pt:h11}},
the one-loop operators act on the complete $d$-dimensional one-loop amplitudes, 
so that the products of the one-loop poles with the $\ord(\varepsilon)$ terms
of the one-loop amplitudes are also subtracted.
Equations~\eqref{eq:pt:h20}--\eqref{eq:pt:h11} thus correspond to the perturbative
expansion of a multiplicative minimal subtraction scheme,
i.e.\ to the $\overline{\rm MS}$ scheme of Refs.~\cite{Becher:2009cu,Becher:2009qa}
at \mbox{$\mu=Q$}, up to the normalisation of the $d$-dimensional loop factor,
$1/\Gamma(1-\varepsilon)$ instead of $e^{-\varepsilon\gamma_E}$.
For their use in the $q_T$-subtraction formalism of Eq.~\eqref{eq:pt:qt} below,
the finite remainders of the NNLO QCD and mixed QCD--EW corrections are subsequently
transformed to the $q_T$ scheme~\cite{Catani:2013tia}, which differs from the CP scheme by finite terms,
including those due to the different loop normalisation (see Sec.~\ref{sec:mixed}).

The IR singularities of the real and virtual contributions are cancelled within
the $q_T$-subtraction formalism~\cite{Catani:2007vq} extended to mixed QCD--EW
corrections~\cite{deFlorian:2018wcj,Buonocore:2019puv,Cieri:2020ikq,Buonocore:2021rxx}. 
Each NNLO contribution of Eq.~\eqref{eq:pt:exp} is evaluated as
\begin{align}
d\sigma^{(m,n)}=\mathcal H^{(m,n)}\otimes d\sigma_{\rm LO}+\left[d\sigma^{(m,n)}_{\rm R}-d\sigma^{(m,n)}_{\rm CT}\right],
\label{eq:pt:qt}
\end{align}
where $d\sigma^{(m,n)}_{\rm R}$ is the real contribution, in which the $ZZ$ pair recoils
against QCD and/or QED radiation with finite transverse momentum $q_T$,
and $d\sigma^{(m,n)}_{\rm CT}$ is the counterterm that cancels its singular behaviour for \mbox{$q_T\to0$}.
We do not consider the effect of massive gauge-boson or Higgs radiation at higher orders in the EW coupling.
Such processes are individually IR finite, generally give rise to distinct final-state signatures,
and should therefore be treated separately. The hard-collinear coefficient $\mathcal H^{(m,n)}$,
convolved with the LO cross section in the momentum fractions of the incoming partons,
comprises the IR-subtracted virtual corrections $H^{(m,n)}$, defined in the
$q_T$ scheme (see Sec.~\ref{sec:mixed}), together with process-independent soft and collinear contributions,
\begin{align}
\label{eq:hcdef}
{\cal H}^{(m,n)}=H^{(m,n)}\delta(1-z_1)\delta(1-z_2)+\delta{\cal H}^{(m,n)}\,,
\end{align}
where $z_{1/2}$ are the longitudinal momentum fractions of the incoming partons after emission,
such that $H^{(m,n)}$ contributes only at  \mbox{$z_1=z_2=1$}. 
The two-loop amplitudes thus enter only through $H^{(m,n)}$: $H^{(2,0)}$ for the
NNLO QCD corrections and $H^{(1,1)}$ for the
mixed QCD--EW corrections, while for the
NNLO EW corrections only the virtual contribution of $\ord(\alpha^2)$
is retained. 
In Eq.~\eqref{eq:hcdef} the one-loop$\times$one-loop contributions are contained in $\delta{\cal H}^{(m,n)}$.

In the high-energy regime, where all invariants satisfy
\begin{align}\label{la}
|r_{jk}|=|(p_j+p_k)^2|\approx2|p_jp_k|\sim Q^2\gg m_W^2\,,\qquad j\neq k\,,
\end{align}
the virtual corrections with \mbox{$n\ge1$} are enhanced by EW Sudakov logarithms, \mbox{$L=\log(Q^2/m_W^2)$}\,, and take the form
\begin{align}
H^{(m,n)}=\left(\frac{\as}{4\pi}\right)^m\left(\frac{\alpha}{4\pi}\right)^n\sum_{k=0}^{2(m+n)}c^{(m,n)}_k\,L^k\,.
\label{eq:logs}
\end{align}

We refer to the terms $L^{2(m+n)-k}$, $k=0,1,2,3$, as leading (LL), next-to-leading (NLL),
next-to-next-to-leading (NNLL) and next-to-next-to-next-to-leading (N3LL) logarithms, respectively,
and we say that $H^{(m,n)}$ is computed at N$k$LL accuracy if all terms $L^j$ with $j\ge2(m+n)-k$ are included.%
\footnote{In QCD resummation, the logarithmic accuracy is usually defined in the exponent
of the resummed cross section, where N$k$LL refers to the towers $\as^n L^{n+1-j}$
with $j\le k$. Here, at fixed-order, we use a different counting,
which is customary in the EW Sudakov literature~\cite{Denner:2000jv,Pozzorini:2001rs}.} 
In the logarithmic approximation (LA), only the logarithmically enhanced terms of
Eq.~\eqref{eq:logs} are retained, while the constants $c^{(m,n)}_0$ are neglected.

The NLO QCD corrections $d\sigma^{(1,0)}$ to $ZZ$ production comprise the one-loop
QCD virtual corrections to \mbox{$q\bar q\to ZZ$} as well as the real-emission processes
\mbox{$q\bar q\to ZZg$} and \mbox{$\qbarq g\to ZZ\qbarq$}.
They increase the inclusive cross section by about $40$--$50\%$~\cite{Grazzini:2019jkl}.
In the tails of the distributions, their size depends strongly on the observable.
At large transverse momentum of the harder $Z$ boson, the real corrections open up configurations
where the hard $Z$ boson recoils against a jet while the second $Z$ boson can be soft.
These configurations, which are absent at LO, give rise to
giant $K$-factors~\cite{Rubin:2010xp,Grazzini:2019jkl},
while observables that require both $Z$ bosons to be hard, such as the
transverse momentum of the softer $Z$ boson, receive moderate QCD corrections.

We compute the NLO EW corrections $d\sigma^{(0,1)}$ to on-shell $ZZ$ production in the same way
as in  the corresponding off-shell process in Ref.~\cite{Grazzini:2019jkl}.
They comprise the one-loop EW virtual corrections to \mbox{$q\bar q\to ZZ$} as well as
the real-emission processes \mbox{$q\bar q\to ZZ\gamma$} and \mbox{$\qbarq\gamma\to ZZ\qbarq$}. Since the $Z$ bosons are kept on-shell,
photons are emitted only by the initial-state quarks, and there is no photon-induced
contribution at LO and in the virtual corrections.
In the high-energy tails, the NLO EW corrections are dominated by virtual EW Sudakov logarithms
of the form $\alpha (L^2+L)$~\cite{Denner:2000jv,Accomando:2004de,Lindert:2023fcu,Lindert:2026ief},
whose size depends on the \mbox{SU(2)$\times$U(1)} quantum numbers of the
external particles and which reach several tens of percent at the TeV scale.

In the following section, we detail the corresponding structure of the
NNLO QCD, NNLO mixed QCD--EW, and NNLO EW contributions.

%%%%%%%%%%%%%%%%%%%%%%%%%%%%%%%%%%%%%%%%%%%%%%%%%%%%%%%%
\subsection{NNLO QCD}\label{sec:nnlo_qcd}
%%%%%%%%%%%%%%%%%%%%%%%%%%%%%%%%%%%%%%%%%%%%%%%%%%%%%%%%

The NNLO QCD corrections $d\sigma^{(2,0)}$ to on-shell $ZZ$ production are 
computed as in Ref.~\cite{Cascioli:2014yka}. The double-virtual contributions in 
the \mbox{$q\bar q$} channel consist of $H^{(2,0)}$ as defined in 
Eq.~\eqref{eq:pt:h20}, and of the square of the one-loop QCD amplitude. 
The real--virtual contributions consist of the one-loop QCD corrections to
\mbox{$q\bar q\to ZZg$} and \mbox{$\qbarq g\to ZZ\qbarq$}.
The double-real contributions
consist of the tree-level processes \mbox{$q\bar q\to ZZgg$},
\mbox{$\qbarq g\to ZZ\qbarq g$}
and \mbox{$gg\to ZZq\bar q$}, and of the four-quark processes
\mbox{$q\bar q\to ZZq'\bar q'$}. For the latter, both \mbox{$q=q'$}
and \mbox{$q\neq q'$} contribute, and all crossings of (anti-)quarks
between initial and final states are understood.

At the same order the loop-induced process \mbox{$gg\to ZZ$} enters for the first time,
through the square of a finite one-loop amplitude.
This contribution, $d\sigma^{gg}_{\rm LO}$ in Eq.~\eqref{eq:pt:delta},
is enhanced by the gluon luminosity and provides about $60\%$ of the NNLO QCD correction
to the inclusive cross section, which increases the NLO result by
$11$--$17\%$ for $\sqrt s=7$--$14$\,TeV~\cite{Cascioli:2014yka}.
Being of LO accuracy, it carries sizeable scale uncertainties, and its NLO corrections,
of $\ord(\as^3)$ and not included here,
increase it by $\ord(50$--$100\%)$~\cite{Caola:2015psa,Grazzini:2018owa}.
As in Ref.~\cite{Grazzini:2019jkl}, $d\sigma^{gg}_{\rm LO}$ is kept separate from $\delta^{(2,0)}$ and
is always included additively in the combination with EW corrections (see Sec.~\ref{sec:nnlo_comb}).

In the tails of the distributions, the NNLO QCD corrections follow the pattern of those at NLO QCD (see Sec.~\ref{sec:pt_exp}). Observables that require both $Z$ bosons to be hard,
such as $p_{\rT,Z_2}$, receive moderate corrections.
At large $p_{\rT,Z_1}$, instead, the cross section is dominated by the hard-$Zj$ topologies
that open up at NLO, so that $d\sigma^{(2,0)}$ is sizeable as it effectively provides their
NLO QCD correction, but without further giant $K$-factors~\cite{Grazzini:2019jkl}. 

%%%%%%%%%%%%%%%%%%%%%%%%%%%%%%%%%%%%%%%%%%%%%%%%%%%%%%%%
\subsection{NNLO mixed QCD--EW}\label{sec:nnlo_mix}
%%%%%%%%%%%%%%%%%%%%%%%%%%%%%%%%%%%%%%%%%%%%%%%%%%%%%%%%

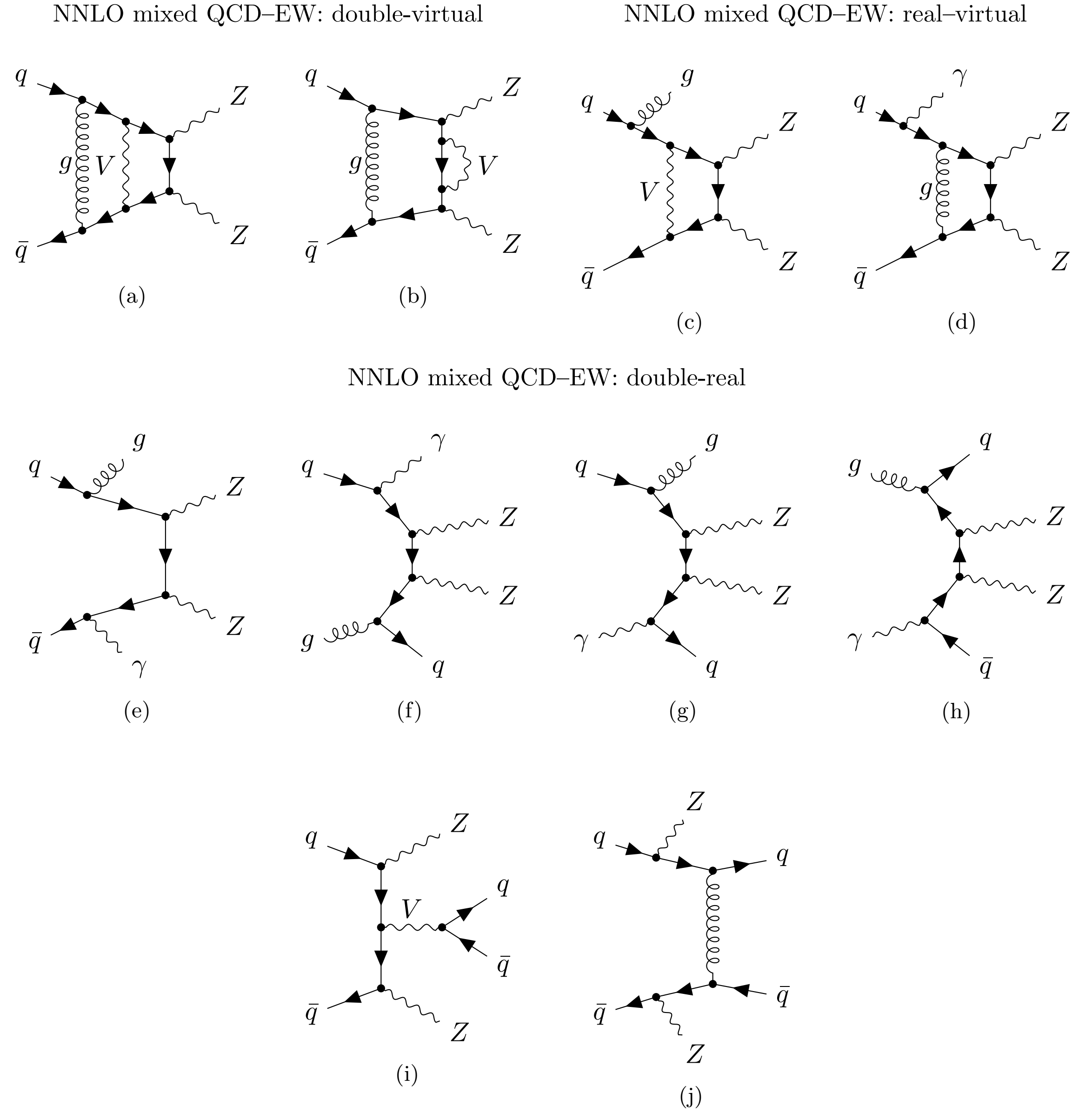
\begin{figure}[t]\centering
\tikzset{mixch/.style={x=0.62cm, y=0.62cm, baseline=(current bounding box.center), /tikzfeynman/every dot={/tikz/minimum size=1mm}}}
\begin{minipage}[t]{0.49\textwidth}\centering {\small NNLO mixed QCD--EW: double-virtual}\\[1mm]
\subfloat[]{\begin{tikzpicture}[mixch]\begin{feynman}
  \vertex (i1) at (-0.4,2) {\(q\)}; \vertex (i2) at (-0.4,-2) {\(\bar q\)};
  \vertex[dot] (p1) at (1.0,1.5) {}; \vertex[dot] (p2) at (2.0,1.0) {}; \vertex[dot] (a) at (3,0.6) {};
  \vertex[dot] (p4) at (1.0,-1.5) {}; \vertex[dot] (p3) at (2.0,-1.0) {}; \vertex[dot] (b) at (3,-0.6) {};
  \vertex (f1) at (4.6,1.6) {\(Z\)}; \vertex (f2) at (4.6,-1.6) {\(Z\)};
  \diagram*{ (i1) -- [fermion] (p1) -- [fermion] (p2) -- [fermion] (a) -- [fermion] (b) -- [fermion] (p3) -- [fermion] (p4) -- [fermion] (i2),
              (p1) -- [gluon, edge label'=\(g\)] (p4), (p2) -- [boson, edge label'=\(V\)] (p3), (a) -- [boson] (f1), (b) -- [boson] (f2) };
\end{feynman}\end{tikzpicture}}\hspace{4mm}
\subfloat[]{\begin{tikzpicture}[mixch]\begin{feynman}
  \vertex (i1) at (0,2) {\(q\)}; \vertex (i2) at (0,-2) {\(\bar q\)};
  \vertex[dot] (p1) at (1.4,1.3) {}; \vertex[dot] (a) at (3,1.0) {}; \vertex[dot] (m1) at (3,0.55) {}; \vertex[dot] (m2) at (3,-0.55) {};
  \vertex[dot] (b) at (3,-1.0) {}; \vertex[dot] (p4) at (1.4,-1.3) {};
  \vertex (f1) at (4.6,1.8) {\(Z\)}; \vertex (f2) at (4.6,-1.8) {\(Z\)};
  \diagram*{ (i1) -- [fermion] (p1) -- [fermion] (a) -- [plain] (m1) -- [fermion] (m2) -- [plain] (b) -- [fermion] (p4) -- [fermion] (i2),
              (p1) -- [gluon, edge label'=\(g\)] (p4), (m1) -- [boson, half left, looseness=1.6, edge label=\(V\)] (m2), (a) -- [boson] (f1), (b) -- [boson] (f2) };
\end{feynman}\end{tikzpicture}}
\end{minipage}\hfill
\begin{minipage}[t]{0.49\textwidth}\centering {\small NNLO mixed QCD--EW: real--virtual}\\[1mm]
\subfloat[]{\begin{tikzpicture}[mixch]\begin{feynman}
  \vertex (i1) at (0,2) {\(q\)}; \vertex (i2) at (0,-2) {\(\bar q\)};
  \vertex[dot] (p0) at (1.0,1.5) {}; \vertex[dot] (p1) at (1.9,1.05) {}; \vertex[dot] (a) at (3,0.6) {};
  \vertex[dot] (p4) at (1.9,-1.05) {}; \vertex[dot] (b) at (3,-0.6) {};
  \vertex (g) at (2.3,2.6) {\(g\)};
  \vertex (f1) at (4.6,1.6) {\(Z\)}; \vertex (f2) at (4.6,-1.6) {\(Z\)};
  \diagram*{ (i1) -- [fermion] (p0) -- [fermion] (p1) -- [fermion] (a) -- [fermion] (b) -- [fermion] (p4) -- [fermion] (i2),
             (p0) -- [gluon] (g), (p1) -- [boson, edge label'=\(V\)] (p4), (a) -- [boson] (f1), (b) -- [boson] (f2) };
\end{feynman}\end{tikzpicture}}\hspace{4mm}
\subfloat[]{\begin{tikzpicture}[mixch]\begin{feynman}
  \vertex (i1) at (0,2) {\(q\)}; \vertex (i2) at (0,-2) {\(\bar q\)};
  \vertex[dot] (p0) at (1.0,1.5) {}; \vertex[dot] (p1) at (1.9,1.05) {}; \vertex[dot] (a) at (3,0.6) {};
  \vertex[dot] (p4) at (1.9,-1.05) {}; \vertex[dot] (b) at (3,-0.6) {};
  \vertex (ph) at (2.3,2.6) {\(\gamma\)};
  \vertex (f1) at (4.6,1.6) {\(Z\)}; \vertex (f2) at (4.6,-1.6) {\(Z\)};
  \diagram*{ (i1) -- [fermion] (p0) -- [fermion] (p1) -- [fermion] (a) -- [fermion] (b) -- [fermion] (p4) -- [fermion] (i2),
             (p0) -- [photon] (ph),  (p1) -- [gluon, edge label'=\(g\)] (p4), (a) -- [boson] (f1), (b) -- [boson] (f2) };
\end{feynman}\end{tikzpicture}}
\end{minipage}

\vspace{4mm}
{\small NNLO mixed QCD--EW: double-real}\\[1mm]
\subfloat[]{\begin{tikzpicture}[mixch]\begin{feynman}
  \vertex (i1) at (0,2) {\(q\)}; \vertex (i2) at (0,-2) {\(\bar q\)};
  \vertex[dot] (p0) at (1.2,1.4) {}; \vertex[dot] (a) at (3,0.9) {}; \vertex[dot] (b) at (3,-0.9) {}; \vertex[dot] (p4) at (1.2,-1.4) {};
  \vertex (g) at (2.4,2.6) {\(g\)}; \vertex (ph) at (2.4,-2.6) {\(\gamma\)};
  \vertex (f1) at (4.6,1.6) {\(Z\)}; \vertex (f2) at (4.6,-1.6) {\(Z\)};
  \diagram*{ (i1) -- [fermion] (p0) -- [fermion] (a) -- [fermion] (b) -- [fermion] (p4) -- [fermion] (i2),
             (p0) -- [gluon] (g), (p4) -- [photon] (ph), (a) -- [boson] (f1), (b) -- [boson] (f2) };
\end{feynman}\end{tikzpicture}}\hspace{4mm} 
\subfloat[]{\begin{tikzpicture}[mixch]\begin{feynman}
  \vertex (i1) at (0,2) {\(q\)}; \vertex (i2) at (0,-2) {\(g\)};
  \vertex[dot] (v1) at (1.6,1.5) {}; \vertex[dot] (v2) at (2.4,0.5) {}; \vertex[dot] (v3) at (2.4,-0.5) {}; \vertex[dot] (v4) at (1.6,-1.5) {};
  \vertex (ph) at (3.0,2.6) {\(\gamma\)}; \vertex (f1) at (4.6,0.9) {\(Z\)}; \vertex (f2) at (4.6,-0.9) {\(Z\)};
  \vertex (q) at (3.0,-2.6) {\(q\)};
  \diagram*{ (i1) -- [fermion] (v1) -- [fermion] (v2) -- [fermion] (v3) -- [fermion] (v4), (v4) -- [fermion] (q),
             (i2) -- [gluon] (v4), (v1) -- [photon] (ph), (v2) -- [boson] (f1), (v3) -- [boson] (f2) };
\end{feynman}\end{tikzpicture}}\hspace{4mm}
\subfloat[]{\begin{tikzpicture}[mixch]\begin{feynman}
  \vertex (i1) at (0,2) {\(q\)}; \vertex (i2) at (0,-2) {\(\gamma\)};
  \vertex[dot] (v1) at (1.6,1.5) {}; \vertex[dot] (v2) at (2.4,0.5) {}; \vertex[dot] (v3) at (2.4,-0.5) {}; \vertex[dot] (v4) at (1.6,-1.5) {};
  \vertex (g) at (3.0,2.6) {\(g\)}; \vertex (f1) at (4.6,0.9) {\(Z\)}; \vertex (f2) at (4.6,-0.9) {\(Z\)};
  \vertex (q) at (3.0,-2.6) {\(q\)};
  \diagram*{ (i1) -- [fermion] (v1) -- [fermion] (v2) -- [fermion] (v3) -- [fermion] (v4), (v4) -- [fermion] (q),
             (i2) -- [photon] (v4), (v1) -- [gluon] (g), (v2) -- [boson] (f1), (v3) -- [boson] (f2) };
\end{feynman}\end{tikzpicture}}\hspace{4mm}
\subfloat[]{\begin{tikzpicture}[mixch]\begin{feynman}
  \vertex (i1) at (0,2) {\(g\)}; \vertex (i2) at (0,-2) {\(\gamma\)};
  \vertex[dot] (v1) at (1.6,1.5) {}; \vertex[dot] (v2) at (2.4,0.5) {}; \vertex[dot] (v3) at (2.4,-0.5) {}; \vertex[dot] (v4) at (1.6,-1.5) {};
  \vertex (q) at (3.0,2.6) {\(q\)}; \vertex (f1) at (4.6,0.9) {\(Z\)}; \vertex (f2) at (4.6,-0.9) {\(Z\)};
  \vertex (qb) at (3.0,-2.6) {\(\bar q\)};
  \diagram*{ (qb) -- [fermion] (v4) -- [fermion] (v3) -- [fermion] (v2) -- [fermion] (v1) -- [fermion] (q),
             (i1) -- [gluon] (v1), (i2) -- [photon] (v4), (v2) -- [boson] (f1), (v3) -- [boson] (f2) };
\end{feynman}\end{tikzpicture}}
\vspace{3mm}
\\[1mm]
\subfloat[]{\begin{tikzpicture}[mixch]\begin{feynman}
  \vertex (i1) at (0,2) {\(q\)}; \vertex (i2) at (0,-2) {\(\bar q\)};
  \vertex[dot] (a) at (1.6,1.4) {}; \vertex[dot] (b) at (1.6,0) {}; \vertex[dot] (c) at (1.6,-1.4) {};
  \vertex (f1) at (3.4,2.4) {\(Z\)}; \vertex (f2) at (3.4,-2.4) {\(Z\)};
  \vertex[dot] (v) at (3.0,0) {}; \vertex (q1) at (4.4,0.9) {\(q\)}; \vertex (q2) at (4.4,-0.9) {\(\bar q\)};
  \diagram*{ (i1) -- [fermion] (a) -- [fermion] (b) -- [fermion] (c) -- [fermion] (i2),
             (a) -- [boson] (f1), (c) -- [boson] (f2), (b) -- [boson, edge label=\(V\)] (v),
             (v) -- [fermion] (q1), (q2) -- [fermion] (v) };
\end{feynman}\end{tikzpicture}}\hspace{8mm}
\subfloat[]{\begin{tikzpicture}[mixch]\begin{feynman}
  \vertex (i1) at (0,2) {\(q\)}; \vertex (i2) at (0,-2) {\(\bar q\)};
  \vertex[dot] (a) at (1.3,1.6) {}; \vertex[dot] (b) at (2.6,1.3) {}; \vertex (o1) at (4.2,1.6) {\(q\)};
  \vertex[dot] (c) at (1.3,-1.6) {}; \vertex[dot] (d) at (2.6,-1.3) {}; \vertex (o2) at (4.2,-1.6) {\(\bar q\)};
  \vertex (f1) at (2.2,2.9) {\(Z\)}; \vertex (f2) at (2.2,-2.9) {\(Z\)};
  \diagram*{ (i1) -- [fermion] (a) -- [fermion] (b) -- [fermion] (o1),
             (o2) -- [fermion] (d) -- [fermion] (c) -- [fermion] (i2),
             (a) -- [boson] (f1), (c) -- [boson] (f2), (b) -- [gluon] (d) };
\end{feynman}\end{tikzpicture}}

\caption{Sample of NNLO mixed QCD--EW diagrams for $pp\to ZZ$: double-virtual (a, b),  real--virtual (c, d), double-real (e, f, g, h) diagrams, and EW (i) and QCD (j) amplitudes of the four-quark channel $q\bar q\to ZZq\bar q$, whose interference contributes at $\ord(\as\alpha)$.} 
\label{fig:mix_channels}
\end{figure}

The $\ord(\as \alpha)$ corrections to \mbox{$pp\to ZZ$} consist of three types of 
contributions, illustrated in Fig.~\ref{fig:mix_channels}.
The double-virtual contributions in the $q\bar q$ channel comprise the interference of
the two-loop mixed QCD--EW amplitude with the Born amplitude and  the 
interference of the one-loop QCD and one-loop EW amplitudes. The real--virtual 
contributions consist of the one-loop EW corrections to \mbox{$q\bar q\to ZZg$} and 
\mbox{$\qbarq g\to ZZ\qbarq$} as well as the one-loop QCD corrections to \mbox{$q\bar q\to ZZ\gamma$} and 
\mbox{$\qbarq\gamma\to ZZ\qbarq$}. The double-real contributions are given by the tree-level 
processes \mbox{$q\bar q\to ZZg\gamma$}, 
\mbox{$\qbarq g\to ZZ\qbarq \gamma$},
\mbox{$\qbarq \gamma\to ZZ\qbarq g$},
\mbox{$g\gamma\to ZZq\bar q$}, and \mbox{$q\bar q\to ZZq'\bar q'$}.
For the latter,
all crossings of (anti-)quarks between initial and final states are understood.

The double-real four-quark channels \mbox{$q\bar q\to ZZq'\bar q'$} and their 
crossings, e.g.\ \mbox{$qq'\to ZZqq'$}, contribute through the interference of QCD 
amplitudes of $\ord(\gs^2e^2)$ with EW amplitudes of $\ord(e^4)$. By 
colour conservation, this interference is non-vanishing only between diagrams 
with different pairings of the quarks into fermion lines, i.e.~for identical quark flavours or,
through $W$ exchange, for quarks of the same weak isodoublet.
The EW amplitudes 
include triboson topologies, in which the $q'\bar q'$ pair originates from an
$s$-channel $W$ or $Z$ boson, and vector-boson scattering topologies. The 
(pseudo-)resonant\footnote{In the interference, the resonant propagator enters only 
linearly rather than squared, so instead of a resonance it gives rise to an 
integrable pseudo-resonance, for which the width acts as a regulator.} internal $W$ and $Z$
propagators are regularised by their physical widths, while the 
external $Z$ bosons are kept on-shell.
The same procedure was adopted for the 
four-quark channels that contribute to the NLO EW corrections to
\mbox{$pp\to W+$multijets}~\cite{Kallweit:2014xda}.

The exact two-loop amplitude $\mathcal M^{(1,1)}$ for \mbox{$q\bar q\to ZZ$} is currently not 
available. Its IR poles are fixed by the Catani operators of 
Eq.~\eqref{eq:pt:h11}, and we compute its finite part in the Sudakov 
approximation within \OpenLoops (see Sec.~\ref{sec:mixed}), which is one of the main 
novelties of this work. The approximation is justified in the regime of 
Eq.~\eqref{la}, i.e.\ in the high-energy tails, where the mixed corrections 
matter most.
In the bulk of the cross section, where \eqref{la} is not fulfilled, 
$\mathcal{O}(\as\alpha)$ accuracy cannot be guaranteed based on our approximation.
However, our construction ensures IR cancellation, and in Sec.~\ref{sec:mixed} we provide an
estimate for $\mathcal{O}(\as\alpha)$ effects not covered by the Sudakov approximation.

%%%%%%%%%%%%%%%%%%%%%%%%%%%%%%%%%%%%%%%%%%%%%%%%%%%%%%%%
\subsection{NNLO EW}\label{sec:nnlo_ew}
%%%%%%%%%%%%%%%%%%%%%%%%%%%%%%%%%%%%%%%%%%%%%%%%%%%%%%%%

The complete NNLO EW corrections $d\sigma^{(0,2)}$ to $ZZ$ production are not
known to date. In the high-energy tails, however, they are dominated by two-loop
Sudakov logarithms, which can be computed in the Sudakov approximation of
Eq.~\eqref{eq:logs} through their implementation in OpenLoops~~\cite{Lindert:2026ief}.
The real-photon-emission contributions of $\ord(\alpha^2)$ are not included, so that
no NNLO QED subtraction is needed. Instead, the QED IR poles are subtracted at
the hard scale, \mbox{$\mu_{\rm IR}^2=Q^2$}, in the CP scheme of Eq.~\eqref{eq:pt:h02},
which effectively integrates out QED radiation. This is justified for
observables that are inclusive with respect to photon emission. The observables
considered here are of this type, since the on-shell $Z$ bosons do not radiate
and the photons emitted by the initial-state quarks enter only through their
recoil. For leptonic $Z$ decays, despite the residual sensitivity to the
lepton--photon recombination cone induced by the selection cuts, we
expect this approximation to provide a reasonable description of the
high-energy tails of observables built from dressed leptons, where
real and virtual QED corrections largely cancel and the observables
are probed away from resonance peaks. 

\begin{figure}[t]\centering
\tikzset{mixch/.style={x=0.62cm, y=0.62cm, baseline=(current bounding box.center), /tikzfeynman/every dot={/tikz/minimum size=1mm}}}
{\small NNLO EW: two-loop virtual}\\[1mm]
\subfloat[]{\begin{tikzpicture}[mixch]\begin{feynman}
  \vertex (i1) at (-0.4,2) {\(q\)}; \vertex (i2) at (-0.4,-2) {\(\bar q\)};
  \vertex[dot] (p1) at (1.0,1.5) {}; \vertex[dot] (p2) at (2.0,1.0) {}; \vertex[dot] (a) at (3,0.6) {};
  \vertex[dot] (p4) at (1.0,-1.5) {}; \vertex[dot] (p3) at (2.0,-1.0) {}; \vertex[dot] (b) at (3,-0.6) {};
  \vertex (f1) at (4.6,1.6) {\(Z\)}; \vertex (f2) at (4.6,-1.6) {\(Z\)};
  \diagram*{ (i1) -- [fermion] (p1) -- [fermion] (p2) -- [fermion] (a) -- [fermion] (b) -- [fermion] (p3) -- [fermion] (p4) -- [fermion] (i2),
             (p1) -- [boson, edge label'=\(V_1\)] (p4), (p2) -- [boson, edge label=\(V_2\)] (p3), (a) -- [boson] (f1), (b) -- [boson] (f2) };
\end{feynman}\end{tikzpicture}}\hspace{4mm}
\subfloat[]{\begin{tikzpicture}[mixch]\begin{feynman}
  \vertex (i1) at (0,2) {\(q\)}; \vertex (i2) at (0,-2) {\(\bar q\)};
  \vertex[dot] (p1) at (1.4,1.3) {}; \vertex[dot] (a) at (3,1.0) {}; \vertex[dot] (m1) at (3,0.55) {}; \vertex[dot] (m2) at (3,-0.55) {};
  \vertex[dot] (b) at (3,-1.0) {}; \vertex[dot] (p4) at (1.4,-1.3) {};
  \vertex (f1) at (4.6,1.8) {\(Z\)}; \vertex (f2) at (4.6,-1.8) {\(Z\)};
  \diagram*{ (i1) -- [fermion] (p1) -- [fermion] (a) -- [plain] (m1) -- [fermion] (m2) -- [plain] (b) -- [fermion] (p4) -- [fermion] (i2),
             (p1) -- [boson, edge label'=\(V_1\)] (p4), (m1) -- [boson, half left, looseness=1.6, edge label=\(V_2\)] (m2), (a) -- [boson] (f1), (b) -- [boson] (f2) };
\end{feynman}\end{tikzpicture}}\hspace{4mm}
\subfloat[]{\begin{tikzpicture}[mixch]\begin{feynman}
  \vertex (i1) at (-0.4,2) {\(q\)}; \vertex (i2) at (-0.4,-2) {\(\bar q\)};
  \vertex[dot] (p1) at (1.0,1.5) {}; \vertex[dot] (a) at (2.0,1.0) {}; \vertex[dot] (b) at (2.0,-1.0) {}; \vertex[dot] (p4) at (1.0,-1.5) {};
  \vertex[dot] (c) at (3.2,1.0) {}; \vertex[dot] (d) at (3.2,-1.0) {};
  \vertex (f1) at (4.6,1.6) {\(Z\)}; \vertex (f2) at (4.6,-1.6) {\(Z\)};
  \diagram*{ (i1) -- [fermion] (p1) -- [fermion] (a) -- [fermion, edge label=\(q'\)] (b) -- [fermion] (p4) -- [fermion] (i2),
             (p1) -- [boson, edge label'=\(V_1\)] (p4),
             (a) -- [boson, edge label=\(W\)] (c), (b) -- [boson, edge label'=\(W\)] (d), (c) -- [boson, edge label=\(W\)] (d),
             (c) -- [boson] (f1), (d) -- [boson] (f2) };
\end{feynman}\end{tikzpicture}}
\caption{Sample of  EW two-loop virtual diagrams for
 $pp\to ZZ$ with $V_1,V_2 \in \{\gamma,Z,W^\pm\}$.}
\label{fig:ew_channels}
\end{figure}
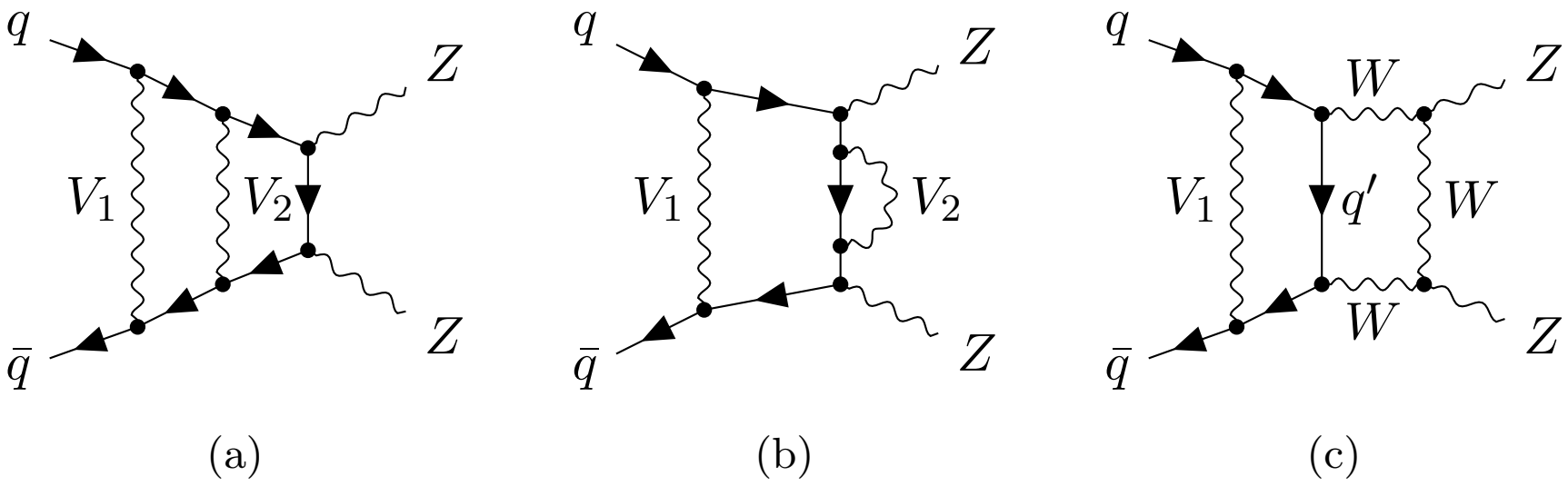

The two-loop corrections $H^{(0,2)}$ are computed at NLL accuracy, i.e.\ including the
terms $L^4$ and $L^3$ of Eq.~\eqref{eq:logs}.
They are obtained diagrammatically via the \OpenLoops pseudo-counterterm approach introduced in
Refs.~\cite{Lindert:2023fcu,Lindert:2026ief}, including the running of the couplings,
and reproduce the exponentiation of the one-loop corrections predicted by the
infrared evolution equations~\cite{Fadin:1999bq,Melles:2000gw,Melles:2001dh}
and by SCET~\cite{Chiu:2007dg,Chiu:2009mg}, as derived for external fermions in
Refs.~\cite{Denner:2006jr,Denner:2008yn}. 
Representative diagrams are shown in Fig.~\ref{fig:ew_channels}.
For external gauge bosons, as in \mbox{$q\bar q\to ZZ$}, the EW generators acting on the boson legs
do not commute with those acting on the quarks, and additional non-abelian terms
arise at LL and NLL accuracies; they are included in the implementation of Ref.~\cite{Lindert:2026ief}.
The IR poles are subtracted in the CP scheme of Eq.~\eqref{eq:pt:h02}, so that,
apart from these non-abelian and running-coupling terms, $H^{(0,2)}$ is given by the
exponentiation of the finite one-loop Sudakov correction,
and the one-loop$\times$one-loop contributions are evaluated in the Sudakov approximation as well.
Contrary to the mixed QCD--EW case, the NNLL terms of the two-loop EW corrections do not
factorise into products of one-loop quantities, and they are not included,
so that the obtained NNLO EW correction is NLL accurate.

%%%%%%%%%%%%%%%%%%%%%%%%%%%%%%%%%%%%%%%%%%%%%%%%%%%%%%%%
\subsection{Combination of QCD and EW corrections}\label{sec:nnlo_comb} 
%%%%%%%%%%%%%%%%%%%%%%%%%%%%%%%%%%%%%%%%%%%%%%%%%%%%%%%%

In the high-energy tails, both QCD and EW corrections are large, and the way
they are combined has a sizeable impact on the
predictions~\cite{Grazzini:2019jkl}. Without an explicit calculation of the
mixed corrections, the difference between an additive and a multiplicative
combination is commonly used as an estimate of the missing mixed terms.
For observables where the EW Sudakov logarithms are associated with a hard
scale \mbox{$Q\gg m_W$} and the QCD corrections are dominated by radiation at
scales well below $Q$, QCD and EW corrections factorise, and the multiplicative
combination is justified and preferable. This is not the case for observables
subject to giant $K$-factors. For these, Ref.~\cite{Grazzini:2019jkl} proposed
taking the average of the additive and multiplicative combinations of NNLO QCD
and NLO EW corrections as the central prediction, and assigning half their difference as an
uncertainty. This uncertainty can still be of $\ord(100\%)$ in the tails. 
In this paper, the $\ord(\as\alpha)$ corrections are computed
explicitly, which removes this uncertainty at NNLO, and we compare the resulting
predictions with the additive and multiplicative combinations of
Ref.~\cite{Grazzini:2019jkl}.

All predictions defined in the following are expressed in terms of the
correction factors of Eq.~\eqref{eq:pt:delta}, applied to $d\sigma_{\prLO}$.
The NNLO QCD cross section reads
\begin{align}
d\sigma_{\prNNLOQCD}=d\sigma_{\prLO}\,\left(1+\delta^{(1,0)}+\delta^{(2,0)}\right)+d\sigma_{\prLO}^{gg}\,,
\label{eq:comb:qcd}
\end{align}
where both $\delta^{(1,0)}$ and $\delta^{(2,0)}$ receive contributions from the
$q\bar q$ and $\qbarq g$ channels, and $\delta^{(2,0)}$ additionally from the $gg$ and $q\bar{q}'/qq'/\bar{q}\bar{q}'$ channels.
The loop-induced part of the $gg$ channel is split off since we exclude it
from any factorised approximation of mixed QCD--EW corrections in the following.

The NLO~EW and NNLO~EW cross sections are written as
\begin{align}
\label{eq:comb:nloew}
d\sigma_{\prNLOEW}&=d\sigma_{\prLO}\,\left(1+\delta^{(0,1)}_{q\bar q} + \delta^{(0,1)}_{\gamma q}\right),\\
d\sigma_{\prnNLOEW}&=d\sigma_{\prLO}\,\left(1+\delta^{(0,1)}_{q\bar q} + \delta^{(0,1)}_{\gamma q}+\delta^{(0,2)}\right)\,,
\label{eq:comb:nnloew}
\end{align}
where at NLO EW we separate the corrections to the $q\bar q$ channel from the $\qbarq\gamma$ channel,
while $\delta^{(0,2)}$ is obtained in the virtual Sudakov approximation described in
Sec.~\ref{sec:nnlo_ew} and thus by construction restricted to the $q\bar{q}$ channel.
As in Ref.~\cite{Grazzini:2019jkl}, factorised terms are built only from the
EW corrections to the $q\bar q$ channel, while photon-induced contributions are
always included additively.%
\footnote{For $ZZ$ production, this distinction is not strictly necessary since the
impact of the $\qbarq\gamma$ channels is negligible, so whether they are included to
construct factorised approximations does not play any role numerically. However,
as discussed in Ref.~\cite{Grazzini:2019jkl}, for other diboson processes involving $W$ bosons,
they are enhanced by triple-gauge couplings, leading to large
$K$-factors of QED origin for hard-$Zj$ topologies --- analogously to the giant QCD
$K$-factors discussed above. Including them in a factorised approach would also multiply
these large $K$-factors of QCD and QED origin, which is, however, not justified at all
as they both result from the opening of hard-$Vj$ topologies, which does not happen twice.
To keep the discussion in this section general, we exclude the $q\gamma$ channels also when
considering factorised approaches in $ZZ$ production.}
In general, they comprise the $\qbarq\gamma$
channels of the NLO~EW corrections and, for other processes such as $W^+W^-$
production or off-shell $ZZ$ production, also a photon-induced LO channel.
The treatment of such a LO $\gamma\gamma$ channel is not detailed here;
it could be restored along the lines of Ref.~\cite{Grazzini:2019jkl}.

The additive combination of NNLO QCD and NLO EW corrections as used in Ref.~\cite{Grazzini:2019jkl} reads
\begin{align}
d\sigma_{\prNNLOQCDpNLOEW}=d\sigma_{\prLO}\,\left(1+\delta^{(1,0)}+\delta^{(2,0)}+\delta^{(0,1)}_{q\bar q} + \delta^{(0,1)}_{\gamma q}\right)+d\sigma_{\prLO}^{gg}\,,
\label{eq:comb:add}
\end{align}
and contains no mixed terms, while the multiplicative combination of Ref.~\cite{Grazzini:2019jkl} reads
\begin{align}
d\sigma_{\prNNLOQCDtNLOEWqq}&=d\sigma_{\prLO}\,\left(1+\delta^{(1,0)}+\delta^{(2,0)}\right)\left(1+\delta^{(0,1)}_{q\bar q}\right)+d\sigma_{\prLO}^{gg} + d\sigma_{\prLO} \, \delta^{(0,1)}_{\gamma q}
\nonumber\\
&=d\sigma_{\prNNLOQCDpNLOEW}+d\sigma_{\prLO}\,\left(\delta^{(1,0)}+\delta^{(2,0)}\right)\delta^{(0,1)}_{q\bar q}\,.
\label{eq:comb:mult}
\end{align}
This multiplicative combination approximates the mixed corrections $\delta^{(1,1)}$ via the
factorised term $\delta^{(1,0)}\delta_{q\bar q}^{(0,1)}$,
and includes also an $\ord(\as^2\alpha)$ term $\delta^{(2,0)}\delta^{(0,1)}_{q\bar q}$. 
In the following, we add to Eq.~\eqref{eq:comb:add} the explicit
mixed corrections $d\sigma^{(1,1)}$ as described in Sec.~\ref{sec:nnlo_mix},
\begin{align}
d\sigma_{\prNNLOQCDpNLOEWpMIX}&=d\sigma_{\prNNLOQCDpNLOEW}+d\sigma^{(1,1)}\,.\label{eq:comb:addmix}
\end{align}
We also define the factorised construction of the mixed corrections,
truncated at the very same perturbative order,
\begin{align}
d\sigma_{\prNNLOQCDpNLOEWpMIXfac}&=d\sigma_{\prNNLOQCDpNLOEW}+d\sigma_{\prLO}\,\delta^{(1,0)}\delta^{(0,1)}_{q\bar q}\,.\label{eq:comb:addfac}
\end{align}
Comparisons with the explicit calculation of Eq.~\eqref{eq:comb:addmix} provide a direct test of
the factorisation of QCD and EW effects at $\ord(\as\alpha)$
and will be presented in Sec.~\ref{sec:nnlo_mixed}.
The factorised $\delta^{(2,0)}\delta^{(0,1)}$ term, which Eq.~\eqref{eq:comb:mult}
contains beyond Eq.~\eqref{eq:comb:addfac}, can analogously be added
on top of Eq.~\eqref{eq:comb:addmix}. Accordingly, we define
\begin{align}
d\sigma_{\prNNLOQCDpNLOEWpMIXpMIXfac}&=d\sigma_{\prNNLOQCDpNLOEWpMIX}+d\sigma_{\prLO}\,\delta^{(2,0)}\delta^{(0,1)}_{q\bar q}\,,
\label{eq:comb:multmix}
\end{align}
which can directly be compared with $d\sigma_{\prNNLOQCDtNLOEWqq}$\,, defined in Eq.~\eqref{eq:comb:mult},
and differs from that prediction only in the treatment of the $\ord(\as\alpha)$ mixed term.

We combine the prediction $d\sigma_{\prNNLOQCDpNLOEWpMIX}$ of Eq.~\eqref{eq:comb:addmix},
which includes the explicit mixed QCD--EW corrections and does not rely on any factorisation assumption,
with the NNLO EW corrections whose construction and approximation are discussed in Sec.~\ref{sec:nnlo_ew},
to obtain full NNLO predictions,
\begin{align}
d\sigma_{\prNNLOQCDpnNLOEWpMIX}&=d\sigma_{\prNNLOQCDpNLOEWpMIX}+d\sigma^{(0,2)}\,.
\label{eq:comb:addmixnnlo}
\end{align}
Moreover, we consider the inclusion of all higher-order terms that are accessible in a factorised approach, namely
\begin{align}
d\sigma_{\prNNLOQCDpnNLOEWpMIXpMIXfac}&=d\sigma_{\prNNLOQCDpnNLOEWpMIX}
+d\sigma_{\prLO}\,\delta^{(2,0)}\delta^{(0,1)}_{q\bar q}\,,\label{eq:comb:multmixnnlo}\\
d\sigma_{\prNNLOQCDonNLOEW}&=d\sigma_{\prNNLOQCDpnNLOEWpMIXpMIXfac} 
+d\sigma_{\prLO}\,\delta^{(1,0)}\delta^{(0,2)}\,,\label{eq:comb:best}
\\
d\sigma_{\prNNLOQCDonNLOEWpMIXfac}&=d\sigma_{\prNNLOQCDonNLOEW}
+d\sigma_{\prLO}\,\delta^{(2,0)}\delta^{(0,2)}\,.\label{eq:comb:highest}
\end{align}
The combination in Eq.~\eqref{eq:comb:best} contains $\ord(\as^2\alpha)$ as well as $\ord(\as\alpha^2)$ factorised terms. 
 An explicit construction of such terms would require a complete next-to-NNLO mixed QCD--EW computation. 
In the combination in Eq.~\eqref{eq:comb:highest}, also the factorised $\delta^{(2,0)}\delta^{(0,2)}$ term is added.
Corresponding predictions are presented in Sec.~\ref{sec:nnlo_all}, and allow us 
to estimate the size of corrections beyond NNLO. For observables dominated by hard-$VV$ 
configurations, where QCD and EW corrections factorise, the inclusion of such 
factorised contributions should be seen as an improved prediction, as long as 
the fixed-order expansion of the EW corrections remains reliable, while for 
other observables their size should rather be seen as an uncertainty estimate.

%%%%%%%%%%%%%%%%%%%%%%%%%%%%%%%%%%%%%%%%%%%%%%%%%%%%%%%%
\section{Double-virtual mixed QCD--EW amplitudes in Sudakov approximation}\label{sec:mixed}
%%%%%%%%%%%%%%%%%%%%%%%%%%%%%%%%%%%%%%%%%%%%%%%%%%%%%%%%

The two-loop mixed QCD--EW  corrections are approximated by their high-energy (Sudakov) limit.
In the high-energy regime of \eqref{la}, where this approximation is justified,
the anomalous dimension of SCET
for the full SM gauge group is the sum of the one-loop QCD and EW contributions,
and mixed terms arise only from two loops~\cite{Chiu:2007dg,Chiu:2009mg},
so that QCD and EW corrections factorise up to NNLL accuracy,
apart from the QCD running of the top-Yukawa coupling.
At $\ord(\as\alpha)$ there is no mixed cusp and no mixed soft anomalous dimension:
by non-abelian exponentiation, the webs (i.e.~the irreducible soft-exchange diagrams
that build the exponent of the soft function) with one gluon and one EW gauge boson are abelian-like,
since the \mbox{SU(3)} and \mbox{SU(2)$\times$U(1)} generators commute.
The mixed anomalous dimension thus contains only the mixed collinear anomalous dimensions of
the legs and the mixed running of the couplings. For \mbox{$q\bar q\to ZZ$}
they give rise to three non-factorisable contributions: the collinear anomalous dimension
of the quark legs (item~1), the collinear anomalous dimension of the external $Z$ bosons
together with the running of the Born couplings (item~2),
and the top-Yukawa contribution to the collinear anomalous dimension of left-handed $b$ quarks (item~3).

\paragraph{Structure of the double-virtual mixed corrections.}
We denote the IR-subtracted amplitudes in the CP scheme of Sec.~\ref{sec:pt_exp}
by \mbox{$\mathcal M^{(m,n)}_{\rm fin}=\mathcal M^{(m,n)}+\mathbf J^{(m,n)}\mathcal M_0$}
for \mbox{$(m,n)=(1,0),(0,1)$}, and
\begin{align}
\mathcal M^{(1,1)}_{\rm fin}=\mathcal M^{(1,1)}+\mathbf J^{(0,1)}\mathcal M^{(1,0)}+\mathbf J^{(1,0)}\mathcal M^{(0,1)}+\mathbf J^{(0,1)}\mathbf J^{(1,0)}\mathcal M_0+\mathbf J^{(1,1)}\mathcal M_0\,,
\label{eq:mixed:mfin}
\end{align}
so that \mbox{$H^{(1,1)}=\twore\langle\mathcal M_0|\mathcal M^{(1,1)}_{\rm fin}\rangle|_{\varepsilon^0}/|\mathcal M_0|^2$},
see Eq.~\eqref{eq:pt:h11}.
As a consequence of the above, for each helicity configuration and set of external particles $i$,
\begin{align}
\mathcal M^{(1,1)}_{{\rm fin},\,i}=\sum_{i'}F^{(0,1)}_{ii'}\,\mathcal M^{(1,0)}_{{\rm fin},\,i'}+F^{(1,1)}_{{\rm mix},\,i}\,\mathcal M_{0,\,i}+\ord(\varepsilon)\,,
\label{eq:mixed:fact}
\end{align}
where
\begin{itemize}
\item $F^{(0,1)}_{ii'}$ is the one-loop EW Sudakov correction at NLL accuracy~\cite{Denner:2000jv,Denner:2001gw},
including the imaginary part of the angular-dependent single logarithms.
It is a matrix in the space of external particles and helicities:
besides diagonal terms, it relates the amplitude of \mbox{$q(p_1)\bar q(p_2)\to Z(p_3)Z(p_4)$}
to those of SU(2)-transformed processes, in which external particles are replaced by their SU(2) partners
with the same momenta and helicities; final-state particles are always listed in the order $p_3$, $p_4$.
Through the off-diagonal EW Casimir operator $C^{\rm ew}_{AZ}$, the leading soft--collinear logarithms
involve \mbox{$q\bar q\to\gamma Z$} and \mbox{$q\bar q\to Z\gamma$}.
Through soft $W$-boson exchange, the angular-dependent subleading soft--collinear logarithms involve
\mbox{$q'\bar q\to W^\pm Z,\,ZW^\pm$} and \mbox{$q\bar q'\to W^\pm Z,\,ZW^\pm$}
(exchange between the quark or antiquark and either $Z$ boson),
\mbox{$q'\bar q'\to ZZ$} (between the quark and the antiquark),
and \mbox{$q\bar q\to W^+W^-,\,W^-W^+$} (between the two $Z$ bosons).
In this construction, effects due to mass differences \mbox{$m_Z\neq m_W$} between the Born amplitude of
\mbox{$q\bar q \to ZZ$} and its SU(2)-transformed QCD processes are mass-suppressed.
Unlike in Refs.~\cite{Denner:2000jv,Denner:2001gw}, where a photon mass is used,
$F^{(0,1)}_{ii'}$ is evaluated in DR in the CP scheme, with the photon poles subtracted by $\mathbf J^{(0,1)}$
at \mbox{$\mu_{\rm IR}^2=Q^2$}, so that photon exchange yields no logarithms of \mbox{$Q^2/m_W^2$}.
It is provided by \OpenLoops, based on the implementation of Ref.~\cite{Lindert:2023fcu}.

\item \mbox{$\mathcal M^{(1,0)}_{{\rm fin},\,i}$} is the exact finite one-loop QCD amplitude.
For massless quarks it contains no mass-singular logarithm of $Q^2/m_Z^2$ at leading power,
and no logarithm of \mbox{$\mu_{\rm IR}^2/Q^2$} since \mbox{$\mu_{\rm IR}^2=Q^2$},
so that the $L^4$ and $L^3$ terms of $H^{(1,1)}$ vanish in the CP scheme,
and the first non-vanishing term is of NNLL order.
It does contain logarithms of $-t/Q^2$ and $-u/Q^2$, which enter $H^{(1,1)}$ at NNLL accuracy
through the product with the $L^2$ terms of $F^{(0,1)}_{ii'}$, and imaginary parts,
which enter at N3LL order through the product with the imaginary parts of $F^{(0,1)}_{ii'}$.

\item $F^{(1,1)}_{{\rm mix},\,i}$ contains the non-factorisable terms, of N3LL accuracy,
with the only exception of the QCD running of the top-Yukawa coupling,
which also contributes at NNLL (see below).
\end{itemize}

Eq.~\eqref{eq:mixed:fact} is based on the factorisation of QCD and EW corrections.
If the amplitude factorised exactly, \mbox{$\mathcal M=(1+\mathbf B)(1+\mathbf A)\mathcal M_0$},
with $\mathbf A$ ($\mathbf B$) containing the QCD (EW) corrections,
the IR-subtracted mixed amplitude of Eq.~\eqref{eq:mixed:mfin} would be the product
\mbox{$\mathcal M^{(1,1)}_{\rm fin}=(\mathbf B+\mathbf J^{(0,1)})(\mathbf A+\mathbf J^{(1,0)})\mathcal M_0$}
of the finite one-loop EW correction and the finite one-loop QCD amplitude,
i.e.\ the first term of Eq.~\eqref{eq:mixed:fact}. 
The IR subtraction does not spoil this structure.
First, since $\mathbf J^{(1,0)}$ acts on the complete $d$-dimensional amplitude $\mathcal M^{(0,1)}$,
the products of the QCD poles with its $\ord(\varepsilon)$ and $\ord(\varepsilon^2)$ terms,
which carry up to four powers of $L$, cancel against the corresponding terms of $\mathcal M^{(1,1)}$.
Second, the genuinely mixed pole discussed in item~1 below, which is not of factorised form,
is a pure pole and is removed by $\mathbf J^{(1,1)}$ without leaving finite terms.
The remaining, finite deviations from factorisation are contained in $F^{(1,1)}_{{\rm mix},\,i}$.
By the argument at the beginning of this section, they arise only from the three sources listed below,
which has been verified against exact two-loop amplitudes for the quark legs
and for the bosonic contributions of the $Z$ legs.
Eq.~\eqref{eq:mixed:fact} is thus N3LL accurate for such contributions:
it yields all coefficients $c^{(1,1)}_k$ with \mbox{$k=1,\dots,4$} in Eq.~\eqref{eq:logs},
of which $c^{(1,1)}_4$ and $c^{(1,1)}_3$ vanish in the CP scheme,
and misses only the constant $c^{(1,1)}_0$. Potential remaining N3LL terms are captured by the uncertainty estimate discussed below.
The hard function $H^{(1,1)}$ then follows from the interference of Eq.~\eqref{eq:mixed:fact}
with the Born amplitude, see Eq.~\eqref{eq:pt:h11}.

\paragraph{Non-factorisable mixed corrections.}
In \mbox{$q\bar q \to ZZ$}, the non-factorisable terms included in $F^{(1,1)}_{\rm mix,\,i}$ arise from three sources: 

\begin{enumerate}
\item The genuine $\ord(\as\alpha)$ correction to the quark form factor, computed 
in Ref.~\cite{Kotikov:2007vr} and thus labelled ``KKV'',
\begin{align}
F_{{\rm KKV},\,i}=\frac{\alpha}{4\pi}\frac{\as }{4\pi}\sum_{k\in\{q,\bar q\}}\frac12\,C_F\, c_{\rm KKV}\sum_{V=Z,W^{\pm}}I^V_{k,i}I^{\bar V}_{k,i}\,L\,,
  \qquad c_{\rm KKV}=3-24\zeta_2+48\zeta_3\,,
  \label{eq:mixed:kkv}
\end{align}
where the sum runs over the external quark and antiquark legs~$k$,$I^V_{k,i}$ are their EW couplings
for the chiralities fixed by $i$, $\bar V$ is the charge conjugate of $V$,
and \mbox{$\sum_{V=Z,W^\pm}I^V_{k,i}I^{\bar V}_{k,i}=C^{\rm ew}_{k}-Q_{k}^2$}, with $C^{\rm ew}$ the EW Casimir operator. 
Since quark and antiquark legs yield the same factor, the KKV term enters $F^{(1,1)}_{{\rm mix},\,i}$ diagonally, i.e.\ it multiplies $\mathcal M_{0,\,i}$ in Eq.~\eqref{eq:mixed:fact}.
At \mbox{$Q=1$\,TeV} the contribution of $F_{{\rm KKV},\,i}$ to the mixed corrections amounts to
about $0.5\%$ of the squared Born amplitude for \mbox{$q\bar q\to ZZ$}.
This is comparable to the factorised N3LL terms of the complete $\ord(\as\alpha)$ correction,
which range from $0.2\%$ to $0.6\%$ in the central region.

The $c_{\rm KKV}$ coefficient follows from the abelianisation of the two-loop
collinear anomalous dimension of a quark $\gamma^q_1$~\cite{Becher:2009qa},
of which only the $C_F^2$ term has a mixed QCD--EW counterpart,
\begin{align}
c_{\rm KKV}=-2\left.\gamma^q_1\right|_{C_F^2}\,,\qquad \left.\gamma^q_1\right|_{C_F^2}=-\frac32+12\zeta_2-24\zeta_3\,.
\label{eq:mixed:kkvgamma}
\end{align}
Indeed, abelianising yields \mbox{$(\as C_F+\alpha\,I^VI^{\bar V})^2\to2\as\alpha\,C_FI^VI^{\bar V}$}\,,
and the mixed collinear anomalous dimension of a quark leg is
\mbox{$\gamma^{q}_{\rm mix}=\frac{\as}{4\pi}\frac{\alpha}{4\pi}\,2C_F\sum_VI^VI^{\bar V}\,\gamma^q_1|_{C_F^2}$}\,.
In the conventions of Ref.~\cite{Becher:2009qa}, where \mbox{$\gamma^q_0=-3C_F$}
reproduces the one-loop collinear logarithm $\frac32C^{\rm ew}L$ of Ref.~\cite{Denner:2000jv},
its evolution between \mbox{$\mu=m_V$} and \mbox{$\mu=Q$} yields
\mbox{$-\frac12\gamma^q_{\rm mix}\log(Q^2/m_V^2)$} per leg, i.e.\ Eq.~\eqref{eq:mixed:kkv}.
This requires that the $\ord(\as\alpha)$ low-scale matching at \mbox{$\mu\sim m_V$} contains
no logarithm of $Q$, as is the case for abelian-like mixed soft exchange.
For the photon, the corresponding contribution is a pure pole,
given by the abelianisation of the $C_F^2$ term of the two-loop coefficient $H^{(2)}_q$ of the
Catani operator, which is removed by $\mathbf J^{(1,1)}$.

\item The QCD corrections to the quark loops in the wave function renormalisation (WFR) of the
external $Z$ bosons and in the renormalisation of the EW Born couplings,
i.e.\ the mixed collinear anomalous dimension of the $Z$ legs and the mixed running of the couplings.
Since there is no internal gauge-boson propagator at LO, their logarithms cancel,
as the EW couplings of the external $Z$ bosons are renormalised in the on-shell scheme~\cite{Denner:2000jv}.
The remaining $Q$-independent $\ord(\as\alpha)$ constants,
such as the QCD corrections to the top-quark contributions to $\Delta r$ in the $G_\mu$-scheme
that we apply (see Sec.~\ref{sec:setup}), are beyond the LA,
so  this term does not contribute to $H^{(1,1)}$.

\item The QCD corrections to the top-Yukawa contributions of the EW WFR.
Longitudinally polarised $Z$ bosons, whose Goldstone-boson WFR contains top-Yukawa terms,
do not contribute at leading power, since the Born amplitudes of
\mbox{$q\bar q\to\chi Z,\,Z\chi,\,\chi\chi$} vanish for massless quarks.%
\footnote{We recall that the Sudakov approximation relies on the Goldstone-boson equivalence theorem (GBET)
when dealing with longitudinally polarised gauge bosons.
This corresponds to considering the same process where the gauge boson is replaced by its
Goldstone partner (\mbox{$Z\to\chi$}, \mbox{$W^\pm\to\phi^\pm$}).
See Refs.~\cite{Denner:2000jv,Lindert:2023fcu} for further details.}
However, the one-loop EW WFR of left-handed $b$-quarks contains a top-Yukawa term.
Its QCD corrections, from the QCD running of $y_t$ in the one-loop Yukawa collinear
anomalous dimension~\cite{Chiu:2009ft} and from the two-loop collinear
anomalous dimension~\cite{Stadlbauer:2024jij}, contribute at NNLL and N3LL.
They are included in our calculation, but are numerically irrelevant for \mbox{$pp\to ZZ$},
owing to the small $b\bar b$ luminosity, and will be discussed in detail in Ref.~\cite{OLmixednnlo}.

\end{enumerate}

\paragraph{One-loop$\times$one-loop corrections.}
The $\ord(\as\alpha)$ virtual correction, which enters the hard-collinear coefficient
$\mathcal H^{(1,1)}$ of Eq.~\eqref{eq:pt:qt}, includes, in addition, the product of the one-loop amplitudes,
\mbox{$2\,{\rm Re}\langle\mathcal M^{(1,0)}_{\rm fin}|\mathcal M^{(0,1)}_{\rm fin}\rangle/|\mathcal M_0|^2$}. 
If the one-loop amplitudes were proportional to the Born amplitude,
\mbox{$\mathcal M^{(1,0)}_{\rm fin}=f_{\rm QCD}\,\mathcal M_0$} and
\mbox{$\mathcal M^{(0,1)}_{\rm fin}=f_{\rm EW}\,\mathcal M_0$},
the terms \mbox{${\rm Im}f_{\rm QCD}\,{\rm Im}f_{\rm EW}\sim\pi^2L$}
would cancel between the two contributions, since
$2\,{\rm Re}(f_{\rm QCD}f_{\rm EW})+2\,{\rm Re}(f^*_{\rm QCD}f_{\rm EW})=4\,{\rm Re}f_{\rm QCD}\,{\rm Re}f_{\rm EW}$.
Therefore, imaginary parts of the one-loop amplitudes must be treated consistently in both contributions 
to avoid spurious N3LL terms.
Consequently, $\mathcal M^{(0,1)}_{\rm fin}$ in the one-loop$\times$one-loop 
contribution is constructed in the Sudakov approximation as well. In fact, the factorised N3LL term is 
dominated by the product of the imaginary parts of the one-loop amplitudes and reaches $10$--$15\%$ of 
the squared Born amplitude
at \mbox{$Q=1$\,TeV}, which cancels upon 
combination with the one-loop$\times$one-loop contribution.

\paragraph{IR structure.}
The IR poles are subtracted in the CP scheme of Eqs.~\eqref{eq:pt:h1} and~\eqref{eq:pt:h11}.
Since the CP operators contain only poles, the finite part of Eq.~\eqref{eq:mixed:fact} is
obtained by combining the finite parts of the one-loop QCD and EW amplitudes
evaluated by \OpenLoops at \mbox{$\mu_{\rm IR}^2=Q^2$}, and $H^{(1,1)}$ is independent of $\mu_{\rm IR}$ by construction.
As the constants of $\mathcal M^{(1,0)}_{\rm fin}$ multiply the $L^2$ terms of $F^{(0,1)}_{ii'}$, $H^{(1,1)}$
depends at NNLL on the IR-subtraction scheme, including the normalisation of the poles.
The $q_T$ scheme used in \Matrix, and in the computation at hand,
differs from the CP scheme by finite terms, and \OpenLoops provides the required scheme transformation. 

\paragraph{Validation.}
A detailed derivation of the two-loop mixed corrections in logarithmic approximation,
and of the factorisation of Eq.~\eqref{eq:mixed:fact} will be presented elsewhere~\cite{OLmixednnlo}.
This includes a validation of the approach including a detailed comparison against the exact
two-loop mixed QCD--EW amplitudes for neutral-current Drell-Yan
production~\cite{Armadillo:2022bgm,Buccioni:2022kgy} and for $Z+$jet production~\cite{Bargiela:2023npj}
(only bosonic corrections).
The former explicitly tests the factorisation of Eq.~\eqref{eq:mixed:fact} and the quark-leg
contribution of item~1, the latter the factorisation in the presence of an external $Z$ boson,
so that together they cover almost all the ingredients required for the two-loop
NNLO mixed QCD--EW corrections to \mbox{$q\bar q\to ZZ$}. For Drell-Yan production,
at the scattering angles allowed by \mbox{$|\eta_Z|<3$}, the coefficients of $L^2$ agree
with the exact result within $1\%$ ($4\%$ only in the most forward and backward configurations),
and those of $L$ differ by about $0.01\%$ of the squared Born amplitude. For $Z+$jet production,
the derivatives of the mixed corrections with respect to $L$ agree with the exact squared amplitude
within $0.2\%$ at high energies, and the non-factorisable part reproduces the KKV term within $0.1\%$ at central rapidity.
In both cases, the remaining difference is a constant $\ord(\as\alpha)$ offset, which is not controlled in the LA.

\paragraph{Uncertainty of the Sudakov approximation.}
In the following, we list the terms neglected in the Sudakov approximation of the double-virtual mixed contribution,
and then construct an estimate of their size, which we propagate to the cross section as an additional uncertainty band.
The approximation of Eq.~\eqref{eq:mixed:fact} neglects:
\begin{enumerate}
\item N3LL terms that are not captured by the non-factorisable contributions listed above. The completeness of the non-factorisable N3LL terms has been tested~\cite{OLmixednnlo} for the quark legs against the exact Drell-Yan and bosonic
$Z+$jet amplitudes, while for the fermionic $Z$-leg corrections it relies on the arguments above;
\item  constants of $\ord(\as\alpha)$, both non-factorisable or factorisable (i.e.\ the products of \mbox{$\mathcal M^{(1,0)}_{\rm fin}$} with the non-logarithmic part of the one-loop EW amplitude); 
\item  angular-dependent terms \mbox{$l_{jk}^2=\log^2(|r_{jk}|/Q^2)$}, which are neglected in $F^{(0,1)}$ in the
LA and enter the mixed corrections multiplied by QCD constants.
Such $l_{jk}^2$ terms can be numerically relevant in the forward region:
with \mbox{$|\eta_Z|<3$} (as required in our numerical analysis),
\mbox{$|t|/\hat s$} can still be as small as a few $10^{-3}$,
i.e.\ $|l_{jk}|$ can reach up to about 6, comparable to $L$ at \mbox{$Q=1$\,TeV}.%
\footnote{A detailed comparison of the logarithmic approximation with the exact one-loop EW corrections 
including \mbox{$pp\to ZZ$} is presented in Ref.~\cite{Lindert:2023fcu}.
There, the LA including the $l_{jk}^2$ terms, denoted NLL',
agrees with the exact one-loop EW corrections at the sub-percent level over the entire $m_{ZZ}$ range
once \mbox{$|\eta_Z|<3$} is required, with $l_{jk}^2$ contributing by about $-7\%$, $-10\%$ and $-13\%$
of the LO at \mbox{$m_{ZZ}=0.5$\,TeV}, $1$\,TeV and $3$\,TeV, respectively.}
Indeed, without the pseudorapidity requirement the logarithmic approximation is not reliable in the tail
of the $m_{ZZ}$ distribution, owing to very forward configurations in which the condition of Eq.~\eqref{la} is violated;
\item  power corrections of \mbox{$\ord(m_V^2/Q^2)$}\,.
\end{enumerate}

To estimate the size of the missing terms and thus the uncertainty of the Sudakov approximation for the
two-loop mixed QCD--EW amplitude at cross section level,
we add to the hard-collinear coefficient $\mathcal H^{(1,1)}$ of Eq.~\eqref{eq:pt:qt}
\begin{align}
 \delta_{\rm unc}^{(1,1)}=2\,\frac{\alpha}{4\pi}\frac{\as}{4\pi}\left[N\,(a\,L+b)+2\,c\,C_Q\,S\right],
\label{eq:mixed:unc}
\end{align}
with
\begin{align}
N=C_F\sum_{k\in\{q,\bar q\}}\sum_{V=Z,W^\pm}I^V_{k,i}I^{\bar V}_{k,i}\,,\qquad
S=\sum_{j<k}\sum_{V}I^V_jI^{\bar V}_k\,l_{jk}^2\,,\qquad
C_Q=\sum_{\text{coloured legs }k}C_k \,,
\end{align}
where the central prediction corresponds to \mbox{$a=b=c=0$}. Here, $N$ has the colour and EW structure
of the KKV term for the given configuration~$i$, Eq.~\eqref{eq:mixed:kkv}, without the logarithm, so that $a$ and $b$ parametrise
an additional single logarithm and a constant with the structure of the genuinely mixed form-factor
up to the argument of the logarithm: $N a L$ reproduces $2\,{\rm Re}\,F_{{\rm KKV},\,i}$ for \mbox{$a=c_{\rm KKV}/2\simeq 10$}.
$S$ is, up to its sign, the coefficient of the $l_{jk}^2$ terms of the one-loop EW correction,
which already contains the EW charges and is therefore multiplied only by the QCD Casimir operators
of the coloured legs (\mbox{$C_Q=2C_F$} for \mbox{$q\bar q\to ZZ$}).
The factor 2 accounts for the interference with the Born amplitude.
The additional factor 2 of the $c$ term accounts for the one-loop$\times$one-loop contribution of identical logarithmic structure.
The $b$ term also serves as a proxy for the missing factorisable constants,
i.e.\ the products of the constants of $\mathcal M^{(1,0)}_{\rm fin}$ with the non-logarithmic part
of the one-loop EW amplitude, which do not share the structure of $N$.
For neutral-current Drell--Yan production, the constant offset with respect to the exact result
amounts to about $1.4\%$ of the squared Born amplitude. About $0.2\%$ originate from non-factorisable constants,
which corresponds to \mbox{$b\simeq 20$} for \mbox{$q\bar q\to ZZ$}, and about $1.2\%$ originate from factorisable ones. A conservative variation \mbox{$|b|\le 200$} covers a constant of about $1.5$--$2\%$ of the squared Born amplitude for \mbox{$q\bar q\to ZZ$}.
The uncertainty is estimated by varying \mbox{$|a|\le a_0$} and \mbox{$|b|\le b_0$}, with \mbox{$c=0$} or $\pm 1$, 
as discussed in Sec.~\ref{sec:setup}.

%%%%%%%%%%%%%%%%%%%%%%%%%%%%%%%%%%%%%%%%%%%%%%%%%%%%%%%%
\section{Phenomenological results}\label{sec:pheno}
%%%%%%%%%%%%%%%%%%%%%%%%%%%%%%%%%%%%%%%%%%%%%%%%%%%%%%%%

In this section, we present numerical results for on-shell $ZZ$ production at the LHC at a
centre-of-mass energy of $\sqrt s=13$\,TeV. After specifying the setup in Sec.~\ref{sec:setup},
we discuss the NNLO mixed QCD--EW corrections and compare them with their factorised approximation
in Sec.~\ref{sec:nnlo_mixed}, and we present our predictions including NNLO QCD, NNLO mixed QCD--EW, and
NNLO EW corrections in Sec.~\ref{sec:nnlo_all}.
We focus on the transverse momenta of the harder and softer $Z$ boson, $p_{\rT,Z_1}$ and $p_{\rT,Z_2}$,
and on the invariant mass of the $Z$-boson pair, $m_{ZZ}$, both without and with a veto against hard jets.

\subsection{Setup and tools}\label{sec:setup}
Here, we specify the complete setup for which we present numerical results in the following,
as well as the applied tools.

\paragraph{Input parameters and schemes.}
For particles that are not treated as massless we set the following numerical values,
\begin{align}
m_t = 173.2\,\text{GeV}\,, \quad
m_W = 80.385\,\text{GeV}\,,\quad
m_Z = 91.1876\,\text{GeV}\,,\quad
m_H = 125\,\text{GeV}\,,
\end{align}
and, correspondingly, apply the five-flavour-number scheme throughout.
The widths of all  particles are set to zero, with the exception of the $W$, $Z$ and $H$ propagators in the
amplitudes of the four-quark channels at $\ord(\as\alpha)$ (see Sec.~\ref{sec:nnlo_mix}),
where pseudo-resonances are regularised with $\Gamma_W=2.085$~GeV, $\Gamma_Z=2.4952$~GeV, and $\Gamma_H=4.07$~MeV.
The external $Z$ bosons are treated strictly on-shell and, correspondingly, all EW couplings are kept real.

The EW couplings are derived from the gauge-boson masses in the $G_\mu$-scheme,
\begin{align}
\alpha_{G_\mu} = \frac{\sqrt{2}}{\pi}\,G_\mu m_W^2\sin^2\theta_W\,,\qquad \sin^2\theta_W = 1 - \frac{m_W^2}{m_Z^2}\,,
\end{align}
with  the Fermi constant \mbox{$G_\mu = 1.16637870\times 10^{-5}\,\text{GeV}^{-2}$} and
the real-valued weak mixing angle $\theta_W$. The $G_\mu$-scheme guarantees an optimal description of
pure SU(2) interactions at the EW scale by resumming the large logarithms of the light-fermion masses
associated with $\Delta\alpha(m_Z^2)$ and the $m_t^2/m_W^2$-enhanced EW corrections related to $\Delta r$,
which summarises the weak radiative corrections to the muon decay~\cite{Sirlin:1980nh}.
This scheme is used for all partonic channels, including the photon-induced ones:
at variance with on-shell final-state photons, the appropriate coupling for initial-state photons
is not $\alpha(0)$, but $\alpha$ at a scale of the order of the factorisation scale,
as is the case in the $G_\mu$-scheme. The CKM matrix is assumed to be diagonal.

\paragraph{Scale uncertainties.} 
We use dynamic QCD scales, setting the renormalisation scale $\mur$ and the factorisation scale $\muf$  to
\begin{align}
\mu_{\rR,\rF}=\xi_{\rR,\rF}\; \mu_0\,,\quad \text{with}\quad\mu_0=\frac{1}{2}\left(E_{\rT,Z_1}+E_{\rT,Z_2}\right)\,.
\end{align}
Here, the transverse energies of the leading and sub-leading $Z$ bosons are defined as
\begin{align}
E_{\rT,Z_i}=\sqrt{p_{\rT,Z_i}^2+m_{Z_i}^2}\,.
\end{align}
Scale uncertainties are assessed through the usual seven-point variation,
\mbox{$\left(\xir, \xif \right) = (2,2),$} $(2,1), (1,2), (1,1), (1,1/2), (1/2,1), (1/2,1/2)$,
applied consistently at all perturbative orders. In the correction factors
$\delta^{(m,n)}$, the scales are correlated between numerator and denominator.
The EW correction factors $\delta^{(0,n)}$ do not depend on $\mur$, and their
$\muf$ dependence cancels almost completely in the ratio, so the scale
dependence of the factorised terms $\delta^{(m,0)}\delta^{(0,n)}$ is driven by
the QCD factors $\delta^{(m,0)}$. The mixed corrections $\delta^{(1,1)}$, by contrast,
depend on $\mur$ through $\as(\mur)$ and on $\muf$ through the PDFs, and thus
contribute genuinely to the scale uncertainty, typically reducing it.

\paragraph{Uncertainties of the Sudakov approximation.}
The uncertainty of the Sudakov approximation of the two-loop mixed virtual corrections
is estimated as described in Sec.~\ref{sec:mixed}, explicitly in Eq.~\eqref{eq:mixed:unc},
with \mbox{$a_0=10$}, \mbox{$b_0=200$} and \mbox{$c=1$}. At each phase-space point,
we determine the minimum and the maximum of the mixed corrections at the
corners \mbox{$(\pm a_0,\pm b_0,\pm c)$} of the parameter space. Since $\delta_{\rm unc}^{(1,1)}$
is linear in $a$, $b$, and $c$, these extrema correspond to the shifts
\begin{align} 
\delta_{\rm unc,max/min}^{(1,1)}=\pm\,2\,\frac{\alpha}{4\pi}\frac{\as}{4\pi}\left(a_0\left|N L\right|+b_0\left|N\right|+2\,c\left|C_Q\,S\right|\right),
\end{align}
which are provided directly by \OpenLoops. These upper and lower edges are integrated
over the phase space in the same way as the central two-loop virtual correction, resulting in a symmetric band.
This approximation uncertainty is independent of the QCD scale uncertainties and displayed as a separate band.

\paragraph{Selection cuts and jet veto.}
Both $Z$ bosons are required to satisfy \mbox{$|\eta_{Z}|<3$}. In addition to resembling experimental selection cuts,
this requirement removes forward configurations that would otherwise limit the validity of the
Sudakov logarithmic approximation employed here.
Moreover, we consider all distributions both with and without a dynamic veto against hard QCD radiation,
\begin{align}
H_{\rT}^{\rm jet}<0.2\,\max\left(p_{\rT,Z_1}+p_{\rT,Z_2},\,m_Z\right),
\label{eq:jetveto}
\end{align}
where $H_{\rT}^{\rm jet}$ is the scalar sum of the transverse momenta of all jets with $|y_j|< 4.5$ including photons,
reconstructed with the anti-$k_T$ algorithm \cite{Cacciari:2008gp}, with \mbox{$R=0.4$}. 
This veto suppresses the configurations in which one hard $Z$ boson recoils against a hard jet,
responsible for the giant QCD $K$-factors (see Sec.~\ref{sec:pt_exp}).

\paragraph{Parton densities.}
To calculate hadronic cross sections, we employ at all perturbative orders the
parton distribution functions (PDFs) of the NNPDF40\_nnlo\_as\_01180\_qed set~\cite{NNPDF:2024djq},
which is based on the LUXqed methodology~\cite{Manohar:2016nzj} for the determination of the photon flux,
through the LHAPDF6 interface~\cite{Buckley:2014ana}.
We use the strong coupling as provided by the PDF set, which corresponds to \mbox{$\as(m_Z)=0.118$}.

\paragraph{Tools.}
All tree-level and one-loop amplitudes are computed exactly with \OpenLoops~\cite{Buccioni:2019sur},
including the tree-level amplitudes of the double-real corrections and the one-loop amplitudes
with an additional photon or gluon that enter the real--virtual corrections,
with the exception of the one-loop EW amplitude entering the
one-loop$\times$one-loop mixed contribution (see Sec.~\ref{sec:mixed}).
The two-loop EW and mixed QCD--EW amplitudes in the Sudakov approximation are provided
by the extensions of \OpenLoops to NNLO EW~\cite{Lindert:2026ief} and NNLO QCD--EW~\cite{OLmixednnlo},
while the two-loop QCD amplitudes are obtained from \VVamp~\cite{Gehrmann:2015ora}.

To generate the numerical results presented in the following, we rely on the
\Matrix~\cite{Grazzini:2017mhc} framework and its general implementation of the
$q_T$-subtraction formalism~{\cite{Catani:2007vq}}, extended to mixed QCD--EW
corrections~{\cite{
deFlorian:2018wcj,Buonocore:2019puv,Cieri:2020ikq,Buonocore:2021rxx},
to control the IR singularities arising in the NNLO computations.
The $q_T$ subtraction method is implemented as a slicing approach in \Matrix,
so a technical cut-off $r_{\rm cut}$ on the dimensionless variable \mbox{$r=q_T/m_{ZZ}$} is imposed. 
The final fiducial and differential results are extracted by simultaneously computing
the cross sections at several fixed values of $r_{\rm cut}$, within the range
\mbox{$0.01\%\le r_{\rm cut}\le1\%$}, and numerically performing the extrapolation 
\mbox{$r_{\rm cut}\to 0$}~\cite{Grazzini:2017mhc}.
To cancel NLO-like singularities, particulary those arising in the real-emission contributions in Eq.\eqref{eq:pt:qt}, 
\Matrix applies the dipole subtraction formalism for QCD~{\cite{Catani:1996jh,Catani:1996vz,Catani:2002hc}} and
EW~{\cite{Kallweit:2017khh,Dittmaier:1999mb,Dittmaier:2008md,Gehrmann:2010ry,Schonherr:2017qcj}} corrections.

%%%%%%%%%%%%%%%%%%%%%%%%%%%%%%%%%%%%%%%%%%%%%%%%%%%%%%%%%%%%%%%%%%%%%%%
\subsection{NNLO QCD--EW mixed corrections}\label{sec:nnlo_mixed}
%%%%%%%%%%%%%%%%%%%%%%%%%%%%%%%%%%%%%%%%%%%%%%%%%%%%%%%%%%%%%%%%%%%%%%%

The explicit computation of the NNLO mixed QCD--EW corrections to $ZZ$ production
allows us to directly test the factorisation of QCD and EW effects at $\ord(\as\alpha)$.
We study this in Figs.~\ref{fig:mix_m_ZZ}--\ref{fig:mix_pTZ2} for the distributions in
the invariant mass of the $Z$-boson pair, the transverse momentum of the harder $Z$ boson,
$p_{\rT,Z_1}$, and of the softer $Z$ boson, $p_{\rT,Z_2}$. We consider the inclusive selection,
with only \mbox{$|\eta_{Z}|<3$} imposed on each of the $Z$ bosons in the (a) panels and with the jet
veto of Eq.~\eqref{eq:jetveto} applied on top in the (b) panels.

\begin{figure}[t]
\centering
\subfloat[]{\includegraphics[width=0.48\textwidth]{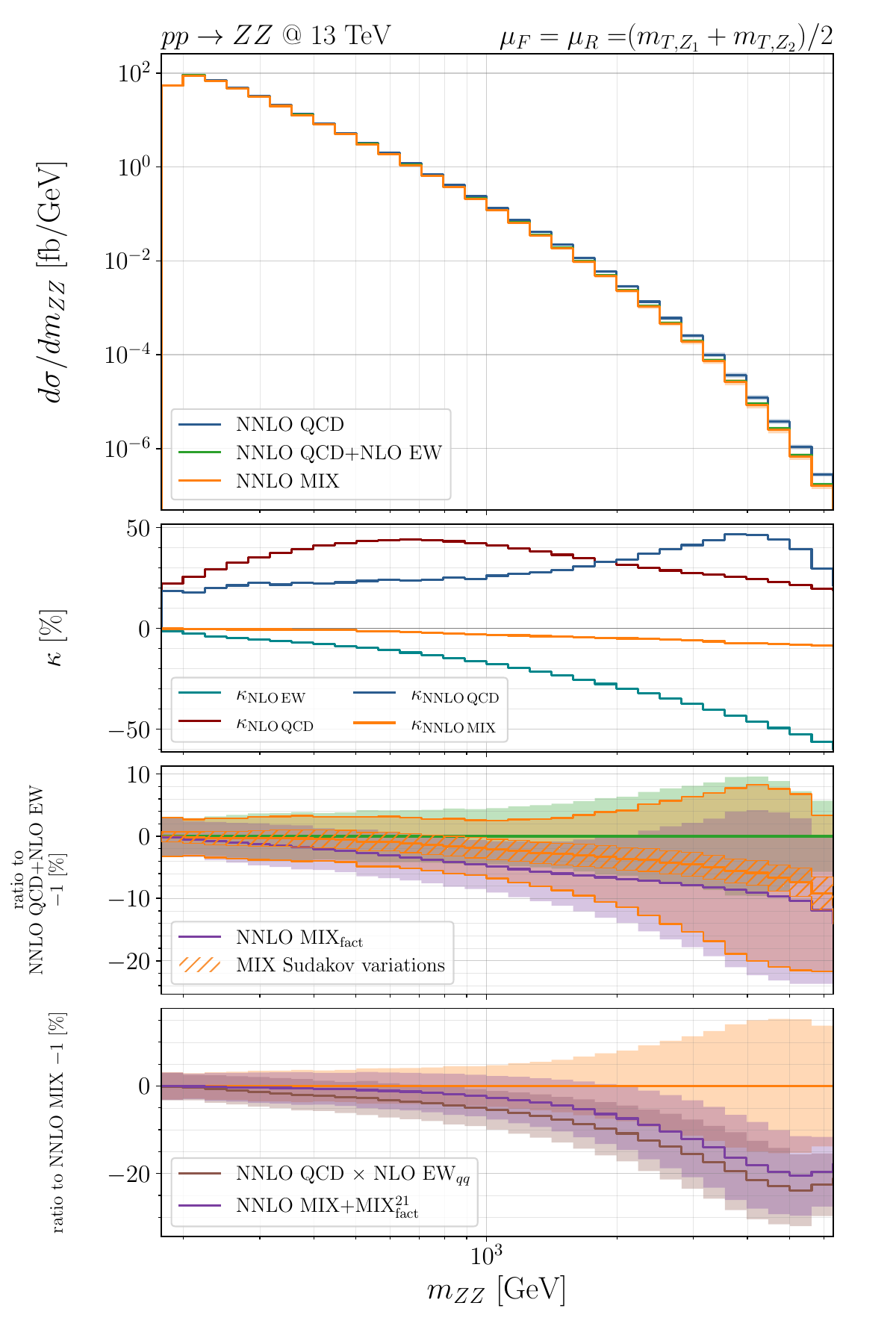}}
\hfill
\subfloat[]{\includegraphics[width=0.48\textwidth]{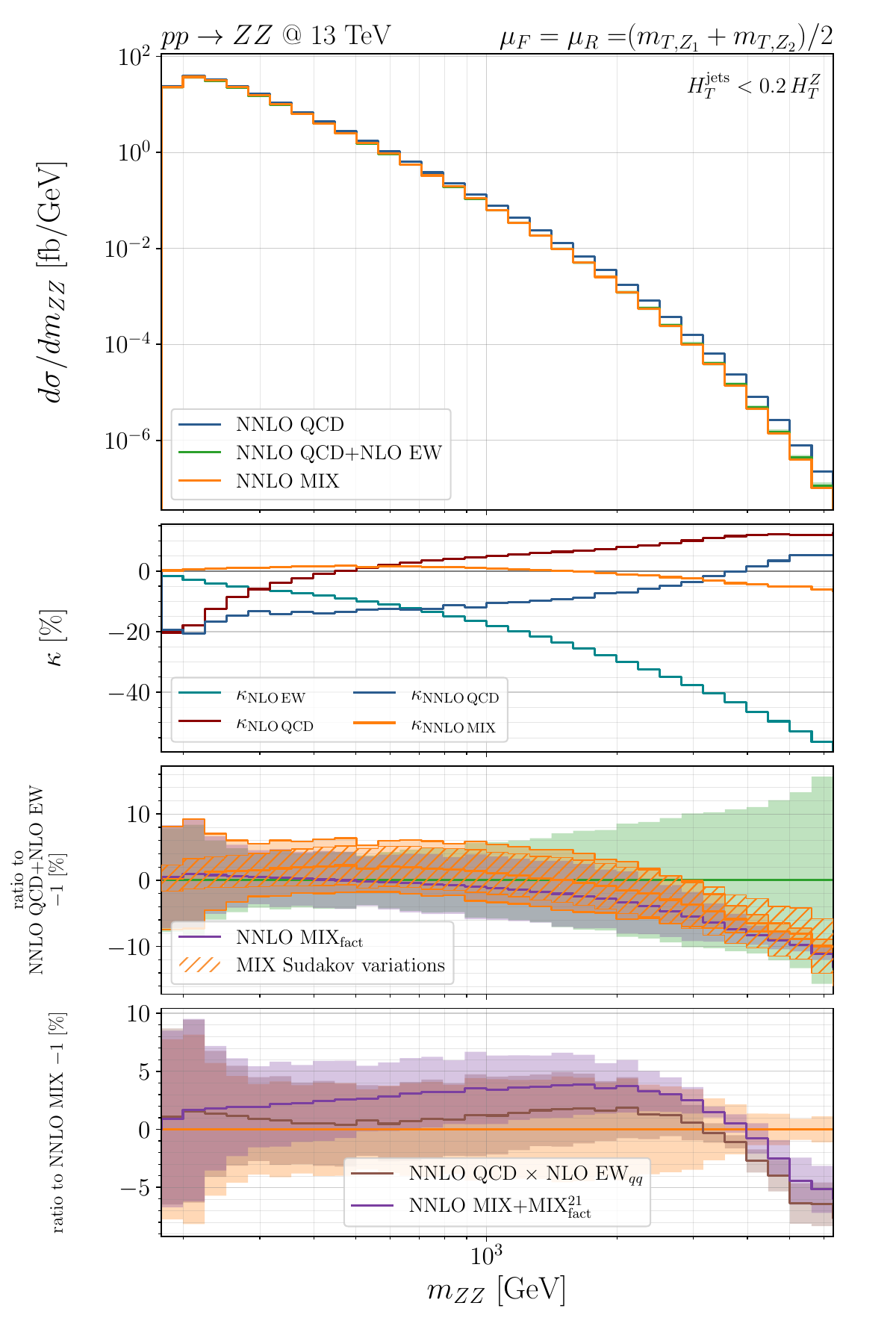}}
\caption{Invariant-mass distribution of the $ZZ$ pair (a) inclusive and (b) subject to the
  jet veto of Eq.~\eqref{eq:jetveto}.
  Main panel: $\prNNLOQCD$, $\prNNLOQCDpNLOEW$, Eq.~\eqref{eq:comb:add},
  and $\prNNLOQCDpNLOEWpMIX$, Eq.~\eqref{eq:comb:addmix}. \
  1st ratio panel: correction factors $\kappa$ of the $\prNLOEW$, $\prNLOQCD$, $\prNNLOQCD$ and
  $\prNNLOQCDpNLOEWpMIX$ corrections with respect to $\prLO$, at the central scale. \
  2nd ratio panel: predictions with exact, $\prNNLOQCDpNLOEWpMIX$, and factorised,
  $\prNNLOQCDpNLOEWpMIXfac$, mixed corrections normalised to $\prNNLOQCDpNLOEW$. \
  3rd ratio panel: $\prNNLOQCDtNLOEWqq$ and $\prNNLOQCDpNLOEWpMIXpMIXfac$ normalised to $\prNNLOQCDpNLOEWpMIX$. \
  The opaque bands indicate scale uncertainties, and for the mixed corrections,
  the uncertainty of the Sudakov approximation, Eq.~\eqref{eq:mixed:unc},
  is shown as an additional hatched band in the 2nd ratio panel.}
\label{fig:mix_m_ZZ}
\end{figure}

\begin{figure}[tbh]
\centering
\subfloat[]{\includegraphics[width=0.48\textwidth]{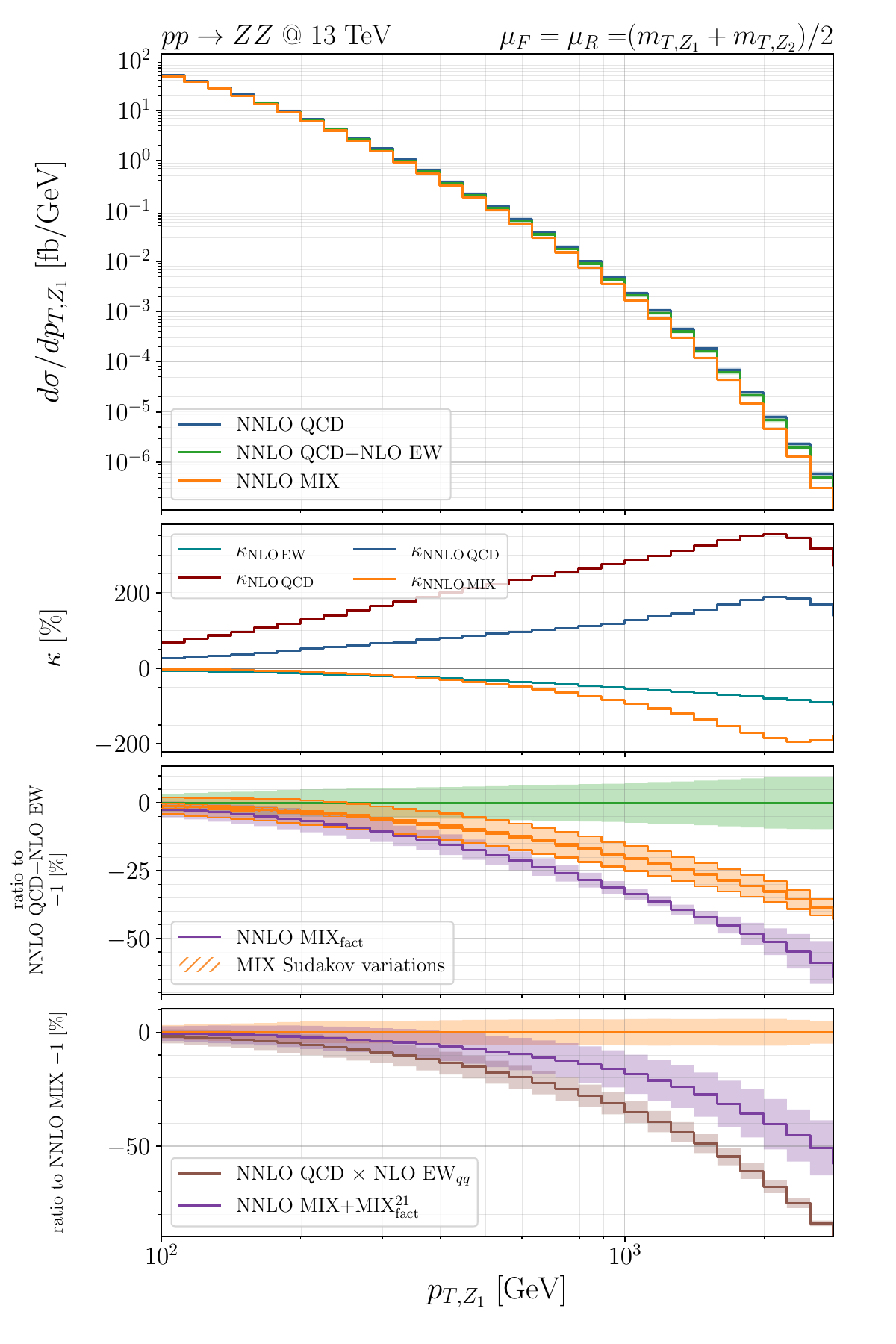}}
\hfill
\subfloat[]{\includegraphics[width=0.48\textwidth]{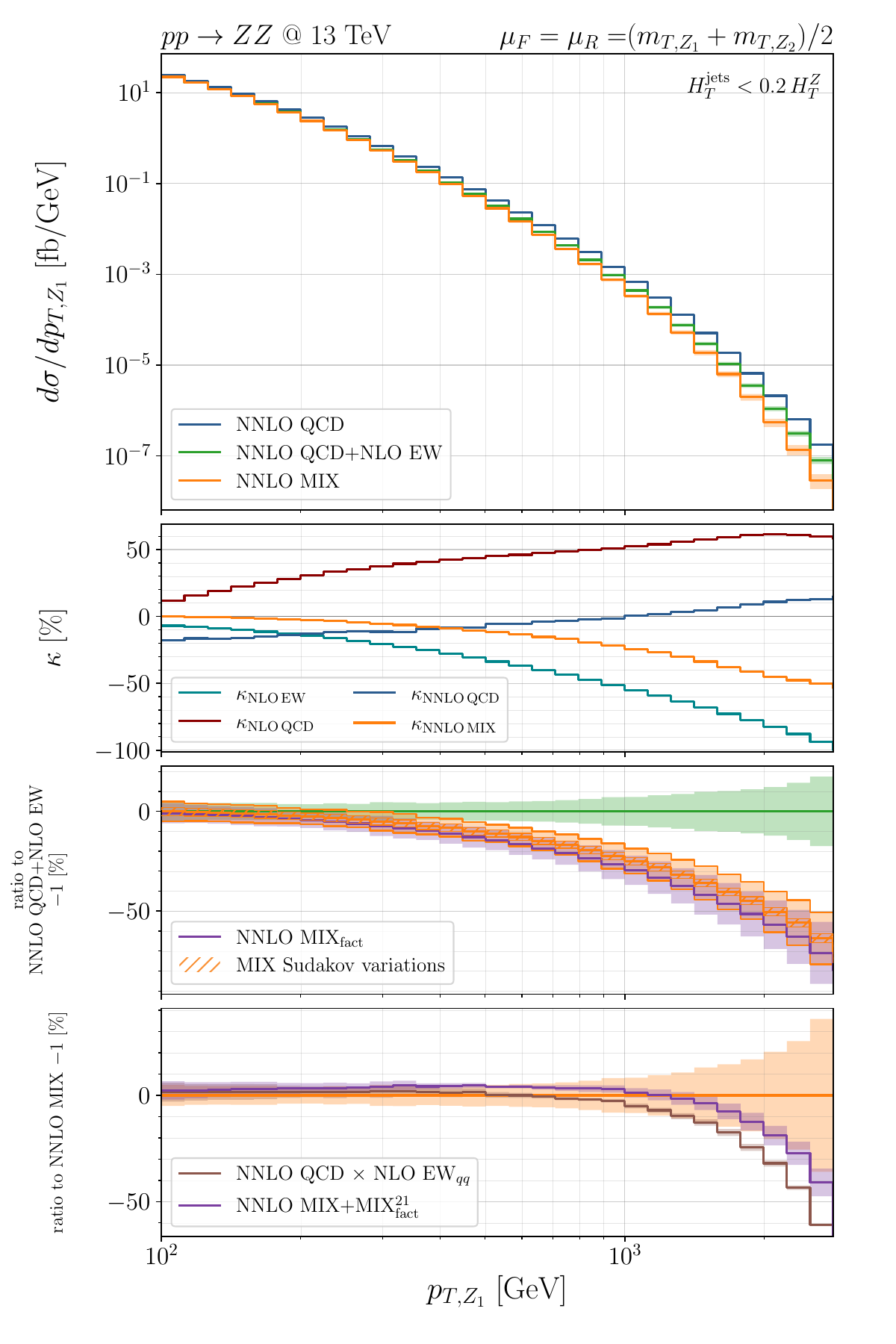}}
\caption{Transverse momentum of the harder $Z$ boson (a) inclusive and (b) subject to the jet veto of Eq.~\eqref{eq:jetveto}.
  Predictions and ratios as in Fig.~\ref{fig:mix_m_ZZ}.}
\label{fig:mix_pTZ1}
\end{figure}

\begin{figure}[tbh]
\centering
\subfloat[]{\includegraphics[width=0.48\textwidth]{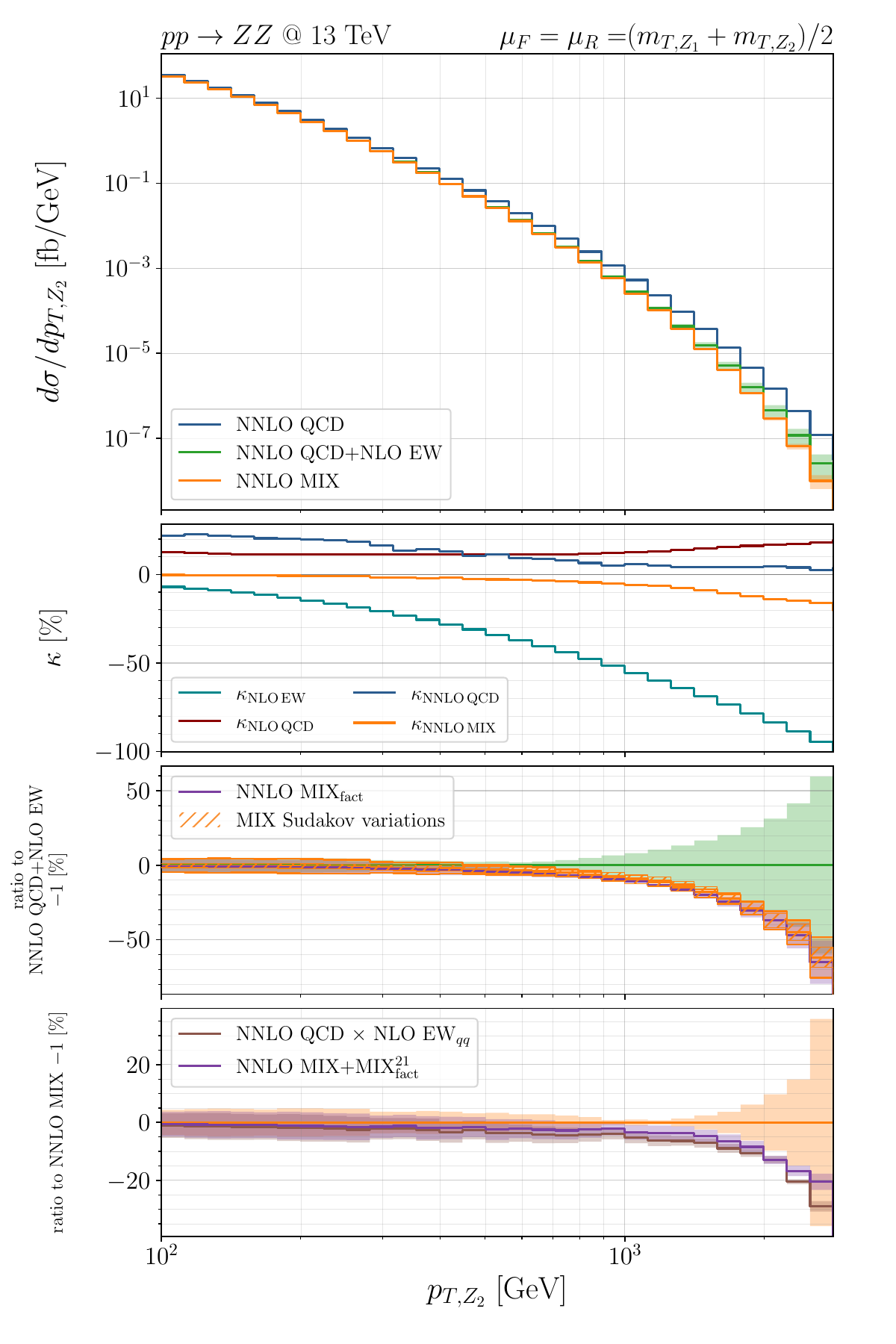}}
\hfill
\subfloat[]{\includegraphics[width=0.48\textwidth]{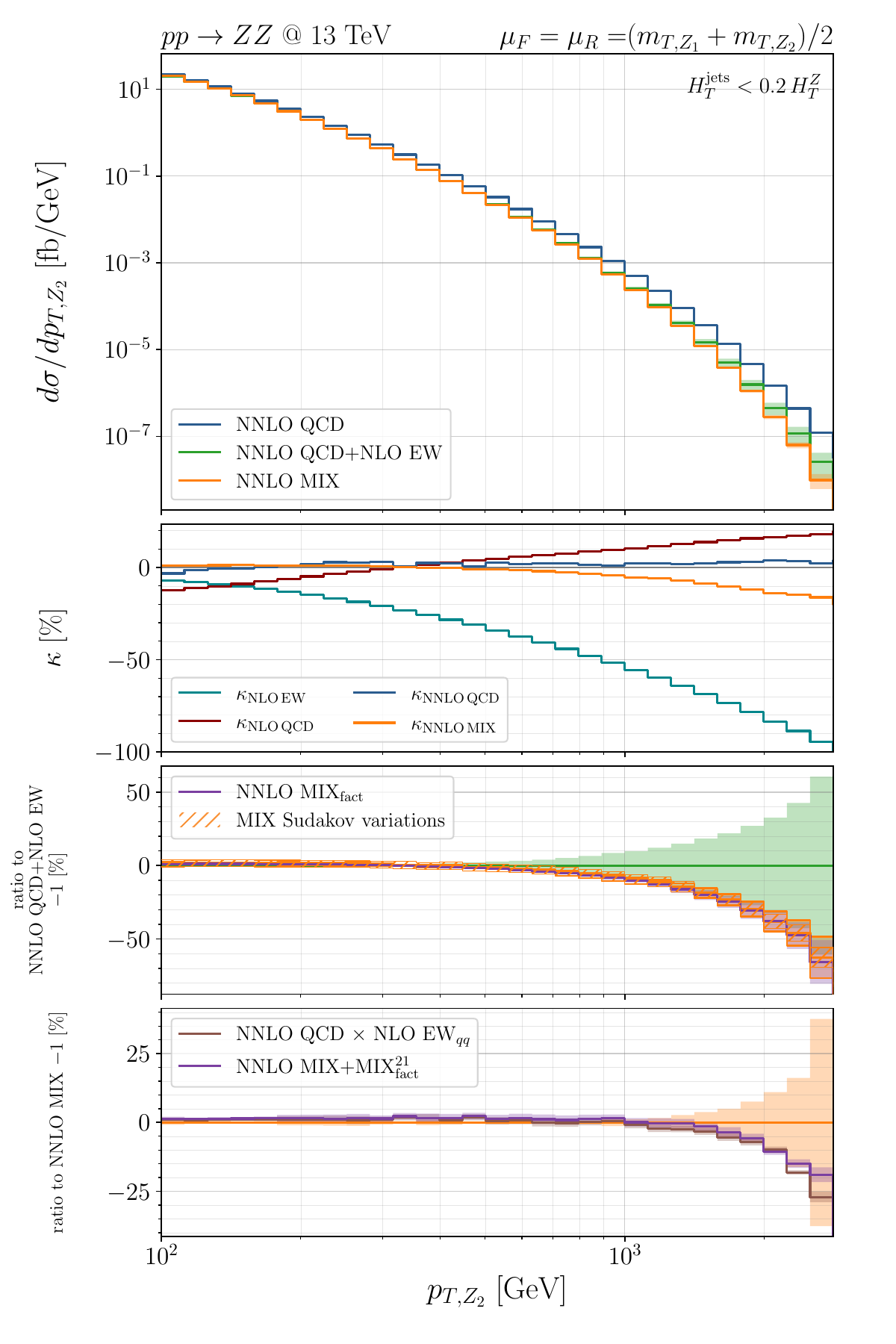}}
\caption{Transverse momentum of the softer $Z$ boson (a) inclusive and (b) subject to the
  jet veto of Eq.~\eqref{eq:jetveto}. Predictions and ratios as in Fig.~\ref{fig:mix_m_ZZ}.}
\label{fig:mix_pTZ2}
\end{figure}

We begin with the invariant-mass distribution of the $ZZ$ pair, $m_{ZZ}$,
for the inclusive selection in Fig.~\ref{fig:mix_m_ZZ}(a).
In the tail of this distribution, both $Z$ bosons are highly energetic,
but they need not have large transverse momenta: even with \mbox{$|\eta_Z|<3$},
forward configurations with \mbox{$|t|\ll\hat s$} can contribute.
Thus, in these configurations not all invariants satisfy the condition~\eqref{la},
leaving room for non-factorising effects in the NNLO mixed corrections.

The NLO QCD corrections for the central scale choice,
\mbox{$\kappa_{\prNLOQCD}=d\sigma^{(1,0)}/d\sigma_{\prLO}$},
shown in the first ratio panel of \reffi{fig:mix_m_ZZ}, peak at about $+45\%$ around
\mbox{$m_{ZZ}\approx 600$~GeV} and decrease to about $+20\%$ at 6\,TeV,
whereas the NNLO QCD corrections, \mbox{$\kappa_{\prNNLOQCD}=d\sigma^{(2,0)}/d\sigma_{\prLO}$},
grow from about $+25\%$ at 1\,TeV to $+45\%$ at 4\,TeV, driven by the 
$qq$ channels that open up in the double-real corrections and are enhanced by
the valence-quark PDFs at large momentum fractions.
The NLO EW corrections, \mbox{$\kappa_{\prNLOEW}=d\sigma^{(0,1)}/d\sigma_{\prLO}$},
grow in the tail of the $m_{ZZ}$ distribution due to the impact of EW Sudakov logarithms,
from about $-17\%$ at 1\,TeV to $-35\%$ at 3\,TeV.
The mixed corrections, \mbox{$\kappa_{\prNNLOQCDpNLOEWpMIX}=d\sigma^{(1,1)}/d\sigma_{\prLO}$},
reach $-3\%$ ($-6\%$) at $1$\,TeV ($3$\,TeV) and reduce the $\prNNLOQCDpNLOEW$ prediction by
about $3\%$ ($6\%$) there, as shown in the second ratio panel.
The factorised approximation $\prNNLOQCDpNLOEWpMIXfac$ overestimates these corrections by about $2$--$3\%$. 
In this distribution, the uncertainty of the Sudakov approximation of the mixed corrections
amounts to about $\pm2$--$2.5\%$, well within the scale uncertainties. 
The factorised $\ord(\as^2\alpha)$ term included in the third
ratio panel is driven by the sizeable NNLO QCD and NLO EW corrections,
and reduces the $\prNNLOQCDpNLOEWpMIX$
prediction by a further $2\%$ and $12\%$ at 1\,TeV and 3\,TeV, respectively, and grows even bigger 
in the tail of the $m_{ZZ}$ distribution, where it becomes comparable to or larger
than the QCD scale uncertainties.
The multiplicative combination $\prNNLOQCDtNLOEWqq$ lies about $3\%$ lower still.
Since it differs from $\prNNLOQCDpNLOEWpMIXpMIXfac$ only in the treatment of the $\ord(\as\alpha)$ term,
this corresponds to the same shift as that between the factorised and the exact mixed corrections
in the second ratio panel, but now normalised to $\prNNLOQCDpNLOEWpMIX$ rather than to $\prNNLOQCDpNLOEW$.
Since the factorised approximation already overestimates the exact mixed corrections at $\ord(\as\alpha)$,
the factorised $\ord(\as^2\alpha)$ term should be regarded as an uncertainty estimate
rather than an improved prediction for the inclusive $m_{ZZ}$ distribution.

The transverse momentum of the harder $Z$ boson, $p_{\rT, Z_1}$, in the inclusive
phase space, shown in Fig.~\ref{fig:mix_pTZ1}(a), tells a different story.
In its tail, this observable is subject to very large
QCD corrections, with \mbox{$\kappa_{\prNLOQCD}\approx 280\%$}
and \mbox{$\kappa_{\prNNLOQCD}\approx 120\%$} at 1\,TeV, and $350\%$ and
$185\%$, respectively, at 2\,TeV. At the same time, the NLO EW corrections,
which are computed for the hard--$ZZ$ production process, reach about $-50\%$ at 1\,TeV and
approach $-85\%$ at 2\,TeV.
The factorised approximation multiplies these two
effects and predicts mixed corrections of about $-30\%$ at 1\,TeV and $-60\%$ at
3\,TeV relative to $\prNNLOQCDpNLOEW$, whereas the exact mixed corrections amount
to only about $-20\%$ and $-40\%$, respectively, with
\mbox{$\kappa_{\prNNLOQCDpNLOEWpMIX}\approx-90\%$} at 1\,TeV, compared to
\mbox{$\kappa_{\prNLOQCD}\,\kappa_{\prNLOEW}\approx-145\%$}.
As anticipated in Sec.~\ref{sec:nnlo_comb}, at large $p_{\rT, Z_1}$ 
the relevant EW corrections are
those of the production of a hard--$Zj$ system, which are smaller than
those of the hard--$ZZ$ process due to the different EW couplings.
The explicitly calculated result lies between the additive and the multiplicative
approaches and eliminates the uncertainty associated with such combinations.
Consequently, the prescription proposed in Ref.~\cite{Grazzini:2019jkl} for
observables with giant $K$-factors --- taking the average of additive and multiplicative combinations
as the nominal prediction with half their spread as an uncertainty estimate --- is in full agreement
with the explicitly calculated NNLO mixed corrections, but given the assigned error far less predictive.
The uncertainty of the Sudakov approximation is below $1\%$, since
the two-loop virtual corrections contribute only to Born-like
configurations, which are subdominant here.
The factorised $\ord(\as^2\alpha)$ term in the third ratio panel is enhanced by the large QCD
corrections as well and reduces the $\prNNLOQCDpNLOEWpMIX$ prediction by about
$17\%$ ($38\%$) at 1\,TeV (2\,TeV), while
the multiplicative combination lies a further $16\%$~($33\%$)
lower.
Since factorisation fails for this observable
already at $\ord(\as\alpha)$, this factorised term is not a reliable estimate,
and should rather be seen as an indication of the size of corresponding higher-order perturbative contributions
in the tail of the $p_{\rT, Z_1}$ distribution.
Following the reasoning of Ref.~\cite{Grazzini:2019jkl}, one may consider the average
of $\prNNLOQCDpNLOEWpMIX$ and $\prNNLOQCDpNLOEWpMIXpMIXfac$ as a best prediction at this order,
with half the spread between them as an uncertainty estimate.

For the  transverse-momentum distribution of the softer $Z$
boson, $p_{\rT, Z_2}$, in the inclusive
phase space, shown in Fig.~\ref{fig:mix_pTZ2}(a), the requirement of having two hard $Z$ bosons
in its tail suppresses hard-$Zj$ configurations substantially:
the NLO QCD corrections remain moderate, rising from about $+10\%$ at 1\,TeV to
$+15\%$ at 2\,TeV, and the NNLO QCD corrections are at the level of a few
percent. The NLO EW corrections are as large
as for $p_{\rT,Z_1}$, about $-55\%$ ($-80\%$) at 1\,TeV (2\,TeV).
Explicitly calculated and factorised mixed corrections now agree closely
over the whole range. Although
$\kappa_{\prNNLOQCDpNLOEWpMIX}$ amounts to only about $-6\%$ ($-13\%$) at $1$\,TeV ($2$\,TeV),
the mixed corrections reach about $-8\%$ ($-33\%$) relative to $\prNNLOQCDpNLOEW$,
which is itself strongly reduced by
NLO EW corrections that approach $-100\%$ in the tail of the distribution.
In this regime, the fixed-order expansion of the EW
corrections breaks down, requiring resummation. Since Born-like
configurations dominate, the relative uncertainty of the Sudakov approximation is larger
than for $p_{\rT,Z_1}$, about $2\%$ ($5\%$) at $1$\,TeV ($2$\,TeV). The factorised
$\ord(\as^2\alpha)$ term remains below about $5\%$ up to 1.5\,TeV, and the multiplicative combination,
which includes the same $\ord(\as^2\alpha)$ term, agrees with \prNNLOQCDpNLOEWpMIXpMIXfac{} within a few
percent up to 2\,TeV.
Above 2\,TeV, the term grows to about $10$--$20\%$, as a consequence of the suppressed normalisation.

The jet veto of Eq.~\eqref{eq:jetveto}, shown in the (b) panels of
Figs.~\ref{fig:mix_m_ZZ}--\ref{fig:mix_pTZ2}, suppresses the hard QCD radiation
responsible for the giant $K$-factors~\cite{Grazzini:2019jkl} without generating large jet-veto logarithms.
For $p_{\rT,Z_1}$, see Fig.~\ref{fig:mix_pTZ1}(b),
the NLO QCD corrections decrease to about $+50$--$60\%$ in the TeV range, and the
NNLO QCD corrections remain below $+15\%$. With the QCD and EW corrections
now referring to the same hard-$ZZ$ process, the factorised approximation
reproduces the exact mixed corrections closely also for
$p_{\rT,Z_1}$, yielding about $-28\%$ versus
$-24\%$ at 1\,TeV and $-54\%$ versus $-48\%$ at 2\,TeV. For $p_{\rT,Z_2}$,
see Fig.~\ref{fig:mix_pTZ2}(b), the
veto has little effect on the mixed corrections, since requiring a second hard $Z$ boson already substantially
suppresses contributions with hard jets. For $m_{ZZ}$, see Fig.~\ref{fig:mix_m_ZZ}(b), the veto drives
the NLO QCD corrections negative below about 500~GeV and the NNLO QCD corrections
negative up to about 4\,TeV. The mixed corrections change sign at about 1.5\,TeV
and reach $-10\%$ at 6\,TeV. Here, the factorised approximation reproduces
the explicit mixed NNLO corrections within about $2\%$.
Relative to the vetoed cross sections, the uncertainty of the Sudakov
approximation increases to about $\pm4\%$ for $m_{ZZ}$ and $\pm2$--$3\%$ for
$p_{\rT,Z_1}$, since the two-loop virtual corrections  are not reduced by the veto,
whereas real-emission configurations are. In this way, for $m_{ZZ}>3$\,TeV the uncertainty of the Sudakov
approximation starts to exceed the scale uncertainties, which are reduced in the tail.
The factorised $\ord(\as^2\alpha)$ term, illustrated in the third panels, is
reduced in line with
the QCD corrections. For $m_{ZZ}$ this factorised term is positive,
amounting to about $+2$--$4\%$ below 3\,TeV, and turns negative at about 4\,TeV, reaching
$-5\%$ at 6\,TeV. For
$p_{\rT,Z_1}$ it stays within $\pm5\%$ up to about
1.2\,TeV, and becomes large above 2\,TeV due to the suppressed normalisation. For
$p_{\rT,Z_2}$ the results are very similar to those for the inclusive case.

An important observation concerns the QCD scale uncertainty in the tail of the
$p_{\rT,Z_2}$ distribution, both inclusively and with the jet veto. The uncertainty band of
the $\prNNLOQCDpNLOEW$ prediction grows to
about $\pm30\%$ at 2\,TeV and reaches about $+60\%$ towards 3\,TeV. This is an artefact
of the additive combination. The LO process \mbox{$q\bar q\to ZZ$} is of
$\ord(\alpha^2)$, and its scale dependence arises only from $\muf$ through the
PDFs. The NLO EW corrections $d\sigma^{(0,1)}$ inherit this LO-like $\muf$
dependence, which is compensated only by their QCD corrections
at $\ord(\as\alpha)$. In the tail of
$p_{\rT,Z_2}$, where $d\sigma^{(0,1)}$ is large and
the QCD corrections are moderate, this uncompensated variation
becomes comparable to the strongly reduced $\prNNLOQCDpNLOEW$ prediction itself. 
By contrast, in the multiplicative combination $\prNNLOQCDtNLOEWqq$,
shown in the lower ratio panel, the LO-like scale uncertainty of the NLO EW correction is
largely cancelled in the factorised construction.
The inclusion of the mixed
corrections on top of $\prNNLOQCDpNLOEW$ reduces the scale uncertainty, in units
of $\prNNLOQCDpNLOEW$, to
about $\pm5\%$ at 2\,TeV and $\pm14\%$ towards 3\,TeV, i.e.\ by a
factor of four to six.
Relative to
$\prNNLOQCDpNLOEWpMIX$ itself (third ratio panel), it remains about $\pm10\%$ at 2\,TeV and $\pm35\%$
towards 3\,TeV, reflecting the strong suppression of
the cross section. In the presence of large EW
Sudakov corrections, the mixed corrections are thus required not only for the central prediction but also
for a reliable estimate of its scale uncertainty.

In summary, the explicit mixed corrections confirm that QCD and EW corrections
factorise whenever both refer to the hard-$ZZ$ process, as for $p_{\rT,Z_2}$
and, with the jet veto, for all considered observables. For these observables,
the factorised $\ord(\as^2\alpha)$ term should therefore be included in the nominal prediction,
as long as the fixed-order expansion of the EW corrections remains reliable,
while for the inclusive $m_{ZZ}$ and $p_{\rT,Z_1}$ distributions it should be regarded as an uncertainty estimate.
In all cases, the uncertainty of the Sudakov approximation is comparable to or smaller than the scale
uncertainties.

%%%%%%%%%%%%%%%%%%%%%%%%%%%%%%%%%%%%%%%%%%%%%%%%%%%%%%%%%%%%%%%%%%%%%%%
\subsection{Complete NNLO and beyond}\label{sec:nnlo_all}
%%%%%%%%%%%%%%%%%%%%%%%%%%%%%%%%%%%%%%%%%%%%%%%%%%%%%%%%%%%%%%%%%%%%%%%

Finally, we also include the NNLO EW corrections, thus
combining all NNLO corrections in the mixed coupling
expansion, and study the size of additional higher-order terms included in factorised form.
In Figs.~\ref{fig:all_m_ZZ}--\ref{fig:all_pTZ2} we discuss the same selection of kinematic distributions
as in Sec.~\ref{sec:nnlo_mixed}.
The main panels show the $\prNNLOQCDpNLOEWpMIX$ prediction of
Eq.~\eqref{eq:comb:addmix} and the complete NNLO prediction
of Eq.~\eqref{eq:comb:addmixnnlo}, which includes the full tower of second-order corrections,
$d\sigma^{(2,0)}$, $d\sigma^{(1,1)}$, and also $d\sigma^{(0,2)}$. The first ratio panels depict
the EW correction factors
$\kappa_{\prNLOEW}$
and \mbox{$\kappa_{\prnNLOEW}=d\sigma^{(0,2)}/d\sigma_{\prLO}$} for the central
scale choice, and the second ratio panels show the
$\prNNLOQCDpnNLOEWpMIX$ predictions
normalised to those at $\prNNLOQCDpNLOEWpMIX$, with their scale uncertainty bands. 
The third ratio panels provide, normalised to
$\prNNLOQCDpnNLOEWpMIX$, the predictions $\prNNLOQCDonNLOEW$ of
Eq.~\eqref{eq:comb:best}, which includes factorised
$\ord(\as^2\alpha)$ and $\ord(\as\alpha^2)$ terms, and
$\prNNLOQCDonNLOEWpMIXfac$ of Eq.~\eqref{eq:comb:highest}, which
furthermore includes  a factorised $\ord(\as^2\alpha^2)$ term. 
Since the large NLO EW corrections reduce the normalisations in the tails, relative effects 
are enhanced in the second ratio panel.

%%%%%%%%%%%%%%%%%%%%%%%%%%%%%%%%%%%%%%%%%%%%%%%%%%%%%%%%%%%%%%%%%%%%%%%
\begin{figure}[t]
\centering
\subfloat[]{\includegraphics[width=0.48\textwidth]{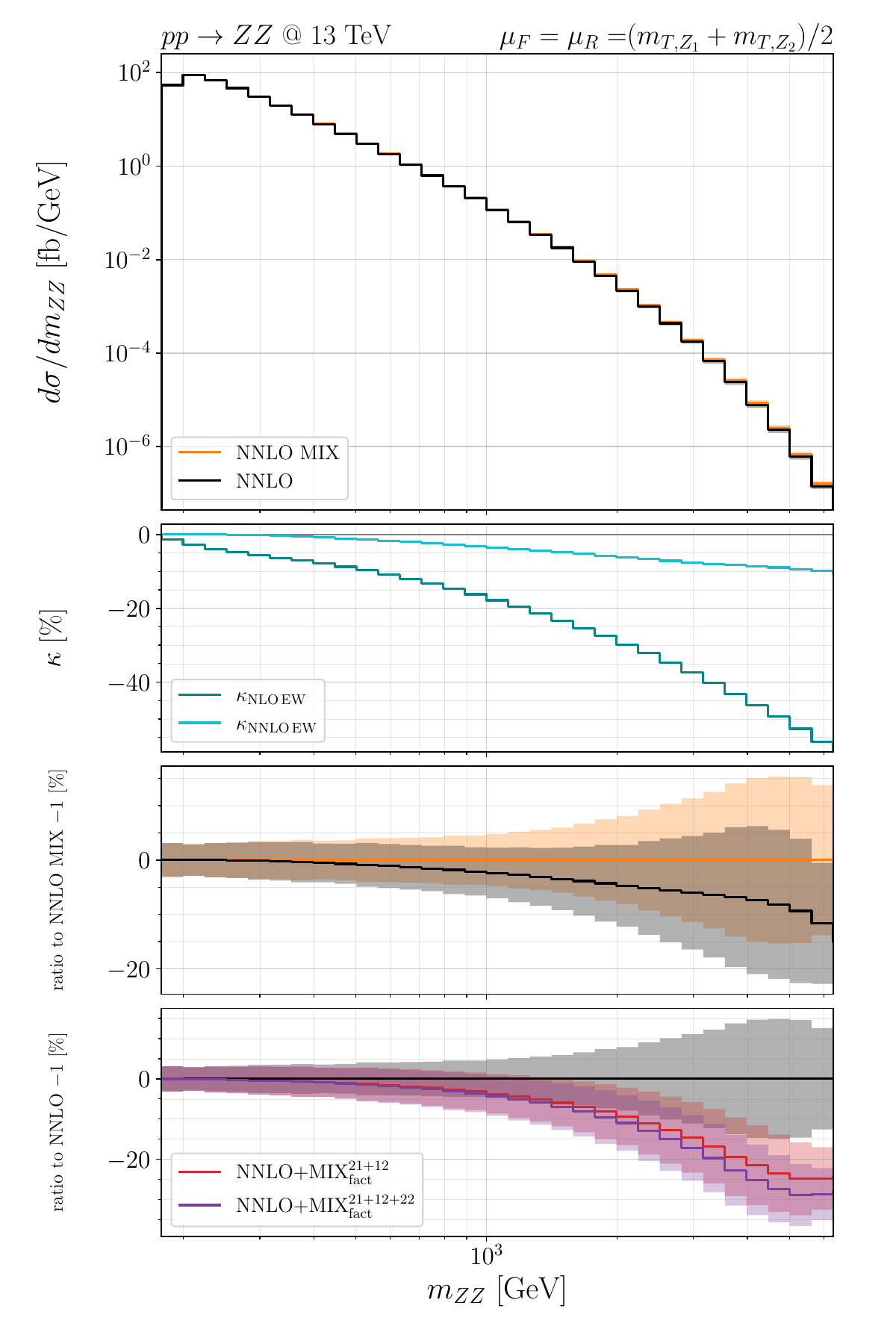}}
\hfill
\subfloat[]{\includegraphics[width=0.48\textwidth]{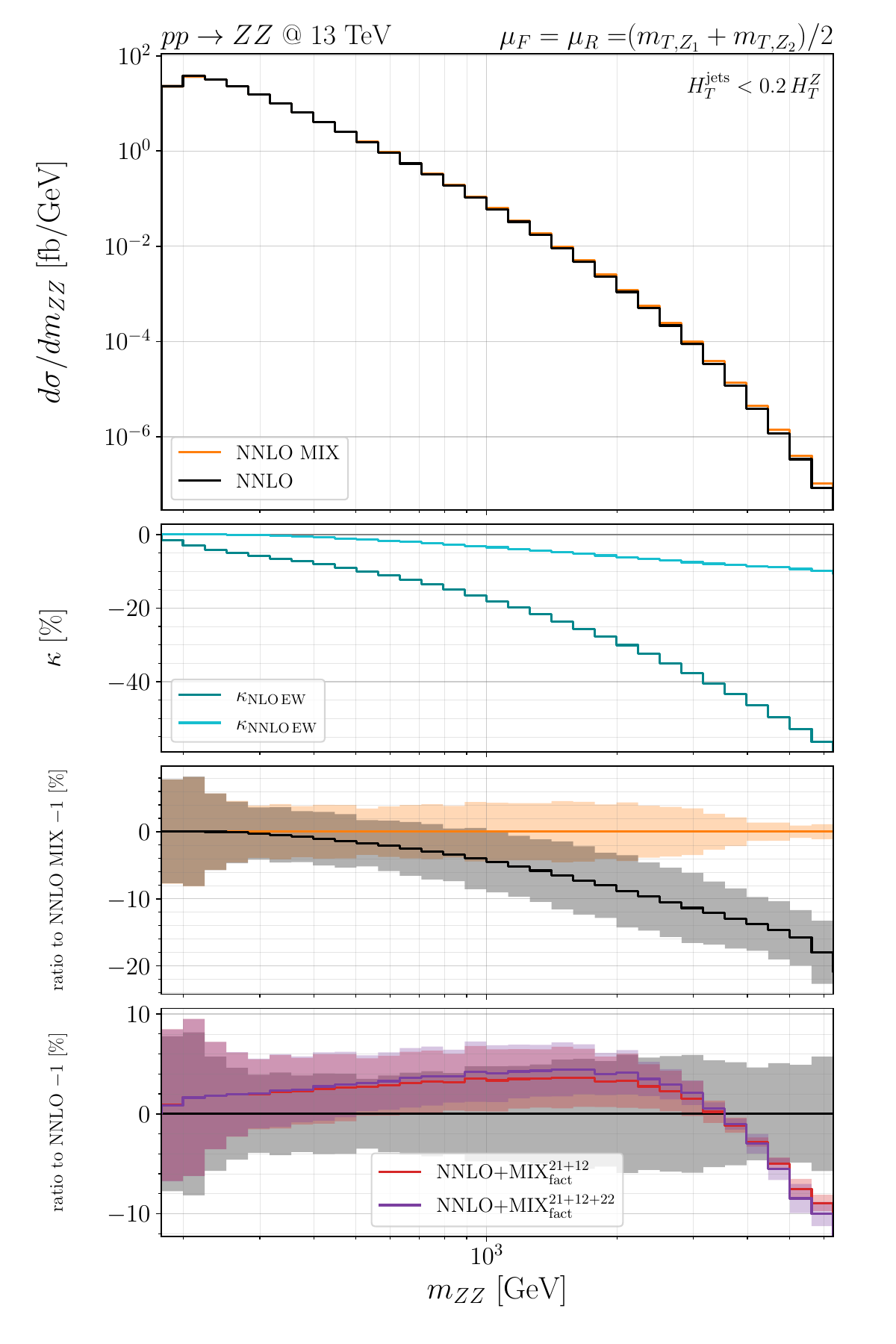}}
\caption{Invariant-mass distribution of the $ZZ$ pair (a) inclusive and (b) subject to the jet veto of Eq.~\eqref{eq:jetveto}. \
  Main panel: $\prNNLOQCDpNLOEWpMIX$, Eq.~\eqref{eq:comb:addmix}, and $\prNNLOQCDpnNLOEWpMIX$, Eq.~\eqref{eq:comb:addmixnnlo}. \
  1st ratio panel: correction factors $\kappa$ of the $\prNLOEW$ and $\prnNLOEW$ corrections
  with respect to $\prLO$, at the central scale. \
  2nd ratio panel: $\prNNLOQCDpnNLOEWpMIX$ normalised to $\prNNLOQCDpNLOEWpMIX$. \
  3rd ratio panel: $\prNNLOQCDonNLOEW$, Eq.~\eqref{eq:comb:best}, and $\prNNLOQCDonNLOEWpMIXfac$,
  Eq.~\eqref{eq:comb:highest}, normalised to $\prNNLOQCDpnNLOEWpMIX$. \
  The shown bands indicate scale uncertainties.
}
\label{fig:all_m_ZZ}
\end{figure}
%%%%%%%%%%%%%%%%%%%%%%%%%%%%%%%%%%%%%%%%%%%%%%%%%%%%%%%%%%%%%%%%%%%%%%%

For the $m_{ZZ}$ distribution in the inclusive selection, shown in Fig.~\ref{fig:all_m_ZZ}(a), the NNLO EW 
corrections are negative and much smaller than those at NLO EW,
with \mbox{$\kappa_{\prnNLOEW}\approx-3\%$} ($-6\%$) at $1$\,TeV ($2$\,TeV),
compared to \mbox{$\kappa_{\prNLOEW}\approx-17\%$} ($-29\%$).
They reduce the $\prNNLOQCDpNLOEWpMIX$ prediction by about $2\%$ ($5\%$), covered by the scale uncertainties.
Among the factorised higher-order terms, the $\ord(\as^2\alpha)$
term discussed in Sec.~\ref{sec:nnlo_mixed} dominates, while the
$\ord(\as\alpha^2)$ and $\ord(\as^2\alpha^2)$ terms contribute at
most about $-3\%$ and $-4\%$, respectively, at \mbox{$m_{ZZ}\approx6$\,TeV}, and below about $1\%$ at 1\,TeV.
Altogether, the $\prNNLOQCDonNLOEWpMIXfac$
prediction lies about $4\%$ ($10\%$) below $\prNNLOQCDpnNLOEWpMIX$ at
$1$\,TeV ($2$\,TeV), and the difference grows further at higher $m_{ZZ}$,
where it exceeds the scale
uncertainty of the latter.
Since the factorised approximation already overestimates the exact 
mixed corrections at $\ord(\as\alpha)$, as shown in \refse{sec:nnlo_mixed}, the factorised higher-order terms 
should individually be regarded as an uncertainty estimate rather than
an improved prediction for the inclusive $m_{ZZ}$ distribution.

%%%%%%%%%%%%%%%%%%%%%%%%%%%%%%%%%%%%%%%%%%%%%%%%%%%%%%%%%%%%%%%%%%%%%%%
\begin{figure}[tb]
\centering
\subfloat[]{\includegraphics[width=0.48\textwidth]{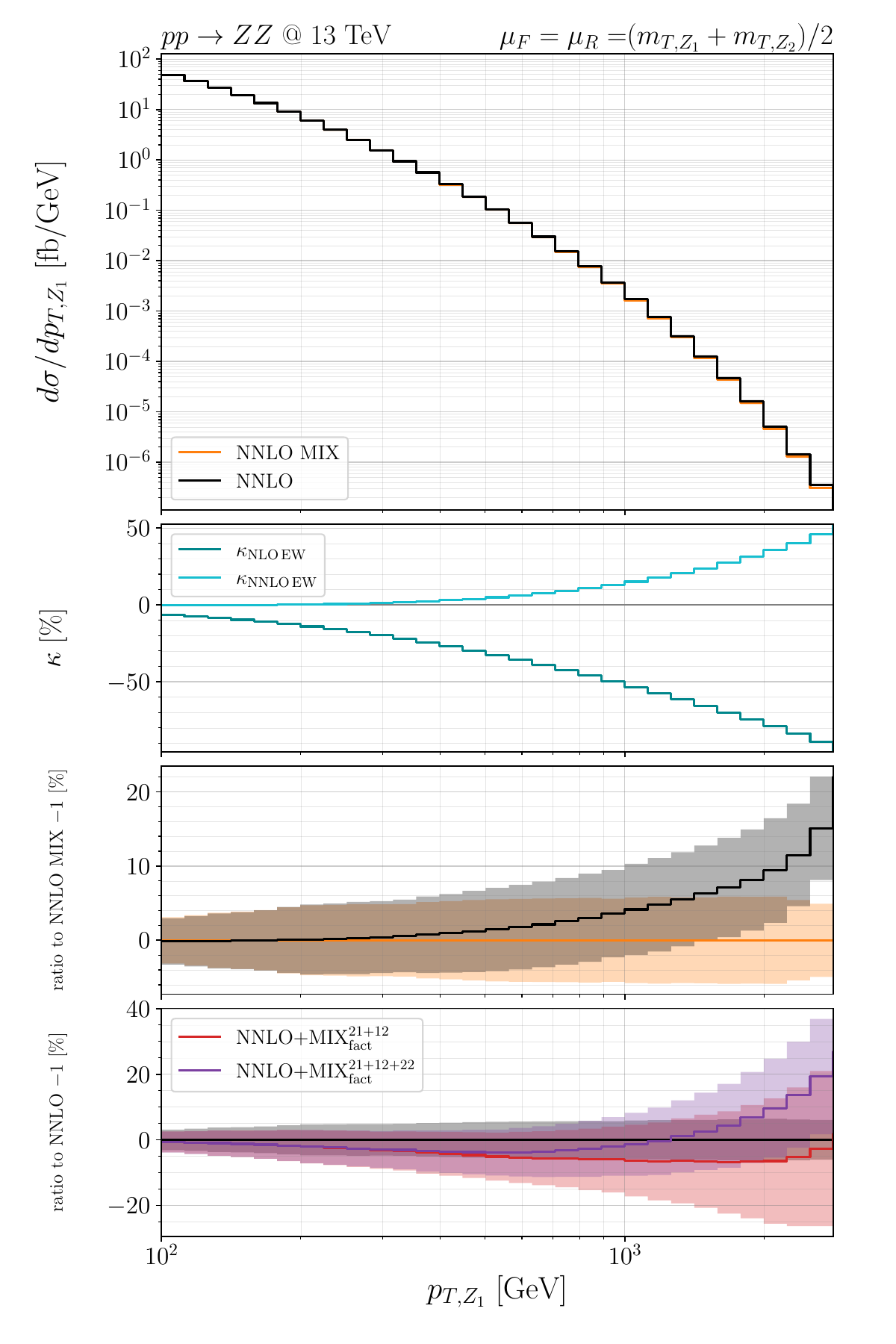}}
\hfill
\subfloat[]{\includegraphics[width=0.48\textwidth]{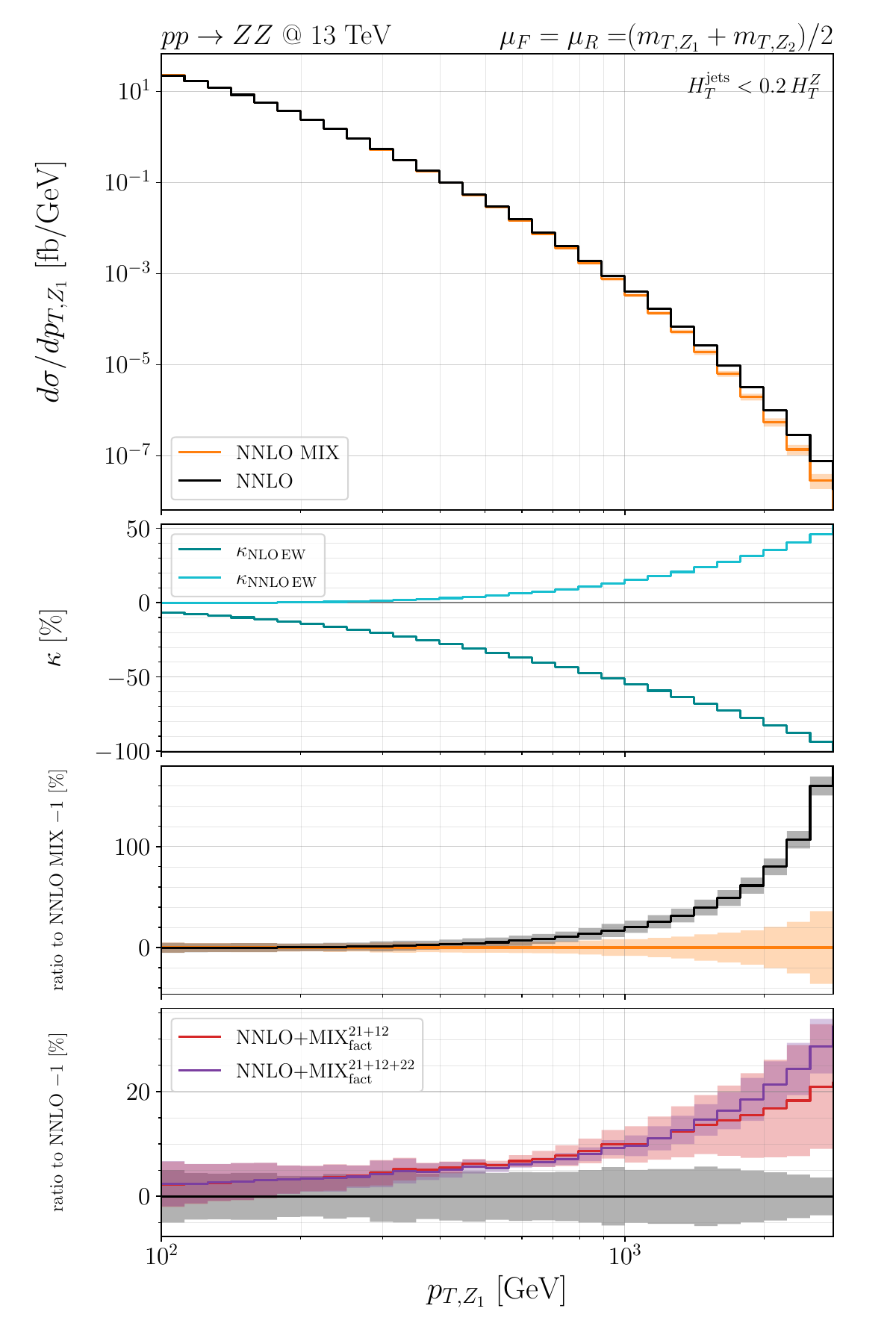}}
\caption{Transverse momentum of the harder $Z$ boson (a) inclusive and (b) subject to
  the jet veto of Eq.~\eqref{eq:jetveto}. Predictions and ratios as in Fig.~\ref{fig:all_m_ZZ}.}
\label{fig:all_pTZ1}
\end{figure}
%%%%%%%%%%%%%%%%%%%%%%%%%%%%%%%%%%%%%%%%%%%%%%%%%%%%%%%%%%%%%%%%%%%%%%%

%%%%%%%%%%%%%%%%%%%%%%%%%%%%%%%%%%%%%%%%%%%%%%%%%%%%%%%%%%%%%%%%%%%%%%%
\begin{figure}[tb]
\centering
\subfloat[]{\includegraphics[width=0.48\textwidth]{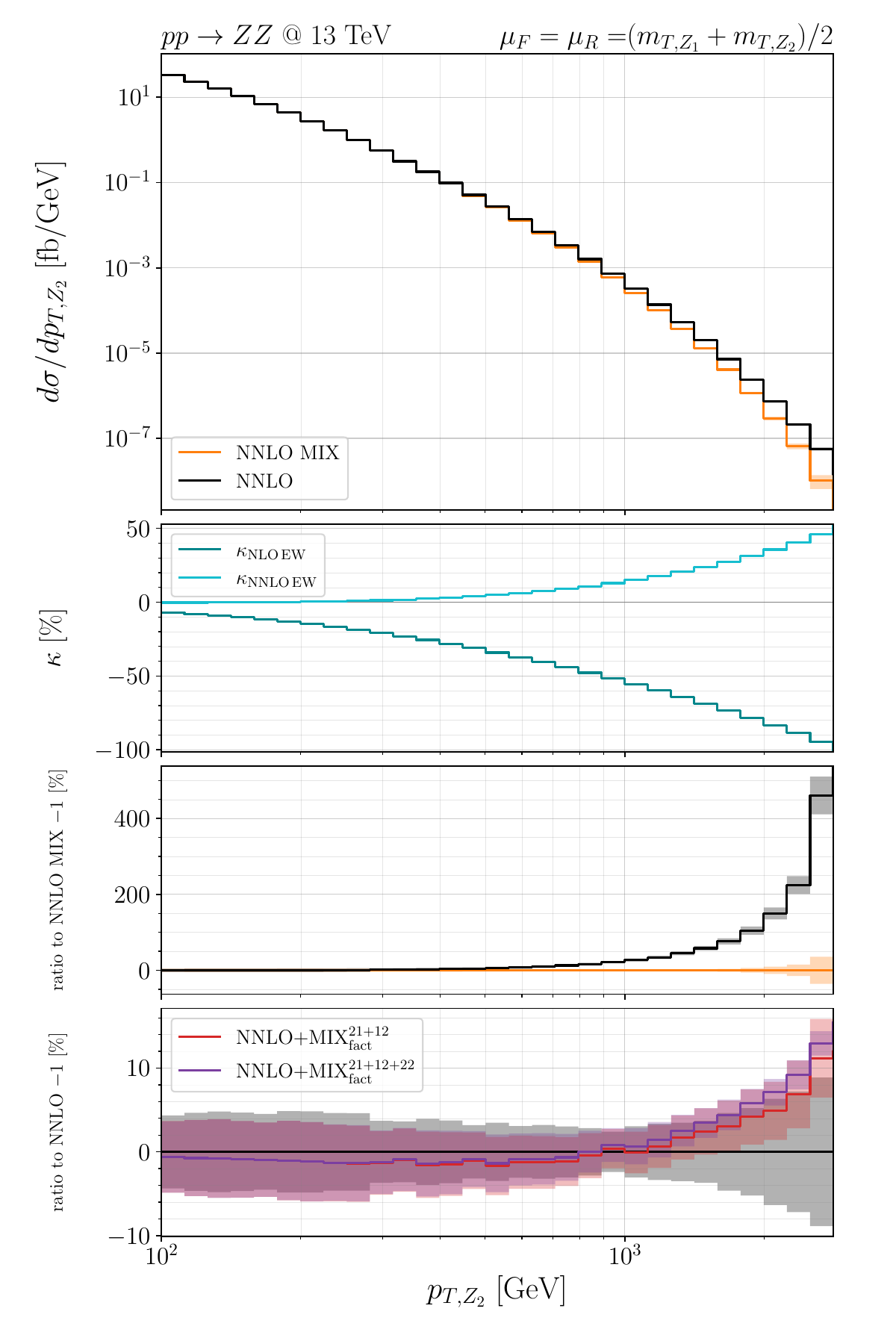}}
\hfill
\subfloat[]{\includegraphics[width=0.48\textwidth]{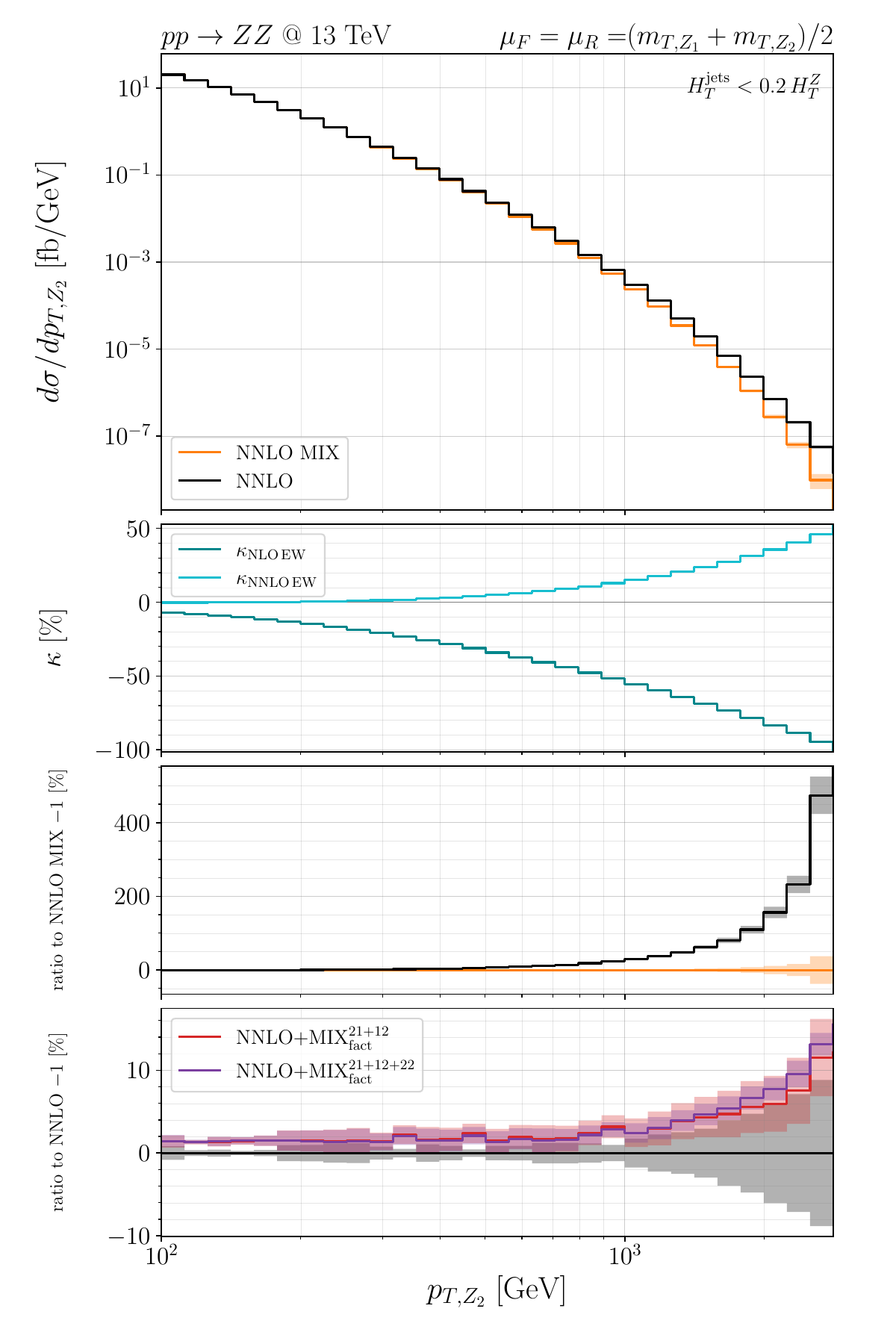}}
\caption{Transverse momentum of the softer $Z$ boson (a) inclusive and (b) subject to
  the jet veto of Eq.~\eqref{eq:jetveto}. Predictions and ratios as in Fig.~\ref{fig:all_m_ZZ}.}
\label{fig:all_pTZ2}
\end{figure}
%%%%%%%%%%%%%%%%%%%%%%%%%%%%%%%%%%%%%%%%%%%%%%%%%%%%%%%%%%%%%%%%%%%%%%%

For the $p_{\rT, Z_1}$ distribution in the inclusive phase space, shown in
Fig.~\ref{fig:all_pTZ1}(a), the NNLO~EW corrections are positive, with
\mbox{$\kappa_{\prnNLOEW}\approx+14\%$} ($+33\%$) at $1$\,TeV ($2$\,TeV). Owing to the large QCD
corrections in the normalisation, they increase the $\prNNLOQCDpNLOEWpMIX$ prediction by
only about $4\%$ ($9\%$) there. The factorised higher-order
terms are, instead, enhanced by the large QCD corrections. The factorised
$\ord(\as^2\alpha)$ term, which reduces the prediction by up to
$50\%$, is largely
compensated by the factorised $\ord(\as\alpha^2)$ term, so
that the $\prNNLOQCDonNLOEW$ prediction lies only about
$6\%$ below $\prNNLOQCDpnNLOEWpMIX$ up to 2\,TeV. The factorised
$\ord(\as^2\alpha^2)$ term increases the prediction by a
further $4\%$ ($15\%$) at $1$\,TeV ($2$\,TeV).
However, since factorisation fails for this
observable already at $\ord(\as\alpha)$, the factorised higher-order terms are
not reliable here and should rather be seen
as an estimate of the uncertainty due to missing higher-order mixed corrections beyond NNLO.

For the $p_{\rT, Z_2}$ distribution in the inclusive phase space, shown in
Fig.~\ref{fig:all_pTZ2}(a), the QCD corrections are moderate, but
the positive NNLO EW corrections are
sizeable. They increase the
$\prNNLOQCDpNLOEWpMIX$ prediction by about $25\%$ ($125\%$) at 1\,TeV (2\,TeV),
since this prediction is strongly suppressed by NLO EW
corrections that approach $-100\%$ in the tail of the distribution.
As indicated above, in this regime the fixed-order expansion of the EW corrections
breaks down, and a resummation of the EW Sudakov logarithms is required.
The factorised higher-order terms stay within a few percent up to 1.5\,TeV and amount to
about $+5\%$ at 2\,TeV. As the $p_{\rT, Z_2}$ distribution is dominated by hard-$ZZ$ configurations,
the $\prNNLOQCDonNLOEWpMIXfac$ prediction should be regarded as nominal for this distribution.

The jet veto, shown in the (b) panels of
Figs.~\ref{fig:all_m_ZZ}--\ref{fig:all_pTZ2}, leaves the EW correction
factors essentially unchanged, but it reduces the QCD corrections, thereby lowering both the
normalisation and the factorised terms built from them. In the $m_{ZZ}$ distribution,
 the NNLO EW corrections
therefore reduce the $\prNNLOQCDpNLOEWpMIX$ prediction by about
$4\%$ ($9\%$) at 1\,TeV (2\,TeV). Following the negative vetoed NNLO
QCD corrections, the factorised higher-order terms increase the
$\prNNLOQCDpnNLOEWpMIX$ prediction by about $3$--$4\%$ at $1$--$2$\,TeV, change sign at
about $3.5$\,TeV and reduce it by about $10\%$ at 6\,TeV. 
In the $p_{\rT,Z_1}$ distribution,
 the veto removes the large QCD
corrections, and the distribution behaves similarly to $p_{\rT,Z_2}$: the NNLO
EW corrections increase the $\prNNLOQCDpNLOEWpMIX$ prediction by about $20\%$ ($70\%$) at
1\,TeV (2\,TeV), and the factorised
higher-order terms increase the $\prNNLOQCDpnNLOEWpMIX$ prediction by a further
$10\%$ ($15$--$20\%$). In the $p_{\rT,Z_2}$ distribution, the veto has little effect. Subject to the jet veto,
all considered distributions are dominated by hard-$ZZ$ configurations,
and the additional factorised higher-order terms should be included in the nominal prediction.\\

Reference cross sections, including predictions at different perturbative orders, are summarised in Appendix~\ref{sec:fiducial_xs} for the inclusive selection and for the requirements
\mbox{$m_{ZZ}>2$\,TeV}, \mbox{$p_{\rT,Z_1}>1$\,TeV}, and \mbox{$p_{\rT,Z_2}>1$\,TeV}, both
without and with the dynamic jet veto.

\section{Conclusions}\label{sec:conclusions}

In this paper, we have presented the first combination of NNLO QCD, explicit NNLO
mixed QCD--EW, and NNLO EW corrections for on-shell $ZZ$ production at
the LHC. The mixed corrections of $\ord(\as\alpha)$ have been computed for the
first time for a diboson process. Real-emission and real--virtual contributions
are included exactly, while the double-virtual mixed QCD--EW corrections are computed
in the EW Sudakov approximation with \OpenLoops up to N3LL, noting that LL and NLL terms
cancel exactly in the IR-regularised hard-virtual two-loop coefficient.
The NNLO EW corrections are included through the virtual EW Sudakov approximation up to NLL.
Our calculation has been carried out within the \MatrixOpenLoops framework, based
on the $q_T$-subtraction formalism, and can be extended to other on-shell  and
off-shell diboson processes.

The explicit mixed corrections allow for a direct test of the factorisation of
QCD and EW corrections in the high-energy tails. For observables dominated by
hard-$ZZ$ production, such as $p_{\rT,Z_2}$, the factorised
approximation reproduces the exact mixed corrections closely, which supports the
use of multiplicative combinations in these regions, while for $m_{ZZ}$ it overestimates them by up to a few percent.
In contrast, for the
inclusive $p_{\rT,Z_1}$ distribution, which is dominated by hard-$Zj$
configurations with giant QCD $K$-factors, factorisation fails, and the exact
mixed corrections are smaller than the factorised estimate.
Applying a jet veto removes the hard-$Zj$ configurations and restores factorisation also for $p_{\rT,Z_1}$ and $m_{ZZ}$.
We have constructed an uncertainty estimate of the Sudakov approximation to estimate the size
of the terms not included in our computation of the $\ord(\as\alpha)$ corrections.
This uncertainty is typically smaller than or at the level of scale uncertainties.
We observe that the mixed corrections are also required for a reliable scale
uncertainty estimate: in the tail of the $p_{\rT,Z_2}$ distribution, they compensate the LO-like $\muf$
dependence of the NLO EW corrections and reduce the scale band of the
$\prNNLOQCDpNLOEW$ prediction by a factor of four
to six.

Including the NNLO EW corrections and factorised $\ord(\as^2\alpha)$,
$\ord(\as\alpha^2)$, and $\ord(\as^2\alpha^2)$ terms, 
the resulting predictions
lie about $15\%$ below the prediction with exact mixed corrections at \mbox{$m_{ZZ}=2$\,TeV},
and the difference grows further in the tail, where it exceeds the scale uncertainties. 
Since the factorised approximation already overestimates the exact mixed corrections
in the inclusive $m_{ZZ}$ distribution, the factorised higher-order terms should here be
regarded as an  estimate of the associated uncertainty.
For $p_{\rT,Z_2}$ and, with the considered dynamic jet veto also for $p_{\rT,Z_1}$,
the NLO EW corrections approach $-100\%$, and the NNLO EW corrections become
comparable to the prediction with exact mixed corrections at about 2\,TeV, which
signals the breakdown of the fixed-order expansion and the need for a resummation of EW Sudakov logarithms.
For these
and, more generally, for all observables dominated by hard-$ZZ$ configurations,
such as the distributions subject to the jet veto, the factorised approximation
reproduces the exact mixed corrections closely. As long as the fixed-order expansion
of the EW corrections remains reliable, the factorised higher-order terms should
therefore be included in the nominal prediction.
For the inclusive
$m_{ZZ}$ and $p_{\rT,Z_1}$ distributions,
where factorisation fails already at $\ord(\as\alpha)$, the factorised higher-order terms beyond
NNLO  should be regarded as an uncertainty estimate rather than an improved prediction. 

Future work should extend to full-NNLO predictions for other diboson production channels,
including off-shell leptonic decays and the combination with the
resummation of EW Sudakov logarithms.

\paragraph{Acknowledgments.}
We would like to thank Massimiliano Grazzini and Stefano Pozzorini for valuable discussions,
and Andrea Banfi for comments on the manuscript.
L.~M.'s work is supported by grant PID2024-161668NB-I00, funded by MICIU/AEI/10.13039/501100011033 and ERDF, EU.
J.~L. is supported by the Science and Technology Facilities Council (STFC)
under the Consolidated Grants ST/T00102X/1 and ST/C004242/1 (UKRI4242).
The work of L.~B. was funded by the European Union (ERC, grant agreement No.~101044599).
Views and opinions expressed are, however, those of the authors only and do not necessarily reflect
those of the European Union or the European Research Council Executive Agency.
The authors acknowledge support from the European Union (EU) COST Action COMETA CA22130.

We further acknowledge the use of the AI coding assistant Claude Code (Anthropic),
powered by Claude Opus~5.5, to help validate the logarithmic approximation of two-loop mixed QCD--EW amplitudes
against literature results as described in Sec. \ref{sec:mixed}, and to review and revise the text of this paper.
All AI-assisted contributions were checked by the authors, who take full responsibility for the content of this paper.
%%%%%%%%%%%%%%%%%%%%%%%%%%%%%%%%%%%%%%%%%%%%%%%%%%%%%%%%%%%%%%%%%%%%%%%%%%%%%%%%%%%%%%%%%%%%%%%%%%%%%%%%%%%%%%%%%%%%%%%%%%%%%%%%%%%%%%%%%%%%%%%%%%%%%%%%%%%%%%%%%%%%%%%%%%%%%%%%%%%%%%%%%%%%%%%%%%%%%%%%%%%%%%%%%%%%%%%%%%%%%%%%%%%%%%%%%%%%%%%%%%%%%%%%%%%%%%%%%%%%%%%%%%%%%%%%%%%%%%%%%%%%%%%%%%%%%%%%%%%%%%%%%%%%%%%%%%%%%%%%%%%%%%%%%%%%%%%%%%%%%%%%%%%%%%%%%%%%%%%%%%%%%%%%%%%%%%%%%%%%%%%%%%%%%%%%%%%%%%%%%%%%%%%%%%%%%%%%%%%%%%%%%%%%%%%%%%%%%%%%%%%%%%%%%%%%%%%%%%%%%%%%%%%%%%%%%%%%%%%%%%%%%%%%%%%%%%%%%%%%%%%%%%%%%%%%%%%%%%%%%%%%%%%%%%%%%%%%%%%%

%\newpage
\appendix

%%%%%%%%%%%%%%%%%%%%%%%%%%%%%%%%%%%%%%%%%%%%%%%%%%%%%%%%%%%%%
\section{Fiducial cross sections}\label{sec:fiducial_xs}
%%%%%%%%%%%%%%%%%%%%%%%%%%%%%%%%%%%%%%%%%%%%%%%%%%%%%%%%%%%%%

In Tables~\ref{tab:xs_incl} and~\ref{tab:xs_veto}, we report integrated cross sections in the
fiducial region \mbox{$|\eta_Z|<3$}, and with the additional cuts \mbox{$p_{\rT,Z_1}>1$\,TeV},
\mbox{$p_{\rT,Z_2}>1$\,TeV} and \mbox{$m_{ZZ}>2$\,TeV}, which probe the tails of the distributions
discussed in Sec.~\ref{sec:pheno}, without and with the jet veto of Eq.~\eqref{eq:jetveto}.
The upper part of each table lists absolute cross sections, the lower part the corresponding relative corrections.

\begin{table}[tb]
\centering
\small
\renewcommand{\arraystretch}{1.5}
\resizebox{\textwidth}{!}{\begin{tabular}{l|l|l|l|l}
$|\eta_Z|<3$ & inclusive & $p_{\rT,Z_1}>1$\,TeV & $p_{\rT,Z_2}>1$\,TeV & $m_{ZZ}>2$\,TeV \\
\hline\hline
$\sigma_{\prLO}$ [fb] & $\phantom{0}6975.00(7)^{+4.4\%}_{-5.4\%}$ & $0.103041(8)^{+11.4\%}_{-9.7\%}$ & $0.103041(8)^{+11.4\%}_{-9.7\%}$ & $0.83063(3)^{+11.5\%}_{-9.7\%}$ \\
$\sigma_{\prNLOEW}$ [fb] & $\phantom{0}6651.14(7)^{+4.5\%}_{-5.5\%}$ & $0.04460(2)^{+10.7\%}_{-9.1\%}$ & $0.04209(2)^{+10.9\%}_{-9.2\%}$ & $0.56369(5)^{+11.3\%}_{-9.5\%}$ \\
$\sigma_{\prnNLOEW}$ [fb] & $\phantom{0}6634.59(7)^{+4.5\%}_{-5.5\%}$ & $0.06257(2)^{+10.9\%}_{-9.3\%}$ & $0.06005(2)^{+11.0\%}_{-9.3\%}$ & $0.50879(5)^{+11.2\%}_{-9.4\%}$ \\
$\sigma_{\prNLOQCD}$ [fb] & $\phantom{0}9153.5(1)^{+2.6\%}_{-2.1\%}$ & $0.40806(3)^{+18.4\%}_{-14.1\%}$ & $0.11649(1)^{+2.4\%}_{-3.1\%}$ & $1.08202(4)^{+5.7\%}_{-5.3\%}$ \\
$\sigma_{\prNNLOQCD}$ [fb] & $10575(4)^{+3.1\%}_{-2.6\%}$ & $0.5468(4)^{+7.3\%}_{-7.9\%}$ & $0.1220(5)^{+1.5\%}_{-1.7\%}$ & $1.386(2)^{+7.9\%}_{-6.4\%}$ \\
$\sigma_{\prNNLOQCDpNLOEW}$ [fb] & $10251(4)^{+3.3\%}_{-2.6\%}$ & $0.4883(4)^{+6.8\%}_{-7.6\%}$ & $0.0611(5)^{+8.3\%}_{-9.9\%}$ & $1.119(2)^{+7.0\%}_{-5.5\%}$ \\
$\sigma_{\prNNLOQCDtNLOEWqq}$ [fb] & $10123(4)^{+3.1\%}_{-2.6\%}$ & $0.2339(2)^{+7.0\%}_{-7.5\%}$ & $0.0511(2)^{+2.0\%}_{-1.8\%}$ & $0.944(1)^{+7.9\%}_{-6.3\%}$ \\
$\sigma_{\prNNLOQCDpNLOEWpMIX}$ [fb] & $10217(4)^{+3.1\%}_{-2.6\%}\pm 1.1\%$ & $0.3800(5)^{+3.8\%}_{-5.8\%}\pm 0.5\%$ & $0.0542(5)^{+0.6\%}_{-0.7\%}\pm 3.5\%$ & $1.076(2)^{+9.1\%}_{-7.0\%}\pm 1.9\%$ \\
$\sigma_{\prNNLOQCDpNLOEWpMIXfac}$ [fb] & $10150(4)^{+3.1\%}_{-2.6\%}$ & $0.3126(4)^{+2.8\%}_{-2.9\%}$ & $0.0531(5)^{+0.9\%}_{-1.0\%}$ & $1.038(2)^{+8.6\%}_{-6.6\%}$ \\
$\sigma_{\prNNLOQCDpNLOEWpMIXpMIXfac}$ [fb] & $10190(4)^{+3.2\%}_{-2.7\%}\pm 1.1\%$ & $0.3013(3)^{+11.2\%}_{-10.1\%}\pm 0.6\%$ & $0.0522(2)^{+2.6\%}_{-2.2\%}\pm 3.6\%$ & $0.981(1)^{+8.5\%}_{-6.7\%}\pm 2.1\%$ \\
$\sigma_{\prNNLOQCDpnNLOEWpMIX}$ [fb] & $10200(4)^{+3.1\%}_{-2.6\%}\pm 1.1\%$ & $0.3980(5)^{+3.9\%}_{-6.0\%}\pm 0.5\%$ & $0.0722(5)^{+3.3\%}_{-2.3\%}\pm 2.6\%$ & $1.021(2)^{+8.9\%}_{-6.8\%}\pm 2.0\%$ \\
$\sigma_{\prNNLOQCDonNLOEW}$ [fb] & $10168(4)^{+3.2\%}_{-2.7\%}\pm 1.1\%$ & $0.3725(3)^{+12.5\%}_{-10.9\%}\pm 0.5\%$ & $0.0725(2)^{+2.5\%}_{-2.5\%}\pm 2.6\%$ & $0.910(1)^{+8.7\%}_{-6.8\%}\pm 2.3\%$ \\
$\sigma_{\prNNLOQCDonNLOEWpMIXfac}$ [fb] & $10167(4)^{+3.2\%}_{-2.7\%}\pm 1.1\%$ & $0.3963(3)^{+10.2\%}_{-9.5\%}\pm 0.5\%$ & $0.0731(3)^{+2.1\%}_{-2.0\%}\pm 2.6\%$ & $0.890(1)^{+8.5\%}_{-6.7\%}\pm 2.3\%$ \\
\hline
$\frac{\sigma_{\prNLOEW}}{\sigma_{\prLO}}-1$ & $\phantom{0}\mathord{-}4.6\%$ & $\phantom{0}\mathord{-}56.7\%$ & $-59.2\%$ & $-32.1\%$ \\
$\frac{\sigma_{\prnNLOEW}}{\sigma_{\prNLOEW}}-1$ & $\phantom{0}\mathord{-}0.25\%$ & $\phantom{0}\mathord{+}40.3\%$ & $+42.7\%$ & $\phantom{0}\mathord{-}9.7\%$ \\
$\frac{\sigma_{\prNLOQCD}}{\sigma_{\prLO}}-1$ & $+31.2\%$ & $+296.0\%$ & $+13.0\%$ & $+30.3\%$ \\
$\frac{\sigma_{\prNNLOQCD}}{\sigma_{\prNLOQCD}}-1$ & $+15.5\%$ & $\phantom{0}\mathord{+}34.0\%$ & $\phantom{0}\mathord{+}4.8\%$ & $+28.1\%$ \\
$\frac{\sigma_{\prNNLOQCDpNLOEW}}{\sigma_{\prNNLOQCD}}-1$ & $\phantom{0}\mathord{-}3.1\%$ & $\phantom{0}\mathord{-}10.7\%$ & $-49.9\%$ & $-19.3\%$ \\
$\frac{\sigma_{\prNNLOQCDtNLOEWqq}}{\sigma_{\prNNLOQCD}}-1$ & $\phantom{0}\mathord{-}4.3\%$ & $\phantom{0}\mathord{-}57.2\%$ & $-58.1\%$ & $-31.9\%$ \\
$\frac{\sigma_{\prNNLOQCDpNLOEWpMIX}}{\sigma_{\prNNLOQCD}}-1$ & $\phantom{0}\mathord{-}3.4\%$ & $\phantom{0}\mathord{-}30.5\%$ & $-55.6\%$ & $-22.4\%$ \\
$\frac{\sigma_{\prNNLOQCDpNLOEWpMIXfac}}{\sigma_{\prNNLOQCD}}-1$ & $\phantom{0}\mathord{-}4.0\%$ & $\phantom{0}\mathord{-}42.8\%$ & $-56.5\%$ & $-25.1\%$ \\
$\frac{\sigma_{\prNNLOQCDpNLOEWpMIXpMIXfac}}{\sigma_{\prNNLOQCD}}-1$ & $\phantom{0}\mathord{-}3.6\%$ & $\phantom{0}\mathord{-}44.9\%$ & $-57.2\%$ & $-29.2\%$ \\
$\frac{\sigma_{\prNNLOQCDpnNLOEWpMIX}}{\sigma_{\prNNLOQCD}}-1$ & $\phantom{0}\mathord{-}3.5\%$ & $\phantom{0}\mathord{-}27.2\%$ & $-40.9\%$ & $-26.3\%$ \\
$\frac{\sigma_{\prNNLOQCDonNLOEW}}{\sigma_{\prNNLOQCD}}-1$ & $\phantom{0}\mathord{-}3.8\%$ & $\phantom{0}\mathord{-}31.9\%$ & $-40.6\%$ & $-34.4\%$ \\
$\frac{\sigma_{\prNNLOQCDonNLOEWpMIXfac}}{\sigma_{\prNNLOQCD}}-1$ & $\phantom{0}\mathord{-}3.9\%$ & $\phantom{0}\mathord{-}27.5\%$ & $-40.1\%$ & $-35.8\%$ \\
\end{tabular}}
\caption{Integrated cross sections for on-shell $pp\to ZZ$ production at
  $\sqrt s=13$\,TeV, evaluated in the fiducial region defined by
  $|\eta_Z|<3$, both inclusively
  and with the additional cuts $p_{\rT,Z_1}>1$\,TeV, $p_{\rT,Z_2}>1$\,TeV and $m_{ZZ}>2$\,TeV.
  The  predictions
  are defined in Sec.~\ref{sec:nnlo_comb}. The upper part of the table reports absolute cross sections,
  the lower part relative corrections. The quoted superscript and subscript uncertainties
  correspond to seven-point scale variations.
  For cross sections including full NNLO MIX corrections, the additional symmetric uncertainty accounts for the uncertainty associated with applying the Sudakov approximation in
  the two-loop virtual mixed contributions.
  }
\label{tab:xs_incl}
\end{table}

\begin{table}[tbh]
\centering
\small
\renewcommand{\arraystretch}{1.5}
\resizebox{\textwidth}{!}{\begin{tabular}{l|l|l|l|l}
$|\eta_Z|<3$ + jet veto Eq. \eqref{eq:jetveto} & inclusive & $p_{\rT,Z_1}>1$\,TeV & $p_{\rT,Z_2}>1$\,TeV & $m_{ZZ}>2$\,TeV \\
\hline\hline
$\sigma_{\prLO}$ [fb] & $6975.00(7)^{+4.4\%}_{-5.4\%}$ & $0.103041(8)^{+11.4\%}_{-9.7\%}$ & $0.103041(8)^{+11.4\%}_{-9.7\%}$ & $0.83063(3)^{+11.5\%}_{-9.7\%}$ \\
$\sigma_{\prNLOEW}$ [fb] & $6633.45(7)^{+4.5\%}_{-5.5\%}$ & $0.04263(2)^{+10.8\%}_{-9.2\%}$ & $0.04207(2)^{+10.9\%}_{-9.2\%}$ & $0.56165(5)^{+11.3\%}_{-9.5\%}$ \\
$\sigma_{\prnNLOEW}$ [fb] & $6616.90(7)^{+4.5\%}_{-5.5\%}$ & $0.06059(2)^{+11.0\%}_{-9.3\%}$ & $0.06003(2)^{+11.0\%}_{-9.3\%}$ & $0.50675(5)^{+11.2\%}_{-9.4\%}$ \\
$\sigma_{\prNLOQCD}$ [fb] & $6222.8(1)^{+2.7\%}_{-2.2\%}$ & $0.15840(2)^{+7.5\%}_{-6.7\%}$ & $0.11476(1)^{+2.0\%}_{-2.9\%}$ & $0.90132(4)^{+1.7\%}_{-2.6\%}$ \\
$\sigma_{\prNNLOQCD}$ [fb] & $5069(4)^{+4.2\%}_{-5.4\%}$ & $0.1603(3)^{+0.3\%}_{-1.3\%}$ & $0.1171(5)^{+0.6\%}_{-1.0\%}$ & $0.852(2)^{+1.0\%}_{-2.3\%}$ \\
$\sigma_{\prNNLOQCDpNLOEW}$ [fb] & $4728(4)^{+4.5\%}_{-5.8\%}$ & $0.0999(3)^{+5.5\%}_{-7.8\%}$ & $0.0561(5)^{+9.8\%}_{-11.7\%}$ & $0.583(2)^{+6.1\%}_{-8.9\%}$ \\
$\sigma_{\prNNLOQCDtNLOEWqq}$ [fb] & $4862(4)^{+4.0\%}_{-5.1\%}$ & $0.0675(1)^{+0.4\%}_{-1.2\%}$ & $0.0491(2)^{+1.2\%}_{-1.2\%}$ & $0.579(1)^{+1.0\%}_{-2.3\%}$ \\
$\sigma_{\prNNLOQCDpNLOEWpMIX}$ [fb] & $4791(4)^{+4.3\%}_{-5.5\%}\pm 2.4\%$ & $0.0723(3)^{+4.9\%}_{-9.2\%}\pm 2.6\%$ & $0.0498(5)^{+1.6\%}_{-1.5\%}\pm 3.8\%$ & $0.571(2)^{+2.7\%}_{-4.0\%}\pm 3.6\%$ \\
$\sigma_{\prNNLOQCDpNLOEWpMIXfac}$ [fb] & $4765(4)^{+4.4\%}_{-5.6\%}$ & $0.0674(3)^{+6.7\%}_{-11.8\%}$ & $0.0492(5)^{+2.0\%}_{-1.8\%}$ & $0.560(2)^{+3.1\%}_{-4.6\%}$ \\
$\sigma_{\prNNLOQCDpNLOEWpMIXpMIXfac}$ [fb] & $4888(4)^{+3.9\%}_{-5.0\%}\pm 2.4\%$ & $0.0724(2)^{+1.6\%}_{-2.5\%}\pm 2.6\%$ & $0.0497(2)^{+1.6\%}_{-1.5\%}\pm 3.8\%$ & $0.590(1)^{+0.7\%}_{-1.8\%}\pm 3.5\%$ \\
$\sigma_{\prNNLOQCDpnNLOEWpMIX}$ [fb] & $4774(4)^{+4.3\%}_{-5.5\%}\pm 2.4\%$ & $0.0903(3)^{+2.0\%}_{-5.1\%}\pm 2.1\%$ & $0.0678(5)^{+2.1\%}_{-1.6\%}\pm 2.8\%$ & $0.516(2)^{+4.1\%}_{-5.8\%}\pm 4.0\%$ \\
$\sigma_{\prNNLOQCDonNLOEW}$ [fb] & $4874(4)^{+3.9\%}_{-5.0\%}\pm 2.4\%$ & $0.1001(2)^{+3.2\%}_{-3.6\%}\pm 1.9\%$ & $0.0697(2)^{+1.7\%}_{-1.9\%}\pm 2.7\%$ & $0.530(1)^{+1.2\%}_{-2.3\%}\pm 3.9\%$ \\
$\sigma_{\prNNLOQCDonNLOEWpMIXfac}$ [fb] & $4878(4)^{+3.9\%}_{-5.0\%}\pm 2.4\%$ & $0.1000(2)^{+0.9\%}_{-2.0\%}\pm 1.9\%$ & $0.0697(3)^{+1.1\%}_{-1.2\%}\pm 2.7\%$ & $0.534(1)^{+0.7\%}_{-1.8\%}\pm 3.9\%$ \\
\hline
$\frac{\sigma_{\prNLOEW}}{\sigma_{\prLO}}-1$ & $\phantom{0}\mathord{-}4.9\%$ & $-58.6\%$ & $-59.2\%$ & $-32.4\%$ \\
$\frac{\sigma_{\prnNLOEW}}{\sigma_{\prNLOEW}}-1$ & $\phantom{0}\mathord{-}0.25\%$ & $+42.1\%$ & $+42.7\%$ & $\phantom{0}\mathord{-}9.8\%$ \\
$\frac{\sigma_{\prNLOQCD}}{\sigma_{\prLO}}-1$ & $-10.8\%$ & $+53.7\%$ & $+11.4\%$ & $\phantom{0}\mathord{+}8.5\%$ \\
$\frac{\sigma_{\prNNLOQCD}}{\sigma_{\prNLOQCD}}-1$ & $-18.5\%$ & $\phantom{0}\mathord{+}1.2\%$ & $\phantom{0}\mathord{+}2.0\%$ & $\phantom{0}\mathord{-}5.5\%$ \\
$\frac{\sigma_{\prNNLOQCDpNLOEW}}{\sigma_{\prNNLOQCD}}-1$ & $\phantom{0}\mathord{-}6.7\%$ & $-37.7\%$ & $-52.1\%$ & $-31.6\%$ \\
$\frac{\sigma_{\prNNLOQCDtNLOEWqq}}{\sigma_{\prNNLOQCD}}-1$ & $\phantom{0}\mathord{-}4.1\%$ & $-57.9\%$ & $-58.1\%$ & $-32.0\%$ \\
$\frac{\sigma_{\prNNLOQCDpNLOEWpMIX}}{\sigma_{\prNNLOQCD}}-1$ & $\phantom{0}\mathord{-}5.5\%$ & $-54.9\%$ & $-57.5\%$ & $-33.0\%$ \\
$\frac{\sigma_{\prNNLOQCDpNLOEWpMIXfac}}{\sigma_{\prNNLOQCD}}-1$ & $\phantom{0}\mathord{-}6.0\%$ & $-58.0\%$ & $-58.0\%$ & $-34.3\%$ \\
$\frac{\sigma_{\prNNLOQCDpNLOEWpMIXpMIXfac}}{\sigma_{\prNNLOQCD}}-1$ & $\phantom{0}\mathord{-}3.6\%$ & $-54.8\%$ & $-57.6\%$ & $-30.7\%$ \\
$\frac{\sigma_{\prNNLOQCDpnNLOEWpMIX}}{\sigma_{\prNNLOQCD}}-1$ & $\phantom{0}\mathord{-}5.8\%$ & $-43.7\%$ & $-42.1\%$ & $-39.5\%$ \\
$\frac{\sigma_{\prNNLOQCDonNLOEW}}{\sigma_{\prNNLOQCD}}-1$ & $\phantom{0}\mathord{-}3.9\%$ & $-37.6\%$ & $-40.5\%$ & $-37.7\%$ \\
$\frac{\sigma_{\prNNLOQCDonNLOEWpMIXfac}}{\sigma_{\prNNLOQCD}}-1$ & $\phantom{0}\mathord{-}3.8\%$ & $-37.6\%$ & $-40.4\%$ & $-37.3\%$ \\
\end{tabular}}
\caption{As in Table~\ref{tab:xs_incl}, but applying the jet veto defined in Eq.~\eqref{eq:jetveto}.
}
\label{tab:xs_veto}
\end{table}

\FloatBarrier

\newpage
\bibliography{biblio}

@article{Denner:2000jv,
    author = "Denner, Ansgar and Pozzorini, Stefano",
    title = "{One loop leading logarithms in electroweak radiative corrections. 1. Results}",
    eprint = "hep-ph/0010201",
    archivePrefix = "arXiv",
    reportNumber = "PSI-PR-00-15, ZU-TH-17-00",
    doi = "10.1007/s100520100551",
    journal = "Eur. Phys. J. C",
    volume = "18",
    pages = "461--480",
    year = "2001"
}

@article{Denner:2001gw,
    author = "Denner, Ansgar and Pozzorini, Stefano",
    title = "{One loop leading logarithms in electroweak radiative corrections. 2. Factorization of collinear singularities}",
    eprint = "hep-ph/0104127",
    archivePrefix = "arXiv",
    reportNumber = "PSI-PR-01-06, ZU-TH-13-01",
    doi = "10.1007/s100520100721",
    journal = "Eur. Phys. J. C",
    volume = "21",
    pages = "63--79",
    year = "2001"
}

@mastersthesis{Pozzorini:2001rs,
    author = "Pozzorini, Stefano",
    title = "{Electroweak radiative corrections at high-energies}",
    eprint = "hep-ph/0201077",
    archivePrefix = "arXiv",
    reportNumber = "ZU-TH-1-02",
    school = "Zurich U.",
    type = "Other thesis",
    year = "2001"
}

@article{Lindert:2023fcu,
    author = "Lindert, Jonas M. and Mai, Lorenzo",
    title = "{Logarithmic EW corrections at one-loop}",
    eprint = "2312.07927",
    archivePrefix = "arXiv",
    primaryClass = "hep-ph",
    doi = "10.1140/epjc/s10052-024-13430-0",
    journal = "Eur. Phys. J. C",
    volume = "84",
    number = "10",
    pages = "1084",
    year = "2024"
}

@article{Lindert:2026ief,
    author = "Lindert, J. M. and Mai, L.",
    title = "{Logarithmic EW corrections at two-loop}",
    eprint = "2604.14320",
    archivePrefix = "arXiv",
    primaryClass = "hep-ph",
    doi = "10.1140/epjc/s10052-026-16141-w",
    journal = "Eur. Phys. J. C",
    volume = "86",
    number = "7",
    pages = "905",
    year = "2026"
}

@article{Fadin:1999bq,
    author = "Fadin, Victor S. and Lipatov, L. N. and Martin, Alan D. and Melles, M.",
    title = "{Resummation of double logarithms in electroweak high-energy processes}",
    eprint = "hep-ph/9910338",
    archivePrefix = "arXiv",
    reportNumber = "DTP-99-94, PSI-PR-99-24",
    doi = "10.1103/PhysRevD.61.094002",
    journal = "Phys. Rev. D",
    volume = "61",
    pages = "094002",
    year = "2000"
}

@article{Melles:2000gw,
    author = "Melles, Michael",
    title = "{Subleading Sudakov logarithms in electroweak high-energy processes to all orders}",
    eprint = "hep-ph/0004056",
    archivePrefix = "arXiv",
    reportNumber = "PSI-PR-00-07",
    doi = "10.1103/PhysRevD.63.034003",
    journal = "Phys. Rev. D",
    volume = "63",
    pages = "034003",
    year = "2001"
}

@article{Melles:2001dh,
    author = "Melles, Michael",
    title = "{Resummation of angular dependent corrections in spontaneously broken gauge theories}",
    eprint = "hep-ph/0108221",
    archivePrefix = "arXiv",
    reportNumber = "PSI-PR-01-11",
    doi = "10.1007/s100520200942",
    journal = "Eur. Phys. J. C",
    volume = "24",
    pages = "193--204",
    year = "2002"
}

@article{Kuhn:1999nn,
    author = "Kuhn, Johann H. and Penin, A. A. and Smirnov, Vladimir A.",
    title = "{Summing up subleading Sudakov logarithms}",
    eprint = "hep-ph/9912503",
    archivePrefix = "arXiv",
    reportNumber = "TTP-99-54, DESY-00-008",
    doi = "10.1007/s100520000462",
    journal = "Eur. Phys. J. C",
    volume = "17",
    pages = "97--105",
    year = "2000"
}

@article{Chiu:2007dg,
    author = "Chiu, Jui-yu and Golf, Frank and Kelley, Randall and Manohar, Aneesh V.",
    title = "{Electroweak Corrections in High Energy Processes using Effective Field Theory}",
    eprint = "0712.0396",
    archivePrefix = "arXiv",
    primaryClass = "hep-ph",
    doi = "10.1103/PhysRevD.77.053004",
    journal = "Phys. Rev. D",
    volume = "77",
    pages = "053004",
    year = "2008"
}

@article{Denner:2024yut,
    author = "Denner, Ansgar and Rode, Stefan",
    title = "{Automated resummation of electroweak Sudakov logarithms in diboson production at future colliders}",
    eprint = "2402.10503",
    archivePrefix = "arXiv",
    primaryClass = "hep-ph",
    doi = "10.1140/epjc/s10052-024-12879-3",
    journal = "Eur. Phys. J. C",
    volume = "84",
    number = "5",
    pages = "542",
    year = "2024"
}

@article{Denner:2003wi,
    author = "Denner, Ansgar and Melles, M. and Pozzorini, S.",
    title = "{Two loop electroweak angular dependent logarithms at high-energies}",
    eprint = "hep-ph/0301241",
    archivePrefix = "arXiv",
    reportNumber = "PSI-PR-03-01, TTP-03-03",
    doi = "10.1016/S0550-3213(03)00307-9",
    journal = "Nucl. Phys. B",
    volume = "662",
    pages = "299--333",
    year = "2003"
}

@article{Denner:2006jr,
    author = "Denner, Ansgar and Jantzen, B. and Pozzorini, S.",
    title = "{Two-loop electroweak next-to-leading logarithmic corrections to massless fermionic processes}",
    eprint = "hep-ph/0608326",
    archivePrefix = "arXiv",
    reportNumber = "PSI-PR-06-10, MPP-2006-109",
    doi = "10.1016/j.nuclphysb.2006.10.014",
    journal = "Nucl. Phys. B",
    volume = "761",
    pages = "1--62",
    year = "2007"
}

@article{Denner:2008yn,
    author = "Denner, Ansgar and Jantzen, Bernd and Pozzorini, Stefano",
    title = "{Two-loop electroweak next-to-leading logarithms for processes involving heavy quarks}",
    eprint = "0809.0800",
    archivePrefix = "arXiv",
    primaryClass = "hep-ph",
    reportNumber = "PSI-PR-08-11, MPP-2008-89",
    doi = "10.1088/1126-6708/2008/11/062",
    journal = "JHEP",
    volume = "11",
    pages = "062",
    year = "2008"
}

@article{Buccioni:2019sur,
    author = {Buccioni, Federico and Lang, Jean-Nicolas and Lindert, Jonas M. and Maierh{\"o}fer, Philipp and Pozzorini, Stefano and Zhang, Hantian and Zoller, Max F.},
    title = "{OpenLoops 2}",
    eprint = "1907.13071",
    archivePrefix = "arXiv",
    primaryClass = "hep-ph",
    reportNumber = "IPPP/19/62, FR-PHENO-2019-12, PSI-PR-19-15, ZU-TH 37/19",
    doi = "10.1140/epjc/s10052-019-7306-2",
    journal = "Eur. Phys. J. C",
    volume = "79",
    number = "10",
    pages = "866",
    year = "2019"
}

@article{Catani:1996jh,
    author = "Catani, S. and Seymour, M. H.",
    title = "{The Dipole formalism for the calculation of QCD jet cross-sections at next-to-leading order}",
    eprint = "hep-ph/9602277",
    archivePrefix = "arXiv",
    reportNumber = "CERN-TH-96-28",
    doi = "10.1016/0370-2693(96)00425-X",
    journal = "Phys. Lett. B",
    volume = "378",
    pages = "287--301",
    year = "1996"
}

@article{Catani:1996vz,
    author = "Catani, S. and Seymour, M. H.",
    title = "{A General algorithm for calculating jet cross-sections in NLO QCD}",
    eprint = "hep-ph/9605323",
    archivePrefix = "arXiv",
    reportNumber = "CERN-TH-96-029, CERN-TH-96-29",
    doi = "10.1016/S0550-3213(96)00589-5",
    journal = "Nucl. Phys. B",
    volume = "485",
    pages = "291--419",
    year = "1997",
    note = "[Erratum: Nucl.Phys.B 510, 503--504 (1998)]"
}

@article{Catani:2002hc,
    author = "Catani, Stefano and Dittmaier, Stefan and Seymour, Michael H. and Trocsanyi, Zoltan",
    title = "{The Dipole formalism for next-to-leading order QCD calculations with massive partons}",
    eprint = "hep-ph/0201036",
    archivePrefix = "arXiv",
    reportNumber = "CERN-TH-2001-305, DESY-01-099",
    doi = "10.1016/S0550-3213(02)00098-6",
    journal = "Nucl. Phys. B",
    volume = "627",
    pages = "189--265",
    year = "2002"
}

@article{Dittmaier:1999mb,
    author = "Dittmaier, Stefan",
    title = "{A General approach to photon radiation off fermions}",
    eprint = "hep-ph/9904440",
    archivePrefix = "arXiv",
    reportNumber = "BI-TP-99-09",
    doi = "10.1016/S0550-3213(99)00563-5",
    journal = "Nucl. Phys. B",
    volume = "565",
    pages = "69--122",
    year = "2000"
}

@article{Dittmaier:2008md,
    author = "Dittmaier, Stefan and Kabelschacht, Alois and Kasprzik, Tobias",
    title = "{Polarized QED splittings of massive fermions and dipole subtraction for non-collinear-safe observables}",
    eprint = "0802.1405",
    archivePrefix = "arXiv",
    primaryClass = "hep-ph",
    reportNumber = "MPP-2008-4",
    doi = "10.1016/j.nuclphysb.2008.03.010",
    journal = "Nucl. Phys. B",
    volume = "800",
    pages = "146--189",
    year = "2008"
}

@article{Gehrmann:2010ry,
    author = "Gehrmann, T. and Greiner, N.",
    title = "{Photon Radiation with MadDipole}",
    eprint = "1011.0321",
    archivePrefix = "arXiv",
    primaryClass = "hep-ph",
    doi = "10.1007/JHEP12(2010)050",
    journal = "JHEP",
    volume = "12",
    pages = "050",
    year = "2010"
}

@article{Schonherr:2017qcj,
    author = {Sch\"onherr, Marek},
    title = "{An automated subtraction of NLO EW infrared divergences}",
    eprint = "1712.07975",
    archivePrefix = "arXiv",
    primaryClass = "hep-ph",
    reportNumber = "CERN-TH-17-281, CERN-TH-2017-281, MCNET-17-24",
    doi = "10.1140/epjc/s10052-018-5600-z",
    journal = "Eur. Phys. J. C",
    volume = "78",
    number = "2",
    pages = "119",
    year = "2018"
}

@article{Kallweit:2017khh,
    author = {Kallweit, S. and Lindert, J. M. and Pozzorini, S. and Sch{\"o}nherr, M.},
    title = "{NLO QCD+EW predictions for $2\ell2\nu$ diboson signatures at the LHC}",
    eprint = "1705.00598",
    archivePrefix = "arXiv",
    primaryClass = "hep-ph",
    reportNumber = "IPPP-17-32, MCNET-17-05, CERN-TH-2017-097, ZU-TH-09-17, MCNET--17--05",
    doi = "10.1007/JHEP11(2017)120",
    journal = "JHEP",
    volume = "11",
    pages = "120",
    year = "2017"
}

@article{Sirlin:1980nh,
    author = "Sirlin, A.",
    title = "{Radiative Corrections in the SU(2)-L x U(1) Theory: A Simple Renormalization Framework}",
    reportNumber = "PRINT-80-0267 (IAS,PRINCETON)",
    doi = "10.1103/PhysRevD.22.971",
    journal = "Phys. Rev. D",
    volume = "22",
    pages = "971--981",
    year = "1980"
}

@article{NNPDF:2024djq,
    author = "Ball, Richard D. and others",
    collaboration = "NNPDF",
    title = "{Photons in the proton: implications for the LHC}",
    eprint = "2401.08749",
    archivePrefix = "arXiv",
    primaryClass = "hep-ph",
    reportNumber = "TIF-UNIMI-2023-17, Edinburgh 2023/19, CERN-TH-2023-159",
    doi = "10.1140/epjc/s10052-024-12731-8",
    journal = "Eur. Phys. J. C",
    volume = "84",
    number = "5",
    pages = "540",
    year = "2024"
}

@article{Manohar:2016nzj,
    author = "Manohar, Aneesh and Nason, Paolo and Salam, Gavin P. and Zanderighi, Giulia",
    title = "{How bright is the proton? A precise determination of the photon parton distribution function}",
    eprint = "1607.04266",
    archivePrefix = "arXiv",
    primaryClass = "hep-ph",
    reportNumber = "CERN-TH-2016-155",
    doi = "10.1103/PhysRevLett.117.242002",
    journal = "Phys. Rev. Lett.",
    volume = "117",
    number = "24",
    pages = "242002",
    year = "2016"
}

@article{Chiu:2009mg,
    author = "Chiu, Jui-yu and Fuhrer, Andreas and Kelley, Randall and Manohar, Aneesh V.",
    title = "{Factorization Structure of Gauge Theory Amplitudes and Application to Hard Scattering Processes at the LHC}",
    eprint = "0909.0012",
    archivePrefix = "arXiv",
    primaryClass = "hep-ph",
    doi = "10.1103/PhysRevD.80.094013",
    journal = "Phys. Rev. D",
    volume = "80",
    pages = "094013",
    year = "2009"
}

@article{Kotikov:2007vr,
    author = "Kotikov, A. and K{\"u}hn, Johann H. and Veretin, O.",
    title = "{Two-Loop Formfactors in Theories with Mass Gap and Z-Boson Production}",
    eprint = "hep-ph/0703013",
    archivePrefix = "arXiv",
    reportNumber = "TTP07-05, SFB-CPP-07-07, DESY-07-024",
    doi = "10.1016/j.nuclphysb.2007.07.018",
    journal = "Nucl. Phys. B",
    volume = "788",
    pages = "47--62",
    year = "2008"
}

@article{Becher:2009cu,
    author = "Becher, Thomas and Neubert, Matthias",
    title = "{Infrared singularities of scattering amplitudes in perturbative QCD}",
    eprint = "0901.0722",
    archivePrefix = "arXiv",
    primaryClass = "hep-ph",
    reportNumber = "FERMILAB-PUB-09-002-T, MZ-TH-09-01",
    doi = "10.1103/PhysRevLett.102.162001",
    journal = "Phys. Rev. Lett.",
    volume = "102",
    pages = "162001",
    year = "2009",
    note = "[Erratum: Phys.Rev.Lett. 111, 199905 (2013)]"
}

@article{Catani:1998bh,
    author = "Catani, Stefano",
    title = "{The Singular behavior of QCD amplitudes at two loop order}",
    eprint = "hep-ph/9802439",
    archivePrefix = "arXiv",
    reportNumber = "CERN-TH-98-42, LPTHE-ORSAY-97-57",
    doi = "10.1016/S0370-2693(98)00332-3",
    journal = "Phys. Lett. B",
    volume = "427",
    pages = "161--171",
    year = "1998"
}

@article{deFlorian:2018wcj,
    author = "de Florian, Daniel and Der, Manuel and Fabre, Ignacio",
    title = "{QCD$\oplus$QED NNLO corrections to Drell Yan production}",
    eprint = "1805.12214",
    archivePrefix = "arXiv",
    primaryClass = "hep-ph",
    reportNumber = "ICAS 033/18, ICAS-033-18",
    doi = "10.1103/PhysRevD.98.094008",
    journal = "Phys. Rev. D",
    volume = "98",
    number = "9",
    pages = "094008",
    year = "2018"
}

@article{Buonocore:2019puv,
    author = "Buonocore, Luca and Grazzini, Massimiliano and Tramontano, Francesco",
    title = "{The $q_T$ subtraction method: electroweak corrections and power suppressed contributions}",
    eprint = "1911.10166",
    archivePrefix = "arXiv",
    primaryClass = "hep-ph",
    reportNumber = "ZU-TH 47/19",
    doi = "10.1140/epjc/s10052-020-7815-z",
    journal = "Eur. Phys. J. C",
    volume = "80",
    number = "3",
    pages = "254",
    year = "2020"
}

@article{Stadlbauer:2024jij,
    author = "Stadlbauer, Michael and Theil, Tobias",
    title = "{Infrared anomalous dimensions at three-loop in the SM from conserved currents}",
    eprint = "2409.15422",
    archivePrefix = "arXiv",
    primaryClass = "hep-ph",
    reportNumber = "TUM-HEP-1527/24",
    doi = "10.1007/JHEP01(2025)050",
    journal = "JHEP",
    volume = "01",
    pages = "050",
    year = "2025"
}

@article{Becher:2009qa,
    author = "Becher, Thomas and Neubert, Matthias",
    title = "{On the Structure of Infrared Singularities of Gauge-Theory Amplitudes}",
    eprint = "0903.1126",
    archivePrefix = "arXiv",
    primaryClass = "hep-ph",
    reportNumber = "FERMILAB-PUB-09-061-T, MZ-TH-09-05",
    doi = "10.1088/1126-6708/2009/06/081",
    journal = "JHEP",
    volume = "06",
    pages = "081",
    year = "2009",
    note = "[Erratum: JHEP 11, 024 (2013)]"
}

@article{OLmixednnlo,
    author = "Lindert, Jonas M. and Mai, Lorenzo",
    title = "{Logarithmic corrections at mixed two-loop QCD-EW}",
    journal = "In preparation"
}

@article{CMS:2017dzg,
    author = "Sirunyan, Albert M and others",
    collaboration = "CMS",
    title = "{Measurements of the $\mathrm {p}\mathrm {p}\rightarrow \mathrm{Z}\mathrm{Z}$ production cross section and the $\mathrm{Z}\rightarrow 4\ell $ branching fraction, and constraints on anomalous triple gauge couplings at $\sqrt{s} = 13\,\text {TeV} $}",
    eprint = "1709.08601",
    archivePrefix = "arXiv",
    primaryClass = "hep-ex",
    reportNumber = "CMS-SMP-16-017, CERN-EP-2017-219",
    doi = "10.1140/epjc/s10052-018-5567-9",
    journal = "Eur. Phys. J. C",
    volume = "78",
    pages = "165",
    year = "2018",
    note = "[Erratum: Eur.Phys.J.C 78, 515 (2018)]"
}

@article{ATLAS:2017bcd,
    author = "Aaboud, Morad and others",
    collaboration = "ATLAS",
    title = "{$ZZ \to \ell^{+}\ell^{-}\ell^{\prime +}\ell^{\prime -}$ cross-section measurements and search for anomalous triple gauge couplings in 13 TeV $pp$ collisions with the ATLAS detector}",
    eprint = "1709.07703",
    archivePrefix = "arXiv",
    primaryClass = "hep-ex",
    reportNumber = "CERN-EP-2017-163",
    doi = "10.1103/PhysRevD.97.032005",
    journal = "Phys. Rev. D",
    volume = "97",
    number = "3",
    pages = "032005",
    year = "2018"
}

@article{ATLAS:2019xhj,
    author = "Aaboud, Morad and others",
    collaboration = "ATLAS",
    title = "{Measurement of $ZZ$ production in the $\ell\ell\nu\nu$ final state with the ATLAS detector in $pp$ collisions at $\sqrt{s} = 13$ TeV}",
    eprint = "1905.07163",
    archivePrefix = "arXiv",
    primaryClass = "hep-ex",
    reportNumber = "CERN-EP-2019-066",
    doi = "10.1007/JHEP10(2019)127",
    journal = "JHEP",
    volume = "10",
    pages = "127",
    year = "2019"
}

@article{ATLAS:2019qet,
    author = "Aaboud, Morad and others",
    collaboration = "ATLAS",
    title = "{Measurement of the four-lepton invariant mass spectrum in 13 TeV proton-proton collisions with the ATLAS detector}",
    eprint = "1902.05892",
    archivePrefix = "arXiv",
    primaryClass = "hep-ex",
    reportNumber = "CERN-EP-2018-318",
    doi = "10.1007/JHEP04(2019)048",
    journal = "JHEP",
    volume = "04",
    pages = "048",
    year = "2019"
}

@article{CMS:2020gtj,
    author = "Sirunyan, Albert M and others",
    collaboration = "CMS",
    title = "{Measurements of ${\mathrm{p}} {\mathrm{p}} \rightarrow {\mathrm{Z}} {\mathrm{Z}} $ production cross sections and constraints on anomalous triple gauge couplings at $\sqrt{s} = 13\,\text {TeV} $}",
    eprint = "2009.01186",
    archivePrefix = "arXiv",
    primaryClass = "hep-ex",
    reportNumber = "CMS-SMP-19-001, CERN-EP-2020-145",
    doi = "10.1140/epjc/s10052-020-08817-8",
    journal = "Eur. Phys. J. C",
    volume = "81",
    number = "3",
    pages = "200",
    year = "2021"
}

@article{ATLAS:2018jym,
    author = "Aaboud, Morad and others",
    collaboration = "ATLAS",
    title = "{Constraints on off-shell Higgs boson production and the Higgs boson total width in $ZZ\to4\ell$ and $ZZ\to2\ell2\nu$ final states with the ATLAS detector}",
    eprint = "1808.01191",
    archivePrefix = "arXiv",
    primaryClass = "hep-ex",
    reportNumber = "CERN-EP-2018-178",
    doi = "10.1016/j.physletb.2018.09.048",
    journal = "Phys. Lett. B",
    volume = "786",
    pages = "223--244",
    year = "2018"
}

@article{CMS:2019ekd,
    author = "Sirunyan, Albert M and others",
    collaboration = "CMS",
    title = "{Measurements of the Higgs boson width and anomalous $HVV$ couplings from on-shell and off-shell production in the four-lepton final state}",
    eprint = "1901.00174",
    archivePrefix = "arXiv",
    primaryClass = "hep-ex",
    reportNumber = "CMS-HIG-18-002, CERN-EP-2018-329",
    doi = "10.1103/PhysRevD.99.112003",
    journal = "Phys. Rev. D",
    volume = "99",
    number = "11",
    pages = "112003",
    year = "2019"
}

@article{CMS:2022ley,
    author = "Tumasyan, Armen and others",
    collaboration = "CMS",
    title = "{Measurement of the Higgs boson width and evidence of its off-shell contributions to ZZ production}",
    eprint = "2202.06923",
    archivePrefix = "arXiv",
    primaryClass = "hep-ex",
    reportNumber = "CMS-HIG-21-013, CERN-EP-2021-272",
    doi = "10.1038/s41567-022-01682-0",
    journal = "Nature Phys.",
    volume = "18",
    number = "11",
    pages = "1329--1334",
    year = "2022"
}

@article{ATLAS:2023dnm,
    author = "Aad, Georges and others",
    collaboration = "ATLAS",
    title = "{Evidence of off-shell Higgs boson production from ZZ leptonic decay channels and constraints on its total width with the ATLAS detector}",
    eprint = "2304.01532",
    archivePrefix = "arXiv",
    primaryClass = "hep-ex",
    reportNumber = "CERN-EP-2023-023",
    doi = "10.1016/j.physletb.2024.138734",
    journal = "Phys. Lett. B",
    volume = "846",
    pages = "138223",
    year = "2023",
    note = "[Erratum: Phys.Lett.B 854, 138734 (2024), Erratum: Phys.Lett.B 865, 139449 (2025)]"
}

@article{Azzi:2019yne,
    author = "Azzi, P. and others",
    editor = "Dainese, Andrea and Mangano, Michelangelo and Meyer, Andreas B. and Nisati, Aleandro and Salam, Gavin and Vesterinen, Mika Anton",
    title = "{Report from Working Group 1}: {Standard Model Physics at the HL-LHC and HE-LHC}",
    eprint = "1902.04070",
    archivePrefix = "arXiv",
    primaryClass = "hep-ph",
    reportNumber = "CERN-LPCC-2018-03",
    doi = "10.23731/CYRM-2019-007.1",
    journal = "CERN Yellow Rep. Monogr.",
    volume = "7",
    pages = "1--220",
    year = "2019"
}

@article{Cascioli:2014yka,
    author = {Cascioli, F. and Gehrmann, T. and Grazzini, M. and Kallweit, S. and Maierh{\"o}fer, P. and von Manteuffel, A. and Pozzorini, S. and Rathlev, D. and Tancredi, L. and Weihs, E.},
    title = "{ZZ production at hadron colliders in NNLO QCD}",
    eprint = "1405.2219",
    archivePrefix = "arXiv",
    primaryClass = "hep-ph",
    reportNumber = "ZU-TH-19-14, MITP-14-033",
    doi = "10.1016/j.physletb.2014.06.056",
    journal = "Phys. Lett. B",
    volume = "735",
    pages = "311--313",
    year = "2014"
}

@article{Heinrich:2017bvg,
    author = "Heinrich, G. and Jahn, S. and Jones, S. P. and Kerner, M. and Pires, Joao",
    title = "{NNLO predictions for Z-boson pair production at the LHC}",
    eprint = "1710.06294",
    archivePrefix = "arXiv",
    primaryClass = "hep-ph",
    doi = "10.1007/JHEP03(2018)142",
    journal = "JHEP",
    volume = "03",
    pages = "142",
    year = "2018"
}

@article{Grazzini:2017mhc,
    author = "Grazzini, Massimiliano and Kallweit, Stefan and Wiesemann, Marius",
    title = "{Fully differential NNLO computations with MATRIX}",
    eprint = "1711.06631",
    archivePrefix = "arXiv",
    primaryClass = "hep-ph",
    reportNumber = "ZU-TH-30-17, CERN-TH-2017-232, ZU-TH 30/17",
    doi = "10.1140/epjc/s10052-018-5771-7",
    journal = "Eur. Phys. J. C",
    volume = "78",
    number = "7",
    pages = "537",
    year = "2018"
}

@article{Caola:2015psa,
    author = {Caola, Fabrizio and Melnikov, Kirill and R{\"o}ntsch, Raoul and Tancredi, Lorenzo},
    title = "{QCD corrections to ZZ production in gluon fusion at the LHC}",
    eprint = "1509.06734",
    archivePrefix = "arXiv",
    primaryClass = "hep-ph",
    reportNumber = "TTP15-035, CERN-PH-TH-2015-226, FERMILAB-PUB-15-398-T",
    doi = "10.1103/PhysRevD.92.094028",
    journal = "Phys. Rev. D",
    volume = "92",
    number = "9",
    pages = "094028",
    year = "2015"
}

@article{Bierweiler:2013dja,
    author = {Bierweiler, Anastasiya and Kasprzik, Tobias and K{\"u}hn, Johann H.},
    title = "{Vector-boson pair production at the LHC to $\mathcal{O}(\alpha^3)$ accuracy}",
    eprint = "1305.5402",
    archivePrefix = "arXiv",
    primaryClass = "hep-ph",
    doi = "10.1007/JHEP12(2013)071",
    journal = "JHEP",
    volume = "12",
    pages = "071",
    year = "2013"
}

@article{Baglio:2013toa,
    author = "Baglio, Julien and Ninh, Le Duc and Weber, Marcus M.",
    title = "{Massive gauge boson pair production at the LHC: a next-to-leading order story}",
    eprint = "1307.4331",
    archivePrefix = "arXiv",
    primaryClass = "hep-ph",
    reportNumber = "KA-TP-18-2013, SFB-CPP-13-47",
    doi = "10.1103/PhysRevD.94.099902",
    journal = "Phys. Rev. D",
    volume = "88",
    pages = "113005",
    year = "2013",
    note = "[Erratum: Phys.Rev.D 94, 099902 (2016)]"
}

@article{Accomando:2004de,
    author = "Accomando, E. and Denner, Ansgar and Kaiser, A.",
    title = "{Logarithmic electroweak corrections to gauge-boson pair production at the LHC}",
    eprint = "hep-ph/0409247",
    archivePrefix = "arXiv",
    reportNumber = "PSI-PR-04-08, ZU-TH-13-04, DFTT-19-04",
    doi = "10.1016/j.nuclphysb.2004.11.019",
    journal = "Nucl. Phys. B",
    volume = "706",
    pages = "325--371",
    year = "2005"
}

@article{Grazzini:2019jkl,
    author = "Grazzini, Massimiliano and Kallweit, S. and Lindert, Jonas M. and Pozzorini, Stefano and Wiesemann, Marius",
    title = "{NNLO QCD + NLO EW with Matrix+OpenLoops: precise predictions for vector-boson pair production}",
    eprint = "1912.00068",
    archivePrefix = "arXiv",
    primaryClass = "hep-ph",
    reportNumber = "MPP-2019-175, ZU-TH 49/19",
    doi = "10.1007/JHEP02(2020)087",
    journal = "JHEP",
    volume = "02",
    pages = "087",
    year = "2020"
}

@article{Rubin:2010xp,
    author = "Rubin, Mathieu and Salam, Gavin P. and Sapeta, Sebastian",
    title = "{Giant QCD K-factors beyond NLO}",
    eprint = "1006.2144",
    archivePrefix = "arXiv",
    primaryClass = "hep-ph",
    doi = "10.1007/JHEP09(2010)084",
    journal = "JHEP",
    volume = "09",
    pages = "084",
    year = "2010"
}

@article{Bonciani:2021zzf,
    author = "Bonciani, Roberto and Buonocore, Luca and Grazzini, Massimiliano and Kallweit, Stefan and Rana, Narayan and Tramontano, Francesco and Vicini, Alessandro",
    title = "{Mixed Strong-Electroweak Corrections to the Drell-Yan Process}",
    eprint = "2106.11953",
    archivePrefix = "arXiv",
    primaryClass = "hep-ph",
    doi = "10.1103/PhysRevLett.128.012002",
    journal = "Phys. Rev. Lett.",
    volume = "128",
    number = "1",
    pages = "012002",
    year = "2022"
}

@article{Buonocore:2021rxx,
    author = "Buonocore, Luca and Grazzini, Massimiliano and Kallweit, Stefan and Savoini, Chiara and Tramontano, Francesco",
    title = "{Mixed QCD-EW corrections to $\boldsymbol{pp\!\to\!\ell\nu_\ell\!+\!X}$ at the LHC}",
    eprint = "2102.12539",
    archivePrefix = "arXiv",
    primaryClass = "hep-ph",
    doi = "10.1103/PhysRevD.103.114012",
    journal = "Phys. Rev. D",
    volume = "103",
    pages = "114012",
    year = "2021"
}

@article{Armadillo:2022bgm,
    author = "Armadillo, Tommaso and Bonciani, Roberto and Devoto, Simone and Rana, Narayan and Vicini, Alessandro",
    title = "{Two-loop mixed QCD-EW corrections to neutral current Drell-Yan}",
    eprint = "2201.01754",
    archivePrefix = "arXiv",
    primaryClass = "hep-ph",
    reportNumber = "TIF-UNIMI-2022-1",
    doi = "10.1007/JHEP05(2022)072",
    journal = "JHEP",
    volume = "05",
    pages = "072",
    year = "2022"
}

@article{Buccioni:2022kgy,
    author = {Buccioni, Federico and Caola, Fabrizio and Chawdhry, Herschel A. and Devoto, Federica and Heller, Matthias and von Manteuffel, Andreas and Melnikov, Kirill and R{\"o}ntsch, Raoul and Signorile-Signorile, Chiara},
    title = "{Mixed QCD-electroweak corrections to dilepton production at the LHC in the high invariant mass region}",
    eprint = "2203.11237",
    archivePrefix = "arXiv",
    primaryClass = "hep-ph",
    reportNumber = "TIF-UNIMI-2022-5, TTP22-015, P3H-22-028, OUTP-22-02P, MSUHEP-22-012",
    doi = "10.1007/JHEP06(2022)022",
    journal = "JHEP",
    volume = "06",
    pages = "022",
    year = "2022"
}

@article{Chiu:2009ft,
    author = "Chiu, Jui-yu and Fuhrer, Andreas and Kelley, Randall and Manohar, Aneesh V.",
    title = "{Soft and Collinear Functions for the Standard Model}",
    eprint = "0909.0947",
    archivePrefix = "arXiv",
    primaryClass = "hep-ph",
    doi = "10.1103/PhysRevD.81.014023",
    journal = "Phys. Rev. D",
    volume = "81",
    pages = "014023",
    year = "2010"
}

@article{Catani:2007vq,
    author = "Catani, Stefano and Grazzini, Massimiliano",
    title = "{An NNLO subtraction formalism in hadron collisions and its application to Higgs boson production at the LHC}",
    eprint = "hep-ph/0703012",
    archivePrefix = "arXiv",
    doi = "10.1103/PhysRevLett.98.222002",
    journal = "Phys. Rev. Lett.",
    volume = "98",
    pages = "222002",
    year = "2007"
}

@article{Catani:2013tia,
    author = "Catani, Stefano and Cieri, Leandro and de Florian, Daniel and Ferrera, Giancarlo and Grazzini, Massimiliano",
    title = "{Universality of transverse-momentum resummation and hard factors at the NNLO}",
    eprint = "1311.1654",
    archivePrefix = "arXiv",
    primaryClass = "hep-ph",
    reportNumber = "ZU-TH-25-13",
    doi = "10.1016/j.nuclphysb.2014.02.011",
    journal = "Nucl. Phys. B",
    volume = "881",
    pages = "414--443",
    year = "2014"
}

@article{Gehrmann:2015ora,
    author = "Gehrmann, Thomas and von Manteuffel, Andreas and Tancredi, Lorenzo",
    title = "{The two-loop helicity amplitudes for $ q\overline{q}^{\prime}\to {V}_1{V}_2\to 4 $ leptons}",
    eprint = "1503.04812",
    archivePrefix = "arXiv",
    primaryClass = "hep-ph",
    reportNumber = "ZU-TH-03-15, MITP-15-011, TTP15-011",
    doi = "10.1007/JHEP09(2015)128",
    journal = "JHEP",
    volume = "09",
    pages = "128",
    year = "2015"
}

@article{Bothmann:2021led,
    author = {Bothmann, Enrico and Napoletano, Davide and Sch{\"o}nherr, Marek and Schumann, Steffen and Villani, Simon Luca},
    title = "{Higher-order EW corrections in ZZ and ZZj production at the LHC}",
    eprint = "2111.13453",
    archivePrefix = "arXiv",
    primaryClass = "hep-ph",
    reportNumber = "IPPP/21/51, MCNET-21-16",
    doi = "10.1007/JHEP06(2022)064",
    journal = "JHEP",
    volume = "06",
    pages = "064",
    year = "2022"
}

@article{Ohnemus:1994ff,
    author = "Ohnemus, J.",
    title = "{Hadronic $Z Z$, $W^{-} W^{+}$, and $W^\pm Z$ production with QCD corrections and leptonic decays}",
    eprint = "hep-ph/9403331",
    archivePrefix = "arXiv",
    reportNumber = "UCD-94-9",
    doi = "10.1103/PhysRevD.50.1931",
    journal = "Phys. Rev. D",
    volume = "50",
    pages = "1931--1945",
    year = "1994"
}

@article{Campbell:1999ah,
    author = "Campbell, John M. and Ellis, R. Keith",
    title = "{An Update on vector boson pair production at hadron colliders}",
    eprint = "hep-ph/9905386",
    archivePrefix = "arXiv",
    reportNumber = "FERMILAB-PUB-99-146-T",
    doi = "10.1103/PhysRevD.60.113006",
    journal = "Phys. Rev. D",
    volume = "60",
    pages = "113006",
    year = "1999"
}

@article{Campbell:2011bn,
    author = "Campbell, John M. and Ellis, R. Keith and Williams, Ciaran",
    title = "{Vector Boson Pair Production at the LHC}",
    eprint = "1105.0020",
    archivePrefix = "arXiv",
    primaryClass = "hep-ph",
    reportNumber = "FERMILAB-PUB-11-182-T",
    doi = "10.1007/JHEP07(2011)018",
    journal = "JHEP",
    volume = "07",
    pages = "018",
    year = "2011"
}

@article{Melia:2011tj,
    author = "Melia, Tom and Nason, Paolo and R{\"o}ntsch, Raoul and Zanderighi, Giulia",
    title = "{W+W-, WZ and ZZ production in the POWHEG BOX}",
    eprint = "1107.5051",
    archivePrefix = "arXiv",
    primaryClass = "hep-ph",
    doi = "10.1007/JHEP11(2011)078",
    journal = "JHEP",
    volume = "11",
    pages = "078",
    year = "2011"
}

@article{Gieseke:2014gka,
    author = {Gieseke, Stefan and Kasprzik, Tobias and K{\"u}hn, Johann H.},
    title = "{Vector-boson pair production and electroweak corrections in HERWIG++}",
    eprint = "1401.3964",
    archivePrefix = "arXiv",
    primaryClass = "hep-ph",
    doi = "10.1140/epjc/s10052-014-2988-y",
    journal = "Eur. Phys. J. C",
    volume = "74",
    number = "8",
    pages = "2988",
    year = "2014"
}

@article{Ohnemus:1990za,
    author = "Ohnemus, J. and Owens, J. F.",
    title = "{An Order $\alpha^- s$ calculation of hadronic $Z Z$ production}",
    reportNumber = "FSU-HEP-901212",
    doi = "10.1103/PhysRevD.43.3626",
    journal = "Phys. Rev. D",
    volume = "43",
    pages = "3626--3639",
    year = "1991"
}

@article{Mele:1990bq,
    author = "Mele, B. and Nason, P. and Ridolfi, G.",
    title = "{QCD radiative corrections to Z boson pair production in hadronic collisions}",
    reportNumber = "CERN-TH-5890-90, GEF-TH-17-1990, UPRF-90-20",
    doi = "10.1016/0550-3213(91)90475-D",
    journal = "Nucl. Phys. B",
    volume = "357",
    pages = "409--438",
    year = "1991"
}

@article{Armadillo:2024ncf,
    author = "Armadillo, Tommaso and Bonciani, Roberto and Buonocore, Luca and Devoto, Simone and Grazzini, Massimiliano and Kallweit, Stefan and Rana, Narayan and Vicini, Alessandro",
    title = "{Mixed QCD-EW corrections to the neutral-current Drell-Yan process}",
    eprint = "2412.16095",
    archivePrefix = "arXiv",
    primaryClass = "hep-ph",
    reportNumber = "CERN-TH-2024-199, ZU-TH 56/24, TIF-UNIMI-2024-18",
    doi = "10.1007/JHEP07(2025)141",
    journal = "JHEP",
    volume = "07",
    pages = "141",
    year = "2025"
}

@article{Cacciari:2008gp,
    author = "Cacciari, Matteo and Salam, Gavin P. and Soyez, Gregory",
    title = "{The anti-$k_t$ jet clustering algorithm}",
    eprint = "0802.1189",
    archivePrefix = "arXiv",
    primaryClass = "hep-ph",
    reportNumber = "LPTHE-07-03",
    doi = "10.1088/1126-6708/2008/04/063",
    journal = "JHEP",
    volume = "04",
    pages = "063",
    year = "2008"
}

@article{Bargiela:2023npj,
    author = "Bargiela, Piotr and Caola, Fabrizio and Chawdhry, Herschel and Liu, Xiao",
    title = "{Two-loop mixed QCD-electroweak amplitudes for Z+jet production at the LHC: bosonic corrections}",
    eprint = "2312.14145",
    archivePrefix = "arXiv",
    primaryClass = "hep-ph",
    reportNumber = "OUTP-23-10P, ZU-TH 65/23",
    doi = "10.1007/JHEP06(2024)150",
    journal = "JHEP",
    volume = "06",
    pages = "150",
    year = "2024",
    note = "{arXiv:2312.14145}"
}

@article{Kallweit:2014xda,
    author = {Kallweit, Stefan and Lindert, Jonas M. and Maierh{\"o}fer, Philipp and Pozzorini, Stefano and Sch{\"o}nherr, Marek},
    title = "{NLO electroweak automation and precise predictions for W+multijet production at the LHC}",
    eprint = "1412.5157",
    archivePrefix = "arXiv",
    primaryClass = "hep-ph",
    reportNumber = "LPN14-127, IPPP-14-107, DCPT-14-214, MCNET-14-26, ZU-TH-42-14, MITP-14-102",
    doi = "10.1007/JHEP04(2015)012",
    journal = "JHEP",
    volume = "04",
    pages = "012",
    year = "2015"
}

@article{Grazzini:2015hta,
    author = "Grazzini, Massimiliano and Kallweit, Stefan and Rathlev, Dirk",
    title = "{ZZ production at the LHC: fiducial cross sections and distributions in NNLO QCD}",
    eprint = "1507.06257",
    archivePrefix = "arXiv",
    primaryClass = "hep-ph",
    doi = "10.1016/j.physletb.2015.09.055",
    journal = "Phys. Lett. B",
    volume = "750",
    pages = "407--410",
    year = "2015"
}

@article{Kallweit:2018nyv,
    author = "Kallweit, Stefan and Wiesemann, Marius",
    title = "{$ZZ$ production at the LHC: NNLO predictions for $2\ell2\nu$ and $4\ell$ signatures}",
    eprint = "1806.05941",
    archivePrefix = "arXiv",
    primaryClass = "hep-ph",
    reportNumber = "CERN-TH-2018-127",
    doi = "10.1016/j.physletb.2018.10.016",
    journal = "Phys. Lett. B",
    volume = "786",
    pages = "382--389",
    year = "2018"
}

@article{Alioli:2021egp,
    author = "Alioli, Simone and Broggio, Alessandro and Gavardi, Alessandro and Kallweit, Stefan and Lim, Matthew A. and Nagar, Riccardo and Napoletano, Davide",
    title = "{Next-to-next-to-leading order event generation for $Z$ boson pair production matched to parton shower}",
    eprint = "2103.01214",
    archivePrefix = "arXiv",
    primaryClass = "hep-ph",
    doi = "10.1016/j.physletb.2021.136380",
    journal = "Phys. Lett. B",
    volume = "818",
    pages = "136380",
    year = "2021"
}

@article{Buonocore:2021fnj,
    author = {Buonocore, Luca and Koole, Gabri{\"e}l and Lombardi, Daniele and Rottoli, Luca and Wiesemann, Marius and Zanderighi, Giulia},
    title = "{ZZ production at nNNLO+PS with MiNNLO$_{PS}$}",
    eprint = "2108.05337",
    archivePrefix = "arXiv",
    primaryClass = "hep-ph",
    doi = "10.1007/JHEP01(2022)072",
    journal = "JHEP",
    volume = "01",
    pages = "072",
    year = "2022"
}

@article{Caola:2016trd,
    author = {Caola, Fabrizio and Dowling, Matthew and Melnikov, Kirill and R{\"o}ntsch, Raoul and Tancredi, Lorenzo},
    title = "{QCD corrections to vector boson pair production in gluon fusion including interference effects with off-shell Higgs at the LHC}",
    eprint = "1605.04610",
    archivePrefix = "arXiv",
    primaryClass = "hep-ph",
    reportNumber = "TTP-16-017, CERN-TH-2016-119",
    doi = "10.1007/JHEP07(2016)087",
    journal = "JHEP",
    volume = "07",
    pages = "087",
    year = "2016"
}

@article{Grazzini:2018owa,
    author = "Grazzini, Massimiliano and Kallweit, Stefan and Wiesemann, Marius and Yook, Jeong Yeon",
    title = "{$ZZ$ production at the LHC: NLO QCD corrections to the loop-induced gluon fusion channel}",
    eprint = "1811.09593",
    archivePrefix = "arXiv",
    primaryClass = "hep-ph",
    reportNumber = "CERN-TH-2018-240, ZU-TH 42/18",
    doi = "10.1007/JHEP03(2019)070",
    journal = "JHEP",
    volume = "03",
    pages = "070",
    year = "2019"
}

@article{Alioli:2016xab,
    author = {Alioli, Simone and Caola, Fabrizio and Luisoni, Gionata and R{\"o}ntsch, Raul},
    title = "{ZZ production in gluon fusion at NLO matched to parton-shower}",
    eprint = "1609.09719",
    archivePrefix = "arXiv",
    primaryClass = "hep-ph",
    reportNumber = "CERN-TH-2016-197",
    doi = "10.1103/PhysRevD.95.034042",
    journal = "Phys. Rev. D",
    volume = "95",
    number = "3",
    pages = "034042",
    year = "2017"
}

@article{Alioli:2021wpn,
    author = {Alioli, Simone and Ferrario Ravasio, Silvia and Lindert, Jonas M. and R{\"o}ntsch, Raoul},
    title = "{Four-lepton production in gluon fusion at NLO matched to parton showers}",
    eprint = "2102.07783",
    archivePrefix = "arXiv",
    primaryClass = "hep-ph",
    reportNumber = "IPPP/20/79, CERN-TH-2021-022",
    doi = "10.1140/epjc/s10052-021-09470-5",
    journal = "Eur. Phys. J. C",
    volume = "81",
    number = "8",
    pages = "687",
    year = "2021"
}

@article{Biedermann:2016yvs,
    author = {Biedermann, B. and Denner, A. and Dittmaier, S. and Hofer, L. and J{\"a}ger, B.},
    title = "{Electroweak corrections to $pp \to \mu^+\mu^-e^+e^- + X$ at the LHC: a Higgs background study}",
    eprint = "1601.07787",
    archivePrefix = "arXiv",
    primaryClass = "hep-ph",
    reportNumber = "FR-PHENO-2016-002, ICCUB-16-003",
    doi = "10.1103/PhysRevLett.116.161803",
    journal = "Phys. Rev. Lett.",
    volume = "116",
    number = "16",
    pages = "161803",
    year = "2016"
}

@article{Biedermann:2016lvg,
    author = "Biedermann, Benedikt and Denner, Ansgar and Dittmaier, Stefan and Hofer, Lars and J{\"a}ger, Barbara",
    title = "{Next-to-leading-order electroweak corrections to the production of four charged leptons at the LHC}",
    eprint = "1611.05338",
    archivePrefix = "arXiv",
    primaryClass = "hep-ph",
    reportNumber = "FR-PHENO-2016-013, ICCUB-16-036",
    doi = "10.1007/JHEP01(2017)033",
    journal = "JHEP",
    volume = "01",
    pages = "033",
    year = "2017"
}

@article{Chiesa:2020ttl,
    author = "Chiesa, Mauro and Oleari, Carlo and Re, Emanuele",
    title = "{NLO QCD+NLO EW corrections to diboson production matched to parton shower}",
    eprint = "2005.12146",
    archivePrefix = "arXiv",
    primaryClass = "hep-ph",
    reportNumber = "LAPTH-025/20",
    doi = "10.1140/epjc/s10052-020-8419-3",
    journal = "Eur. Phys. J. C",
    volume = "80",
    number = "9",
    pages = "849",
    year = "2020"
}

@article{Denner:2021csi,
    author = "Denner, Ansgar and Pelliccioli, Giovanni",
    title = "{NLO EW and QCD corrections to polarized ZZ production in the four-charged-lepton channel at the LHC}",
    eprint = "2107.06579",
    archivePrefix = "arXiv",
    primaryClass = "hep-ph",
    doi = "10.1007/JHEP10(2021)097",
    journal = "JHEP",
    volume = "10",
    pages = "097",
    year = "2021"
}

@article{Campbell:2022gdq,
    author = "Campbell, John M. and Ellis, R. Keith and Seth, Satyajit",
    title = "{Non-local slicing approaches for NNLO QCD in MCFM}",
    eprint = "2202.07738",
    archivePrefix = "arXiv",
    primaryClass = "hep-ph",
    reportNumber = "FERMILAB-PUB-22-075-T, IPPP/22/05",
    doi = "10.1007/JHEP06(2022)002",
    journal = "JHEP",
    volume = "06",
    pages = "002",
    year = "2022"
}

@article{Buckley:2014ana,
    author = {Buckley, Andy and Ferrando, James and Lloyd, Stephen and Nordstr{\"o}m, Karl and Page, Ben and R{\"u}fenacht, Martin and Sch{\"o}nherr, Marek and Watt, Graeme},
    title = "{LHAPDF6: parton density access in the LHC precision era}",
    eprint = "1412.7420",
    archivePrefix = "arXiv",
    primaryClass = "hep-ph",
    reportNumber = "GLAS-PPE-2014-05, MCNET-14-29, IPPP-14-111, DCPT-14-222",
    doi = "10.1140/epjc/s10052-015-3318-8",
    journal = "Eur. Phys. J. C",
    volume = "75",
    pages = "132",
    year = "2015"
}

@article{Ciafaloni:2000df,
    author = "Ciafaloni, Marcello and Ciafaloni, Paolo and Comelli, Denis",
    title = "{Bloch-Nordsieck violating electroweak corrections to inclusive TeV scale hard processes}",
    eprint = "hep-ph/0001142",
    archivePrefix = "arXiv",
    doi = "10.1103/PhysRevLett.84.4810",
    journal = "Phys. Rev. Lett.",
    volume = "84",
    pages = "4810--4813",
    year = "2000"
}

@article{Cieri:2020ikq,
    author = "Cieri, Leandro and de Florian, Daniel and Der, Manuel and Mazzitelli, Javier",
    title = "{Mixed QCD{\ensuremath{\otimes}}QED corrections to exclusive Drell Yan production using the q$_{T}$ -subtraction method}",
    eprint = "2005.01315",
    archivePrefix = "arXiv",
    primaryClass = "hep-ph",
    doi = "10.1007/JHEP09(2020)155",
    journal = "JHEP",
    volume = "09",
    pages = "155",
    year = "2020"
}

\end{document}